\pdfoutput=1
\documentclass[10pt,twocolumn,letterpaper]{article}
\usepackage[top=.89in,bottom=.85in,left=.74in,right=.74in,columnsep=.26in,nohead]{geometry}
\usepackage[T1]{fontenc}
\usepackage{lmodern,microtype,amsmath,amssymb,amsthm,booktabs,tabularx,graphicx,tikz,caption,enumitem,needspace}
\usetikzlibrary{arrows.meta,positioning,calc,fit,backgrounds,patterns,shapes.geometric,decorations.pathreplacing}
\usepackage{etoolbox,pbalance}
\usepackage[raggedright]{titlesec}
\let\savedus\_
\renewcommand{\_}{\savedus\allowbreak}
\AtBeginEnvironment{theorem}{\Needspace{6\baselineskip}}
\AtBeginEnvironment{proposition}{\Needspace{5\baselineskip}}
\AtBeginEnvironment{definition}{\Needspace{8\baselineskip}}
\usepackage[colorlinks=true,allcolors=black!80,bookmarksnumbered=true,pdfusetitle]{hyperref}
\title{Foundations of State Replication Without a Change Log}
\author{Andreas Andreakis}
\definecolor{lrInk}{gray}{0.12}
\definecolor{lrDark}{gray}{0.25}
\definecolor{lrMid}{gray}{0.50}
\definecolor{lrSoft}{gray}{0.74}
\definecolor{lrTint}{gray}{0.89}
\definecolor{lrPanel}{gray}{0.955}

\tikzset{
  lrfont/.style={font=\sffamily\scriptsize, text=lrInk},
  lrhead/.style={font=\sffamily\scriptsize\bfseries, text=lrInk},
  lrtiny/.style={font=\sffamily\fontsize{6}{7}\selectfont, text=lrDark},
  lrtag/.style={font=\sffamily\fontsize{6}{7}\selectfont, text=lrDark, inner sep=1.5pt},
  lrgroup/.style={
    draw=lrSoft,
    line width=0.6pt,
    fill=lrPanel,
    rounded corners=2pt,
    inner sep=5pt
  },
  lrbox/.style={
    draw=lrInk,
    line width=0.65pt,
    fill=white,
    rounded corners=1.5pt,
    font=\sffamily\scriptsize,
    text=lrInk,
    align=center,
    inner xsep=4.5pt,
    inner ysep=3.2pt
  },
  lrstore/.style={
    draw=lrInk,
    line width=0.65pt,
    fill=lrTint,
    rounded corners=1.5pt,
    font=\sffamily\scriptsize,
    text=lrInk,
    align=center,
    inner xsep=4.5pt,
    inner ysep=3.2pt
  },
  lrdark/.style={
    draw=lrInk,
    line width=0.65pt,
    fill=lrDark,
    text=white,
    rounded corners=1.5pt,
    font=\sffamily\scriptsize\bfseries,
    align=center,
    inner xsep=4.5pt,
    inner ysep=3.2pt
  },
  lrghost/.style={
    draw=lrMid,
    densely dashed,
    line width=0.6pt,
    fill=white,
    rounded corners=1.5pt,
    font=\sffamily\scriptsize,
    text=lrDark,
    align=center,
    inner xsep=4.5pt,
    inner ysep=3.0pt
  },
  lrflow/.style={
    -{Stealth[length=4.2pt,width=3.2pt]},
    draw=lrInk,
    line width=0.7pt
  },
  lrflowbi/.style={
    {Stealth[length=4.0pt,width=3.0pt]}-{Stealth[length=4.0pt,width=3.0pt]},
    draw=lrInk,
    line width=0.65pt
  },
  lrctrl/.style={
    -{Stealth[length=4.0pt,width=3.0pt]},
    draw=lrMid,
    densely dashed,
    line width=0.6pt
  },
  lraxis/.style={
    -{Stealth[length=4.2pt,width=3.2pt]},
    draw=lrMid,
    line width=0.65pt
  },
  lrfail/.style={lrbox, draw=lrInk, densely dashed, line width=0.85pt},
  lrkey/.style={lrdark},
  lrblock/.style={-{Bar[width=7pt,line width=1.2pt]}, draw=lrInk, line width=0.9pt},
  lrcell/.style={circle, fill=lrInk, inner sep=0pt, minimum size=4.2pt},
  lrcand/.style={circle, draw=lrInk, densely dashed, fill=white, inner sep=0pt, minimum size=4.8pt},
  lrsent/.style={rectangle, fill=lrInk, inner sep=0pt, minimum size=4.2pt},
  lrtombg/.style={rectangle, draw=lrInk, fill=white, line width=0.7pt, inner sep=0pt, minimum size=4.4pt},
  lrbar/.style={draw=lrInk, line width=0.55pt, fill=lrTint},
  lrzone/.style={pattern=north east lines, pattern color=lrSoft},
  lrsnap/.style={regular polygon, regular polygon sides=3, fill=lrInk, inner sep=0pt, minimum size=5.5pt}
}

\theoremstyle{plain}
\newtheorem{theorem}{Theorem}[section]
\newtheorem{lemma}[theorem]{Lemma}
\newtheorem{proposition}[theorem]{Proposition}
\newtheorem{corollary}[theorem]{Corollary}

\theoremstyle{definition}
\newtheorem{definition}[theorem]{Definition}

\theoremstyle{remark}

\providecommand{\code}[1]{\texttt{\small #1}}

\newcolumntype{L}[1]{>{\raggedright\arraybackslash}p{#1}}
\newcolumntype{Y}{>{\raggedright\arraybackslash}X}
\newcolumntype{R}{>{\raggedleft\arraybackslash}X}

\setlist{nosep,leftmargin=1.7em}
\newcommand{\given}[1]{\par\smallskip\noindent{\small\sffamily\textbf{Setting.} #1\par}\smallskip}

\newcommand{\family}{\mathcal F}
\newcommand{\all}{\mathcal X}
\newcommand{\Obs}{\mathcal O}
\providecommand{\code}[1]{\texttt{\small #1}}
\begin{document}
\pagestyle{plain}
\makeatletter
\twocolumn[%
{\centering
\vspace*{11pt}
{\fontsize{16}{21}\bfseries\selectfont\@title\par}
\vspace{13pt}
{\large\@author\par}
\vspace{23pt}}]
\makeatother
\begin{abstract}
Applications routinely keep search indexes, caches and analytical
replicas synchronized with a live primary data source. Even when a
database log exists, a team may prefer classic dual writes without
utilizing log-based change data capture (CDC), or the source may
not expose a change log at all. Without a change log, initializing
new replicas, repairing failed dual writes and continuously syncing
from a read-only source all rely on ordinary read queries while
concurrent updates continue.

Because intermediate updates between two reads go unseen, querying
current state cannot recover a full event history. Instead of
replaying every mutation, we formalize state replication by
requiring each replica to catch up once the view or attributes it
serves stabilize, either eventually or within a bounded time
window. Given a source query budget, we analyze paginated scans
that avoid long-lived snapshots during concurrent updates and
determine the local memory needed to feed sinks with
different write limits without re-querying the source. We also show
when choosing which key to read next based on observed values can
keep more keys fresh than reading keys in a fixed order.

Finally, these results yield practical guidelines for implementing
replication and reconciliation. They identify the per-sink
state needed so partial failures or targeted repairs do not leave a
replica permanently stale and the ordering rules that prevent
delayed writes from resurrecting deleted records. They also clarify
why timestamp polling misses updates and when recording every
touched key lets separate reads recover a consistent snapshot.
\end{abstract}
\section{Replicating a changing table}\label{sec:one}

Consider an online bookstore that keeps its product catalog in a
relational database while serving customer queries from a search
index and sales reports from a separate database. We would like to
populate both copies with prices from the catalog and keep them up
to date while the store continues to process orders and change
prices. We use this table as a concrete example, though our model
applies to any queryable data source, including key-value stores
and service APIs.

When the source is a database, change data capture (CDC) pipelines
read committed updates from a finite-retention transaction log and
pair them with state capture to populate or repair sinks. Classic
initial snapshots suit fast full bootstraps, while
DBLog-based~\cite{dblog2020} incremental snapshots, as in
Debezium~\cite{debezium} and Apache Flink CDC~\cite{flinkcdc},
support live capture and surgical repairs on existing
pipelines~\cite{gendblog2026}, with extensions for orphan
cleanup~\cite{orphans2026}. Yet all of these
methods still require reading the source's change log. A team may
prefer classic dual writes without operating CDC or taking on
primary capture costs. In PostgreSQL, for example, an unconsumed
replication slot retains write-ahead log segments, so the log keeps
growing and the database host can run out of disk
space~\cite[Sections~26.2.6 and~47.2.2]{postgres17}. An owner may
also grant
query access without replication privileges, or the source may
expose no change log at all. Throughout the paper, \emph{without a
change log} means no source-log access. A database source can still
write its own crash-recovery log.

Even without a change log, systems still need the capabilities that
modern CDC pipelines provide: bootstrapping new replicas alongside
live writes, keeping downstream views continuously current,
surgically repairing drift or failed dual writes and removing
deleted or orphan records. In practice teams pursue these goals
through a range of strategies, including periodic point lookups,
paginated table scans, modification-timestamp polling, application
dual writes paired with best-effort touched-key hints and
transactional touched-key markers such as outboxes or triggers.

Each of these approaches sees only fragments of current state while
concurrent updates continue. Common shortcuts leave subtle gaps. A
crash between a primary commit and a dual write or hint notification
leaves no record of which key was missed. Polling an
\code{updated\_at} column misses row deletions, which leave no
timestamp behind, as well as out-of-order commits when a transaction
records an earlier timestamp, stays open while a poll advances past
it and commits afterward. Recording every touched key inside the
primary transaction avoids silent omissions only when the owner
permits schema and write-path changes
(Sections~\ref{sec:rights} and~\ref{sec:images}). Our goal is not to
prescribe a single log-free replacement for DBLog-style CDC, but to
study this design space systematically: what guarantees each
strategy can achieve, where additional hints or ordering rules
become necessary and how source query rates, replica write limits
and local memory trade off against one another.

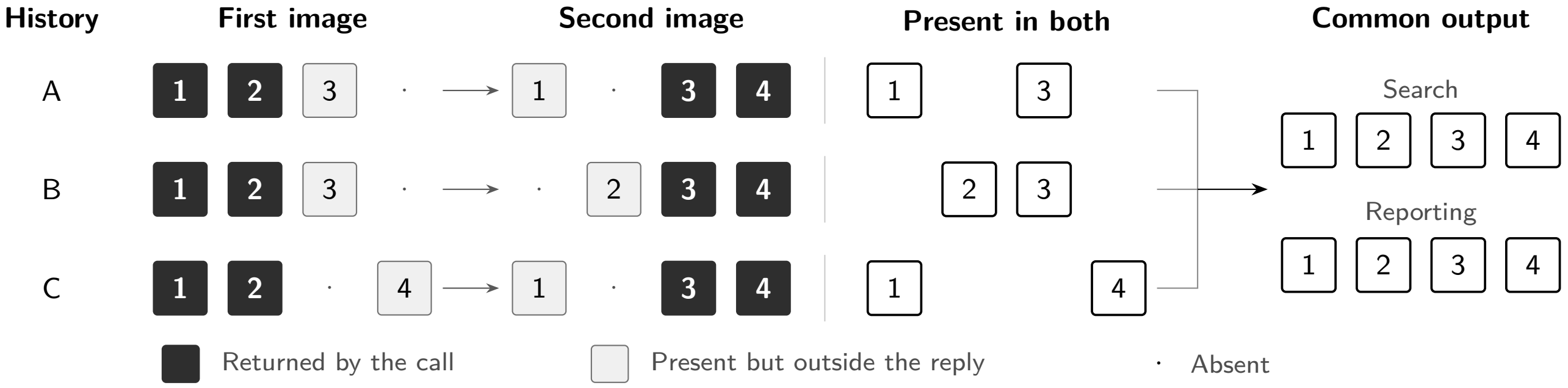
\begin{figure*}[!t]
\begingroup\centering\begin{equation*}
\begin{tikzpicture}[x=1cm,y=1cm,font=\sffamily\small,
 book/.style={minimum size=5.8mm,inner sep=0pt,rounded corners=1.2pt,
 draw=black!55,fill=black!6},
 hit/.style={book,draw=black!82,fill=black!82,font=\sffamily\small\bfseries,text=white},
 tag/.style={font=\sffamily\small\bfseries}, smalltag/.style={font=\sffamily\footnotesize,text=black!70}]
\foreach \x/\lab in {0/History,2.61/First image,6.50/Second image,10.35/Present in both}
  \node[tag] at (\x,2.9) {\lab};
\foreach \row/\title/\absA/\absB in {2/A/4/2,1/B/4/1,0/C/3/2}{
 \pgfmathsetmacro{\y}{1.07*\row}
 \node at (0,\y) {\title};
 \foreach \k in {1,...,4}{
   \pgfmathsetmacro{\x}{.81*\k}
   \ifnum\k=\absA\relax
    \node[smalltag] at (.585+\x,\y) {\(\cdot\)};
   \else
    \ifnum\k<3 \node[hit] at (.585+\x,\y) {\k};
    \else \node[book] at (.585+\x,\y) {\k};\fi
   \fi
   \ifnum\k=\absB\relax
    \node[smalltag] at (4.475+\x,\y) {\(\cdot\)};
   \else
    \ifnum\k>2 \node[hit] at (4.475+\x,\y) {\k};
    \else \node[book] at (4.475+\x,\y) {\k};\fi
   \fi
   \ifnum\k=\absA\relax\else\ifnum\k=\absB\relax\else
    \node[book,fill=white,draw=black,line width=.7pt] at (8.325+\x,\y) {\k};
   \fi\fi
 }
 \draw[-{Stealth[length=4pt]},black!65] (4.24,\y)--(4.85,\y);
 \draw[black!20] (8.38,\y-.36)--(8.38,\y+.36);
 \draw[black!45] (11.98,\y)--(12.42,\y)--(12.42,1.07);
}
\draw[-{Stealth[length=5pt]}] (12.42,1.07)--(13.18,1.07);
\node[tag] at (14.84,2.9) {Common output};
\foreach \y/\dest in {1.6/Search,.25/Reporting}{
  \node[smalltag] at (14.84,\y+.56) {\dest};
  \foreach \k in {1,...,4}
    \node[book,fill=white,draw=black,line width=.7pt] at (12.815+.81*\k,\y) {\k};
}
\node[hit,minimum size=4mm] at (1.4,-.82) {};
\node[smalltag,anchor=west] at (1.72,-.82) {Returned by the call};
\node[book,minimum size=4mm] at (6.05,-.82) {};
\node[smalltag,anchor=west] at (6.37,-.82) {Present but outside the reply};
\node at (12,-.82) {\(\cdot\)};
\node[smalltag,anchor=west] at (12.22,-.82) {Absent};
\end{tikzpicture}
\end{equation*}\par\endgroup
\caption{Three possible executions of the same scan. The price
of each book is fixed. The first query returns keys 1 and 2 and
the second returns 3 and 4 in every execution. The fourth column
shows which rows each execution requires us to copy. Since we
cannot distinguish the executions, each sink must receive
the union of those rows.}
\label{fig:catalog}
\end{figure*}

\subsection{What the copies should contain}

To evaluate any of these strategies, we first need a correctness
guarantee suited to reading current state rather than replaying a
log. Suppose we query the price of a book on Monday and again on
Wednesday. If Monday returns \$20, a Tuesday drop to \$15 goes
unseen whether Wednesday returns \$18 after a second change or
\$20 after the price is restored. From the two answers alone we
cannot tell whether Tuesday's promotion took place. For a search
result that displays today's price this may be of little
consequence. A report on every price offered during the week would
need information we never obtained.

Even when we do observe the discount, the search result can be
wrong. A request to index Tuesday's price might be delayed until
after the index has accepted Wednesday's correction. We therefore
have to consider both what we can learn about the source and what
a client will see at each sink.

A client filtering the catalog for books in stock needs yet
another guarantee. The stock status of a book might remain
unchanged for weeks while its price changes daily. If we required
the entire row to stop changing before the index had to agree
with it, the book could remain missing from the filter indefinitely.
We express each guarantee in terms of the particular view a client
queries. Throughout the paper, we call the process that queries the
source and updates replicas the \emph{observer}. We call each
sink replica, viewed through the query interface its own
clients use, a \emph{reader}.

\subsection{The cost of copying a table in pages}

Even in pure read-only scanning, replacing a full dump or
log-backed snapshot with ordinary paginated queries carries a hidden
write cost. Consider the first scan of the product table. We read rows in
primary key order, using the last key returned by one query as the
lower bound for the next. Each query sees a consistent snapshot,
but we do not hold a snapshot open across queries. Some stores
provide no snapshot spanning multiple queries. Even where one is
available, holding it open can delay reclamation of older row
versions~\cite[Section~24.1.2]{postgres17}. We count one
write for each row copied to each sink, even if several
rows travel in the same request.

For a small example, let the possible keys be 1 through 4.
The table contains at most three rows at any time and at most
one previously absent key appears between successive queries.
Each query returns the next two rows in key order, or all
remaining rows if fewer than two remain. The first query returns
keys 1 and 2. The next, starting strictly after 2, returns 3 and 4.

Count a query and the writes that follow it as one round. Both
sinks start empty. By the end of the second round each must
show the correct price for every key present at both reads with
the same price. For now we allow extra entries.
Since at most three rows can coexist, it might seem that three
writes per sink should suffice.

Figure~\ref{fig:catalog} shows why we need four. In history A
the store deletes row 2 between the reads, so we must copy row 1.
In history B it deletes row 1 instead, so we must copy row 2.
Row 3 is present at both reads in either history. To see why we
also need row 4, consider history C. Row 4 was already in the
table when we made the first query, just beyond the end of the
page. All three histories give us exactly the same replies.
Whichever row we omit, there is a history in which we needed it.
The two queries can serve both sinks, but we still need
eight writes.

One might try to reduce the number of writes by querying the
source again. Section~\ref{sec:pages} shows that this ambiguity
can persist through any finite number of additional page reads,
even when we choose each query using all the preceding replies.

\subsection{Sharing a scan across sinks}

Beyond a one-time copy, a running pipeline must serve sinks
with different write limits, maintain recurring freshness windows
and recover from restarts or partial failures. Suppose we can read
one page per round but now have only two
writes to divide between the sinks. Search still needs
every price that holds through the first two rounds. Reporting
is due at the end of round four and needs only those prices
that hold for all four rounds.

In our example search uses both writes in each of the first two
rounds. We could save the four prices and send them to reporting
over the next two rounds. We could also start a second scan in
round three and send each page directly to reporting. The second
scan might miss a book withdrawn after round two, but reporting
no longer needs that book. If reporting had to reproduce
everything due to search in round two, we could not rely on
the second scan.

To keep the index up to date we might ask that it show any
price that stays fixed for two consecutive rounds. Now we have
to meet the deadline for rounds two and three as well as for
rounds one and two. The last query of the initial scan has
already used up half the reads available for the second window.
Section~\ref{sec:price} studies how this overlap constrains
point-lookup schedules and when choosing the next key from observed
values keeps more keys fresh than any fixed order. In
Section~\ref{sec:sample} we return to pages and determine how
much local memory we need when saving prices for a slower reader.

So far we have assumed that we know which copies received each
price. After a restart or targeted repair, we may know the current
price of a book and have lost track of which copies still need it.
Just as each book in Figure~\ref{fig:catalog} could have been in
the table all along, each copy could be the one that missed the
update. Section~\ref{sec:forget} asks how many writes we can save
by remembering per-sink delivery state.
Section~\ref{sec:service} takes up orphan cleanup and the case
where an earlier delayed write can still arrive after a deletion.

\subsection{Outline}

This paper is written primarily for theorists interested in the
fundamental limits, exact resource bounds and formal verification of
state replication without source-log access. Practitioners looking
mainly for engineering takeaways can jump from
Section~\ref{sec:one} directly to Section~\ref{sec:scope}, which
synthesizes the design rules and failure modes in self-contained
terms.

Section~\ref{sec:model} formalizes the model, client-visible views
and stabilization guarantees under publication delay
(Table~\ref{tab:models}). Section~\ref{sec:tree} characterizes when
post-restart reads arrive in time to meet initial deadlines,
Section~\ref{sec:probes} tests when partial queries justify updates
and Section~\ref{sec:rights} classifies which extra source
capabilities strengthen achievable guarantees. Turning to bulk
reads, Section~\ref{sec:pages} analyzes paginated scans under
concurrent insertions and deletions, while Section~\ref{sec:images}
characterizes when separate reads plus complete touched-key reports
recover a consistent snapshot. Section~\ref{sec:forget} bounds the
per-sink state needed across restarts and failures.
Section~\ref{sec:service} establishes drift convergence, orphan
cleanup and safe deletion under delayed writes. For continuous multi-replica
operation, Section~\ref{sec:price} compares fixed-order and
value-adaptive key schedules under query and write budgets,
Section~\ref{sec:sample} bounds the local memory needed to buffer
observations for slower replicas and
Section~\ref{sec:readonly-sparse} analyzes catch-up queues after a
bounded burst of changes. Finally, Section~\ref{sec:scope} distills
practical guidelines for replication systems,
Appendices~\ref{sec:recurrence} to~\ref{sec:carryproof} give
deferred constructions and proofs and Appendix~\ref{sec:proof-map}
summarizes which parts of the proofs were checked mechanically
(archived at
\href{https://doi.org/10.5281/zenodo.25225648}{DOI: 10.5281/\allowbreak{}zenodo.25225648}).

\section{Observations and replication guarantees}\label{sec:model}

\subsection{What a client can see}

A source history is a sequence of committed states \(x\in\all\).
A single commit may affect several keys. For the bookstore we can
represent a state by a function \(x:\mathcal K\to V\cup\{\bot\}\)
that maps each catalog number to a row or to absence, denoted by
\(\bot\). We assume that a key identifies the same entity across
observations. If the store reuses a number for a different product,
the identity must include enough information to distinguish the
two uses.

For a given book we can now distinguish the price in the product
table from the price a customer actually sees. In general, let
\(i\) index an answer we require a reader to provide. Usually
\(i=(r,k)\) denotes key \(k\) at reader \(r\). The \emph{view}
\(f_i:\all\to V_i\) maps a source state to the desired answer
\(f_i(x)\). We write \(y_i\) for the answer a client gets from
the reader. A view can return a single field, a predicate such
as whether a book is in stock, or even an entire table.

The scope of the replication agreement determines which answers
the observer must maintain and which changes it may make. A mirror
may remove a row whose key is absent at the source. If the observer
may only insert or update, it has neither the obligation nor the
authority to remove that row. An error or a result filtered by
access permissions cannot establish absence unless the interface
explicitly gives it that meaning.

Table~\ref{tab:relations} illustrates an assumption that matters
in several lower bounds. Two flags might take all four combinations
while a row exists, yet disappear together when it is deleted.
Independence here requires freedom to choose both the combinations
of values and the transitions between them.

\begin{table*}[!t]
\centering\small
\caption{How the information obtained by reading one product can help
maintain two views. The relations need not be the same for all keys.}
\setlength{\tabcolsep}{5pt}
\renewcommand{\arraystretch}{1.8}
\begin{tabularx}{\linewidth}{@{}llX@{}}
\toprule
Relation & Example & Consequence\\
\midrule
Identical & Two copies of a price & One sample suffices. Latencies
and outstanding writes can differ.\\
Nested & Membership and the row & The row determines membership. A price
change can leave membership unchanged.\\
Independent & Two flags on a live row & All four pairs can be
chosen at every step if the flags can change independently.\\
Disjoint scopes & Different sets of keys & One point read has only
one subscriber. The readers can still compete for reads.\\
\bottomrule
\end{tabularx}
\label{tab:relations}
\end{table*}

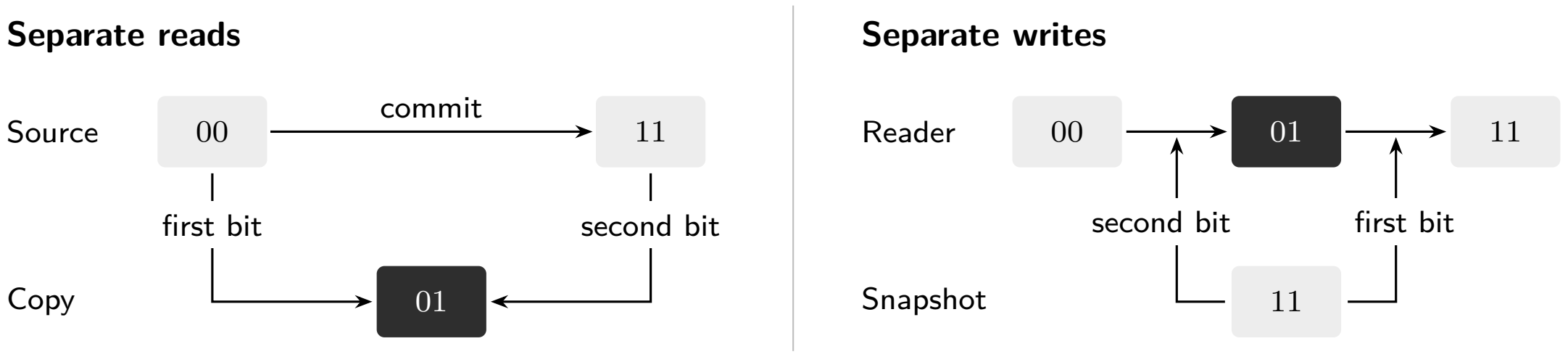
\begin{figure*}[!t]
\begingroup\centering\begin{equation*}
\begin{tikzpicture}[x=1cm,y=1cm,font=\sffamily\footnotesize,
 h/.style={font=\sffamily\small\bfseries,anchor=west},
 v/.style={fill=black!7,minimum width=1cm,minimum height=.65cm,rounded corners=2pt},
 a/.style={-{Stealth[length=4.5pt]},semithick}]
\node[h] at (0,2.86) {Separate reads};
\node[h] at (7.8,2.86) {Separate writes};
\draw[black!25] (7.3,0)--(7.3,3.15);
\foreach \x/\side in {0/Source,7.8/Reader}{
 \node[anchor=west] at (\x,2) {\side};
 \node[v] at (\x+2,2) {\(00\)};
 \node[v] at (\x+6,2) {\(11\)};
}
\draw[a] (2.53,2)--node[above]{commit} (5.47,2);
\node[v,fill=black!82,text=white] at (11.8,2) {\(01\)};
\draw[a] (10.34,2)--(11.26,2);
\draw[a] (12.34,2)--(13.26,2);
\draw[a] (2,1.62) -- (2,.45) -- (3.46,.45);
\draw[a] (6,1.62) -- (6,.45) -- (4.54,.45);
\node[fill=white] at (2,1.15) {first bit};
\node[fill=white] at (6,1.15) {second bit};
\node[v,fill=black!82,text=white] at (4,.45) {\(01\)};
\node[anchor=west] at (0,.45) {Copy};
\node[v] at (11.8,.45) {\(11\)};
\draw[a] (11.24,.45) -| (10.8,1.95);
\draw[a] (12.36,.45) -| (12.8,1.95);
\node[anchor=west] at (7.8,.45) {Snapshot};
\node[fill=white] at (10.66,1.18) {second bit};
\node[fill=white] at (12.88,1.18) {first bit};
\end{tikzpicture}
\end{equation*}\par\endgroup
\caption{The committed pair changes atomically. On the left a scanner
can assemble a pair the source never held. On the right it can acquire
a coherent image and still expose a torn result to a client.}
\label{fig:cuts}
\end{figure*}

\subsection{The observer and the environment}

An execution interleaves source changes, observations, decisions,
failures and events at the sinks. An observation interface
specifies what the observer can ask, what answers it can receive
and when those answers are valid. A point lookup or a page read
with a fresh snapshot can return \(p(x)\) for some committed state
\(x\) during the call. We call such a query a \emph{probe} and
the entire state \(x\) from which it answers a \emph{source image}.
In Figure~\ref{fig:catalog}, for instance, row 3 belongs to the
first image of history A even though the first probe returns
only rows 1 and 2. Several probes may share one snapshot.

Where a writer supplies
additional information, such as the keys touched during an interval,
we specify the work and storage it requires and whether the signal
can be lost, delayed or repeated.

A deterministic policy decides what to query, what to retain and
what to write from its initial state and its \emph{transcript}.
The transcript records the observer's decisions and the replies
and timing signals it actually receives. After a crash the observer
has only its persistent state and subsequent observations. It is
never told that an unreported change occurred or that a value has
stopped changing.

The observer \emph{issues} a write when it sends the request.
The sink may accept the write, acknowledge it and make its
effect visible to clients at different times. We specify which
orders are possible and what progress the sink guarantees.
Unless stated otherwise there is no feedback from sinks.
In particular, a timeout leaves open whether a write took effect.

If two executions leave the observer in the same state, the same
sequence of subsequent replies leads to the same decisions. This
follows by induction even when the observer chooses each query
based on earlier replies. We use this decision-tree
representation~\cite{buhrman2002} both to construct policies and to prove
limits on them. A policy can track which histories still fit its
observations. To defeat it, we can look for histories that it
cannot distinguish in time to make a necessary decision.

\subsection{When agreement is due and what justifies a write}\label{sec:contract}

A deadline governs the answer a client must see. A separate
question is whether the observer may write a value that it only
suspects to be correct. For example, an observer could remove
a listing on a guess and restore it before the deadline. We
distinguish these requirements throughout the paper.

\begin{definition}[Agreement and evidence]\label{def:contract}
Fix a unit of observation and the instants at which an obligation is
tested. Agreement is due only on values specified by the scope.
In Sections~\ref{sec:probes}, \ref{sec:rights} and~\ref{sec:price}
all attainable view values are due unless specified otherwise. We can impose
the following conditions separately or together.
\begin{enumerate}[label=\textup{(\roman*)}]
\item \emph{Convergence.} On each admitted fair execution, if
\(f_i(x)\) eventually remains \(v\), then \(y_i\) eventually remains
\(v\). Other views can continue changing.
\item \emph{Deadline.} Fix an integer \(L_i\ge1\). At the end of
each \(L_i\)-round window with view \(v\) at every source image,
require \(y_i=v\). The source may change and return to \(v\)
between images.
A \emph{first deadline} tests only the window starting in round
one. A \emph{rolling deadline} tests all such windows.
When specified, a disturbance after the start resets this test for
the affected reader and key.
\item \emph{Witnessed replacement.} Each value the policy installs
must have occurred in that view at some observation instant no later
than the replacement. Witnesses may differ across readers.
\item \emph{Current certainty.} Every source history consistent with
the transcript gives the proposed value at the current observation.
When publication can be delayed, this test applies when the observer
issues the write.
\end{enumerate}
\end{definition}

\begin{table*}[!t]
\caption{Assumptions behind the main results. In the first copy
of Section~\ref{sec:pages} extra rows are harmless. A mirror in
Section~\ref{sec:service} must be able to find and remove them.
For the first copy each row write uses one slot at one reader.}
\label{tab:models}
\small
\setlength{\tabcolsep}{5pt}
\begin{tabularx}{\linewidth}{@{}lYYY@{}}
\toprule
Section & Information available & Costs and service & Required result\\
\midrule
\ref{sec:residual}, \ref{sec:control} &
No feedback on when a write becomes visible. &
One slot at issue. Publication is ordered with bounded lag. &
Stable values by a deadline (\ref{lem:residual}, \ref{prop:control}).\\
\addlinespace
\ref{sec:tree} &
One reply per round after restart. No earlier writes in flight. &
Readers share slots. Every replacement needs a witness. &
Agreement at the first deadlines or in every stable window
(\ref{thm:tree}, \ref{thm:critical}, \ref{thm:rolling}).\\
\addlinespace
\ref{sec:probes}, \ref{sec:rights} &
One chosen probe at a time on a frozen or changing source. &
In the finite classification a call costs one unit. Writes are free. &
Agreement on stable values, with or without witnesses
(\ref{thm:probe}, \ref{thm:classes}).\\
\addlinespace
\ref{sec:pages} &
One ordered page per round. Each call gets a fresh image. &
First delivery uses returned rows and shared or separate write slots. &
First deadlines and coverage in overlapping scans
(\ref{thm:page}, \ref{thm:firstall}, \ref{thm:twopage}).\\
\addlinespace
\ref{sec:images} &
Individual entries and complete reports of touched keys. &
Count batches of reads. Installation is a separate step. &
One common image, current or earlier
(\ref{thm:image}, \ref{thm:delay}).\\
\addlinespace
\ref{sec:forget} &
A record surviving a crash, possibly supplemented by reader checks. &
Trade record size and inspections against redundant writes. &
Correct copies despite uncertainty about earlier writes
(\ref{lem:uncertain}, \ref{thm:forget}, \ref{prop:register}).\\
\addlinespace
\ref{sec:service} &
Committed observations and evidence of delivery. Earlier writes can arrive late. &
Require progress of scans, dispatch and publication without a time bound. &
Lasting agreement, including absence on a mirror
(\ref{lem:project}, \ref{lem:renew}, \ref{thm:recover}).\\
\addlinespace
\ref{sec:price} &
Point reads shared across readers. The next key can depend on replies. &
Limit reads and writes per round. Each slow reader has its own slots. &
Each stable value by its rolling deadline
(\ref{thm:ro-frontier}, \ref{thm:ro-calendar}, \ref{thm:adaptive}).\\
\addlinespace
\ref{sec:sample} &
One page or one set of keys per round. No reader feedback. &
Limit write slots and count saved samples or retained bits. &
Only stable live values have rolling deadlines
(\ref{thm:sample}, \ref{thm:bits}, \ref{thm:pageslots}).\\
\addlinespace
\ref{sec:readonly-sparse} &
An exact baseline and point reads after one burst of changes. &
Bound reads and writes per round. Each update requires a fresh read. &
Time to correct the last key, including any deletion
(\ref{thm:ro-sparse}, \ref{cor:ro-peak}).\\
\bottomrule
\end{tabularx}
\end{table*}

The convergence condition has the temporal form of eventually
stable reconciliation for cluster controllers in
Anvil~\cite[Section~3]{anvil2024}. Here we apply it to each answer
separately. With a rolling deadline of two rounds, for example,
the search filter must show a book as in stock whenever it was
in stock at both of the last two source images. If the price
changes at every image, the same deadline on price alone can
leave an incorrect price on display indefinitely.

Consider a policy choosing an immediate replacement. If the third
clause is required, the value must have occurred in every history
consistent with that decision. This is an instance of the knowledge
of preconditions principle~\cite[Theorem~3.1]{moses2016}. The policy
can know that a value occurred without knowing exactly when.
For instance, several negative replies together may imply that a book
was absent on at least one of them, even though no single lookup
certified absence (Section~\ref{sec:probes}). An absence strictly
between probes would not qualify. Some interfaces demand more.
Under a \emph{returned-sample} rule a probe must actually have
returned the projected value for this key before or at the time
the observer issues the write. An inferred absence can fail this
test.

In a synchronous round, current certainty supplies a witness. A
cached price has a witness but may have changed since the read.
Conversely, if we know the source is frozen we may still be certain
of the current price long after reading it. Requiring a read in
the very round the price is published would impose an additional
restriction on the schedule.

Even if every price has a witness, the store may never have
offered all those prices together. The same distinction arises
in a cooperative collect, where each register value must have
occurred during the operation but the values can come from
different instants~\cite{ajtai1994}. A \emph{common-cut} contract
requires the answers to agree with one actual source state in
the specified interval. An \emph{atomic switch} constrains
what clients can see during installation (Figure~\ref{fig:cuts}).
Neither condition tells us which changes preceded that state.

\subsection{Deciding from the surviving information}\label{sec:jointworld}

Suppose the observer restarts after trying to update a price.
It may be uncertain about the sink for three different
reasons. The reply may never have arrived, the observer may have
discarded it, or a later write may have invalidated the reply.
Keeping every reply would resolve only the second uncertainty.

For a fixed policy, let \(B(z)\) contain the possible execution
prefixes at an observable decision state \(z\). A prefix \(w\)
specifies the source path, the decisions made so far and each
sink's history, including effects that can still become
visible. The state \(z\) contains exactly the information available
to the policy at that decision. A read partitions the possibilities
by its actual reply. A crash can merge several such classes. Include
in \(w\) the history required to evaluate the contract, even if it is
unavailable to the policy.

Write \(A(w,u)\) for legality of action \(u\) and \(D_i(w)\) for
the allowed answers at a test. For a stable-window test this set
is the singleton containing the settled value, or the entire
alphabet when no agreement is due. At any reachable state the two
conditions are
\begin{align}
  &\forall w\in B(z),\quad A(w,u),\label{eq:legal}\\
  &\forall w\in B(z),\quad y_i(w)\in D_i(w).\label{eq:due}
\end{align}
The first is checked before the observer takes the action. The
second concerns the actual reader at the test, which can be
considerably later. For instance, a policy may omit writes for an
interval only if the second condition survives every admissible
continuation over that interval at the required tests. In Figure~\ref{fig:catalog} we can see both tests at work.
Reading book 4 on the second page permits us to copy its price
in all three histories. Only history C requires us to do so,
since in A and B the book was missing at the first read. Yet
omitting the write in A or B would omit it in C as well.

\paragraph{When the two sides can be separated.}
Suppose the initial source and remote histories form a product.
Conditional on recorded actions and time they can evolve
independently. Each reply constrains only one side. With the full
transcript the possible histories still form a product. Indeed, each
step extends the two sets independently, the chosen action is fixed
within a class and filtering by the reply restricts only its own
factor. A coupled read and install, or a common unobserved failure,
can break the induction.

Suppose further that the source history determines which value
(if any) the reader must show and the sink history determines
what it actually shows. Let \(C_i\) collect the values required in
at least one possible source history, that is, all \(v\) for which
\(D_i(w)=\{v\}\) for some \(w\in B(z)\). Let \(Y_i\) be the set
of possible visible answers. On a nonempty product of histories,
condition~\eqref{eq:due} is equivalent to
\[
 C_i=\varnothing\quad\text{or}\quad C_i=Y_i=\{v\}
 \quad\text{for some }v .
\]
Indeed, if any source history requires \(v\), we can pair it
with every possible visible answer. Each must therefore be \(v\).
The converse follows by substitution.

A crash can leave a union of such products. Suppose we know that
the price was fixed at either \(A\) or \(B\) and that the sink
confirmed the correct price, but we have forgotten which price
it was. The possible pairs of source and sink values are
\((A,A)\) and \((B,B)\). Both satisfy agreement. Keeping only the
two sets of possible prices and combining them independently would
introduce \((A,B)\) and \((B,A)\), making a repair appear necessary.
We therefore retain the joint possibilities until we can justify
separating them.

\paragraph{Costs and comparisons.}
Fix the initial information, allowed histories, result clauses and
charges. A policy wins at budget \(B\) if it meets the clauses on all
required executions and respects all coordinates of \(B\). Safety
constraints apply to finite prefixes, including ones with no eventual
progress. A Pareto minimum is a feasible vector with no other feasible
vector weakly smaller in every coordinate and strictly smaller in one.
The coordinates can include calls, bytes, writer work, retained states,
checks, effects and time. Peak slots and total work answer different
questions. All budgets below name their unit. In particular the rounds
of a service guarantee are not inferred from a maximum permitted load.
For example, if prices vary independently, looking up book 4
tells us nothing about the price of book 3. The second page in
Figure~\ref{fig:catalog} gives us both prices in one call. A lower bound for
point reads need not apply to a scan.

\subsection{When a write must be sent}\label{sec:residual}

If clients must see a new price by the end of round three and a
write can take two rounds to become visible, we may need to send
it in round one. To use this subtraction for a sequence of updates
we need to know what happens when a later write catches up with
an earlier one.

In each round the observer reads a source image and then issues
a batch of writes. Each write consumes a slot when sent. We allow
at most one write per obligation in each round and assume there
are no pending writes initially. At every round boundary the
reader shows the initial value or the value of a write. Once it
shows a write it cannot revert to an earlier one. For each
obligation \(i\), fix an integer lag bound \(\delta_i\ge0\).
By the end of round \(t+\delta_i\) the reader must show the value
of the write sent in round \(t\), if any, or a later write.

We allow every publication schedule satisfying these conditions,
including one in which all readers incur their maximum lags at
once. There is no feedback, interference or limit on simultaneous
arrivals. After any permitted execution prefix, the source may
repeat its current state indefinitely with the same initial copies
and the same observations and decisions through that prefix.
The \emph{virtual answer} is the value the reader would show
if publication were immediate, namely the last value sent or,
before the first write, the actual initial answer.

\begin{lemma}[Ordered publication]\label{lem:residual}
For a rolling visible deadline \(L_i>\delta_i\), agreement for every
admitted publication order is equivalent to agreement of the virtual
answer at residual deadline \(d_i=L_i-\delta_i\). This holds also
when only live values are due.
\end{lemma}
\begin{proof}
For necessity, extend the source history at the end of a
\(d_i\)-round window by repeating the last state for \(\delta_i\)
rounds. Give every write the maximum lag. At the resulting visible
deadline the reader shows exactly the virtual answer at the end
of the original window. The observer saw the same replies up to
that point, so it had to meet the residual deadline.

Conversely, consider an \(L_i\)-round window on which the view
is constant. By the end of this window all writes sent through
its first \(d_i\) rounds have been published or superseded.
Since there is at most one write for this obligation in each
round, the visible answer equals the virtual answer at some round
boundary from the residual deadline through the visible deadline.
At each of those boundaries the preceding \(d_i\) rounds, including
the one just completed, have the same required value.
\end{proof}

The limit of one write per obligation per round matters. Imagine a
price fixed at 1, a lag bound of one round and a two-round visible
deadline. If speculation is allowed, issue 0 and then 1 in each
round. Expose each 0 immediately, after exposing the preceding
round's 1. Publication is in order and within the lag bound.
Every round ends with virtual answer 1 and visible answer 0.

For a first deadline the extension still gives necessity. To
obtain sufficiency we must also rule out a later incorrect write
before the visible deadline. In the initial catalog scan we write
each entry at most once per sink.

When \(L_i\le\delta_i\), an initially empty copy may miss a
price before any write arrives. A correct constant copy may
need no writes. Appendix~\ref{sec:control} gives the test using
the values that can become due before publication.

\paragraph{A finite decision problem.}
Allow all walks from the permitted origins of a finite graph
with self-loops. A probe reads a function of the current vertex.
The observer's mode includes its entire memory and clock. For
blind replacements, which overwrite without reading the copy, we can
test finitely many modes without enumerating vectors of answers.
We need to know how long a price can hold \emph{on a path ending
with a wrong copy}. Consider histories
\(00\) and \(10\) with no writes. If the initial copies match
their first prices, the longest run of zeros has length two,
but the longest ending with a wrong copy has length one. Reverse
the initial copies and both lengths become two. In either case
the possible answers at the end are zero and one.

\begin{proposition}[A cutoff for a fixed controller]\label{prop:control}
Under Lemma~\ref{lem:residual}'s publication assumptions, fix a
deterministic controller with \(m\) modes and blind replacements.
Let a required value \(v\) occur at \(r\ge1\) vertices. If a path
ends with at least \(1+(m-1)r\) consecutive rounds of \(v\) and
a wrong virtual answer, arbitrarily long such suffixes are possible.
\end{proposition}

A feasible positive residual deadline above the cutoff can thus
be reduced to it.
Appendix~\ref{sec:control} gives the proof, the exact test and
a matching example. With sink
feedback or outstanding effects we will still need the more general
description in Section~\ref{sec:jointworld}.

\section{When the evidence must arrive}\label{sec:tree}

Suppose the bookstore restarts its replicator after a crash or
failed dual writes, with no earlier requests still in transit.
Before overwriting a replica we want an observation witnessing the
value we write. For a book whose price stays fixed from restart,
suppose search must show that price by round two and reporting by
round three. Learning it in round two lets one write per round
suffice, whereas learning it in round three misses search. We study
deadlines measured from restart first and then from every round.

\given{Each round \(t=1,2,\ldots\) begins with one probe of \(x_t\).
The observer may then make at most \(b\ge1\) reliable replacements,
each immediately visible at one reader. The readers give no feedback.
There is no interference and no earlier write can still take effect.
The observer has authority to install any value, but every
replacement requires a witness at a probe since the restart.}

The durable record at restart determines a nonempty set \(W\)
of possible pairs \((x,y)\), where \(x\) is a source path and
\(y\) the vector of initial reader answers. The observer can
retain all subsequent replies. There are finitely many obligations,
each \(i\) tested only at the end of round \(d_i\ge1\).
If its view has remained \(v\) from round one through that round,
the reader must then show \(v\). Even when the view changes, every
write needs a witness.

\subsection{A common decision at a shared prefix}

Represent the policy's probes by a tree rooted at depth zero.
Each sequence of replies determines a node and, until the last
deadline, the next probe. The available probes may vary by round.
At a nonroot node the observer chooses its writes \emph{after}
receiving the incoming reply. Any deterministic policy induces such
a tree, since in the absence of reader feedback we can reconstruct
all its earlier choices from the replies.

Label a write of value \(v\) for obligation \(i\) by \((i,v)\).
A single possible history can force the write, but the observer
must be able to justify it in every history still possible when
it makes the decision.
\begin{itemize}
\item A depth-\(d_i\) node has a \emph{demand} for \((i,v)\)
if some pair in \(W\) reaching it has view \(i\) constant at \(v\)
so far and \(y_i\ne v\).
\item A node at depth \(t\) is \emph{eligible} for \((i,v)\) if
on every path reaching it from \(W\), some probe instant
\(j\le t\) has \(f_i(x_j)=v\). The instant need not be known.
\end{itemize}
Eligibility therefore takes account of paths on which the initial
copy was correct and paths that a later reply will rule out.

\begin{theorem}[First deadlines]\label{thm:tree}
A policy exists exactly when one allowed probe tree admits a choice
of at most \(b\) eligible labels per node such that every demand
has its label on the path to it, including the demand node.
\end{theorem}
\begin{proof}
Take a successful policy and a pair witnessing a demand. Since the
initial answer is wrong, some write must have supplied the required
value by the deadline. By~\eqref{eq:legal} its label was eligible
when the policy issued the write. The policy chooses the same writes
on all paths with that reply prefix, giving the required labeling.

Conversely, make the writes specified by the labels. On a path where
view \(i\) stays constant up to its test, only that constant value
can have a witness for \(i\) in those rounds. Every eligible write
to \(i\) therefore preserves agreement once reached. If the initial
answer is wrong, coverage supplies at least one such write. This
proves~\eqref{eq:due} at every test.
\end{proof}

For a fixed finite tree we can now search for a policy without
tracking how the copies evolve. Introduce a binary variable for
each eligible pair of node and label. At each node the sum over
labels is at most \(b\). For each demand the sum for its label
over the path from the root \emph{through the demand node itself}
must be at least one. A write at a shared node can thus serve many
continuations. The proof also allows a downward closed family of
permitted choices at each node, for example separate capacities
on several links, provided that omitting a write does not change
future replies or resources.

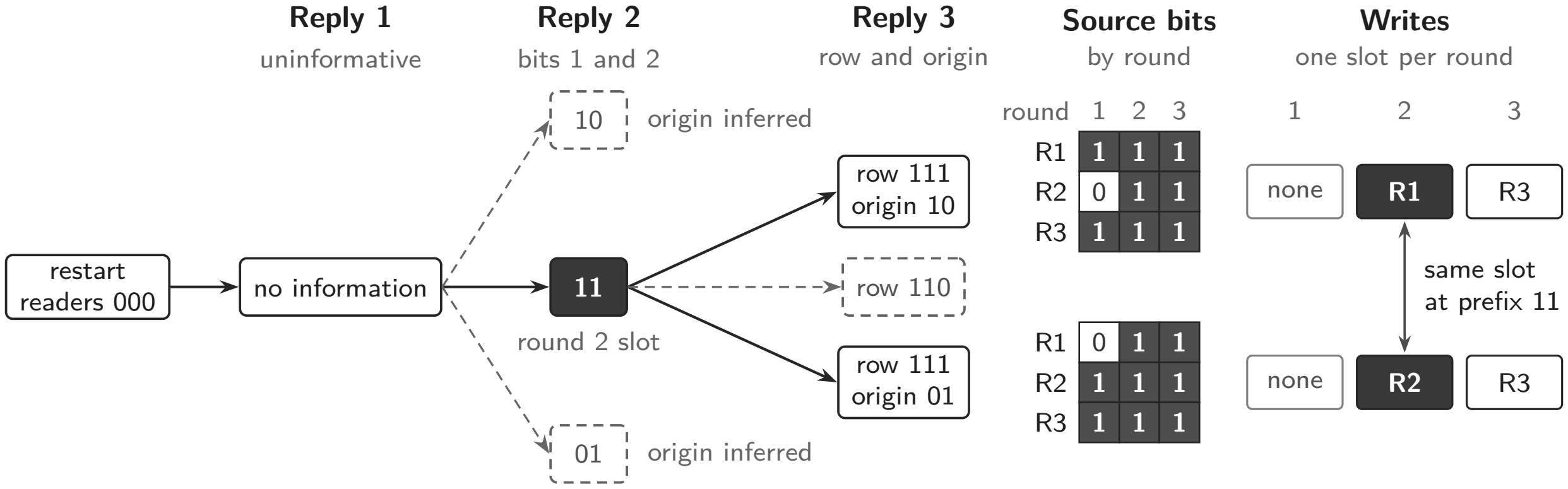
\begin{figure*}[!t]
\begingroup\centering\begin{equation*}
\begin{tikzpicture}[x=1cm,y=1cm,
  every node/.style={font=\sffamily\footnotesize,text=black!88},
  fhead/.style={font=\sffamily\small\bfseries,text=black!88,inner sep=0pt},
  fsub/.style={font=\sffamily\footnotesize,text=black!60,inner sep=0pt},
  fstate/.style={draw=black!85,fill=white,rounded corners=2pt,line width=.7pt,
    align=center,inner xsep=4pt,inner ysep=2.5pt,minimum height=6mm},
  ffocus/.style={fstate,fill=black!78,text=white,minimum width=8mm,
    font=\sffamily\footnotesize\bfseries},
  fghost/.style={fstate,draw=black!62,densely dashed,text=black!68,minimum width=8mm},
  flink/.style={-{Stealth[length=2mm,width=1.4mm]},draw=black!85,line width=.8pt},
  fglink/.style={-{Stealth[length=2mm,width=1.4mm]},draw=black!60,
    densely dashed,line width=.6pt},
  fone/.style={draw=black!85,fill=black!70,text=white,minimum size=4.2mm,
    inner sep=0pt,line width=.5pt,font=\sffamily\footnotesize\bfseries},
  fzero/.style={draw=black!85,fill=white,text=black!80,minimum size=4.2mm,
    inner sep=0pt,line width=.5pt},
  fslot/.style={draw=black!50,fill=white,text=black!68,minimum width=10mm,
    minimum height=5.6mm,inner sep=0pt,rounded corners=1.5pt,line width=.6pt},
  fdue/.style={fslot,draw=black!85,text=black!88},
  fhot/.style={fslot,draw=black!85,fill=black!78,text=white,
    font=\sffamily\footnotesize\bfseries}]
% column heads
\foreach \x/\hd/\sb in {3.6/Reply 1/uninformative,
    6.2/Reply 2/bits 1 and 2,
    9.5/Reply 3/row and origin,
    11.97/Source bits/by round,
    14.75/Writes/one slot per round}{
  \node[fhead] at (\x,2.8) {\hd};
  \node[fsub] at (\x,2.4) {\sb};
}
% observation tree
\node[fstate] (r) at (0.95,0) {restart\\readers 000};
\node[fstate] (n1) at (3.6,0) {no information};
\node[fghost] (u) at (6.2,1.75) {10};
\node[ffocus] (m) at (6.2,0) {11};
\node[fghost] (d) at (6.2,-1.75) {01};
\node[fstate] (la) at (9.5,1.0) {row 111\\origin 10};
\node[fghost] (l0) at (9.5,0) {row 110};
\node[fstate] (lb) at (9.5,-1.0) {row 111\\origin 01};
\draw[flink] (r) -- (n1);
\draw[flink] (n1) -- (m);
\draw[fglink] (n1.east) -- (u.west);
\draw[fglink] (n1.east) -- (d.west);
\draw[flink] (m.east) -- (la.west);
\draw[flink] (m.east) -- (lb.west);
\draw[fglink] (m) -- (l0);
\node[fsub,anchor=west] at ([xshift=2mm]u.east) {origin inferred};
\node[fsub,anchor=west] at ([xshift=2mm]d.east) {origin inferred};
\node[fsub,anchor=north] at ([yshift=-1.5mm]m.south) {round 2 slot};
% true source bits of the two histories through 11 with third bit 1
\node[fsub,anchor=east] at (11.25,1.85) {round};
\foreach \col in {1,2,3}
  \node[fsub] at (11.13+0.42*\col,1.85) {\col};
\foreach \yc/\initial in {1.0/{1,0,1},-1.0/{0,1,1}}{
  \foreach \bit [count=\row] in \initial {
    \node[anchor=east,inner sep=0pt] at (11.22,\yc+0.84-0.42*\row) {R\row};
    \ifnum\bit=0\relax
      \node[fzero] at (11.55,\yc+0.84-0.42*\row) {0};
    \else
      \node[fone] at (11.55,\yc+0.84-0.42*\row) {1};
    \fi
    \foreach \col in {2,3}
      \node[fone] at (11.13+0.42*\col,\yc+0.84-0.42*\row) {1};
  }
}
% the only schedules that pass the round 3 test
\foreach \col/\x in {1/13.6,2/14.75,3/15.9}
  \node[fsub] at (\x,1.85) {\col};
\node[fslot] at (13.6,1.0) {none};
\node[fhot] at (14.75,1.0) {R1};
\node[fdue] at (15.9,1.0) {R3};
\node[fslot] at (13.6,-1.0) {none};
\node[fhot] at (14.75,-1.0) {R2};
\node[fdue] at (15.9,-1.0) {R3};
\draw[{Stealth[length=1.8mm,width=1.3mm]}-{Stealth[length=1.8mm,width=1.3mm]},
  draw=black!70,line width=.7pt] (14.75,0.69) -- (14.75,-0.69);
\node[anchor=west,align=left,inner sep=0pt] at (14.95,0) {same slot\\at prefix 11};
\end{tikzpicture}
\end{equation*}\par\endgroup
\caption{The two highlighted executions ending in \(111\) give
the same second reply \(11\) but require different writes in that
round. Only the last reply reveals which of the first two
bits was one from the start. Rows R1 through R3 show the source
bits over the three rounds. The two leaves with final row \(110\)
are grouped.}
\label{fig:causal}
\end{figure*}

Figure~\ref{fig:causal} illustrates why it can be misleading to
schedule the writes on each path separately. Three readers each
display one bit, initially zero. We have one write per round and
a common deadline of three rounds.
At the source the first two bits start at \(10\) or \(01\).
The zero may change to one and then stays one. The third bit is
an unknown constant. The prescribed first probe tells us nothing,
the second returns the first two bits and the third returns the
whole row together with an immutable record of the original pair.

On a second reply of \(11\), the labels \((1,1)\) and \((2,1)\)
are both eligible. If the third bit is one, it needs the last
slot since we have no earlier witness for it. That leaves the
second slot for whichever bit was one from the start. Each leaf
admits a schedule, including those on which the pair never changed.
The two highlighted leaves with final row \(111\), however, require
conflicting choices at the same node.

\paragraph{Delayed visibility.}
Suppose a write for \(i\) becomes visible within \(\delta_i\)
rounds, publication is in order and all writes can incur their
maximum delays together. The observer consumes a slot and needs a
witness when it \emph{issues} the write. Keep demands at \(d_i\),
but count only labels through \(d_i-\delta_i\) toward their
coverage. Maximum delay proves necessity. On a path constant
through \(d_i\), every subsequent eligible write up to the test
also carries the required value, proving sufficiency. With
self-loop extensions and independent initial copies this amounts
to shortening the first deadlines. A nonpositive remaining deadline
leaves no time for a required write. If the witness is needed only
by installation, a fixed minimum delay can let a speculative write
acquire a witness in transit.

\subsection{An exact deadline for a common view}

When search and reporting both display the price, learning enough
to write it at one reader also gives a witness for the other.
We can then work backwards from the readers' deadlines to find
how soon that evidence must arrive.

Let all readers copy the same nonconstant view \(f\) on a finite
graph. Every vertex is an allowed start and has a self-loop.
Each probe is a total deterministic function of the current
vertex. The source takes one edge before the next probe.
The same finite menu of probes is available in every round,
including at the start of each new block. The family \(\family\)
of initial copy vectors is now independent of the source path,
though the copies may be correlated with one another. We return
to immediate visibility.

For each attainable value \(v\), the readers that could need a
write if the view stays at \(v\) form the set
\[
 U_v=\{i:\exists y\in\family,\ y_i\ne v\}.
\]
Ignore empty sets and sort the deadlines in each remaining set as
\(d_{v,1}\le\cdots\le d_{v,|U_v|}\). Even if no initial vector
has all these copies wrong together, the observer must cover each
possibility. On a path constant at \(v\), the first \(j\) readers
need \(j\) writes by \(d_{v,j}\), taking at least
\(\lceil j/b\rceil\) rounds. Since the observer can use a reply
in the round it arrives, it must have a witness by round
\begin{equation}\label{eq:evidence}
 a_v=\min_{1\le j\le |U_v|}
       \bigl(d_{v,j}-\lceil j/b\rceil+1\bigr).
\end{equation}
Any compatible path avoiding \(v\) would preclude that witness.

\begin{theorem}[Time to observe]\label{thm:critical}
First deadlines are attainable exactly when every required \(a_v\)
is positive and one probe tree separates, by depth \(a_v\), all
paths constant at \(v\) so far from all paths avoiding \(v\)
so far. Separation means that the two sets of reply prefixes
are disjoint.
\end{theorem}
\begin{proof}
Fix an index \(j\) attaining the minimum. A nonpositive \(a_v\)
leaves fewer than \(j\) slots in total by \(d_{v,j}\). Otherwise
suppose a path constant at \(v\) and a path avoiding \(v\) give the
same first \(a_v\) replies. No write of \(v\) was eligible in those
rounds. Extend the constant path by self-loops through \(d_{v,j}\).
Only \(b(d_{v,j}-a_v)<j\) slots remain. Every initial copy vector
is possible on this same path, so each of the first \(j\) readers
must receive \(v\) under the same sequence of decisions.

For sufficiency, wait until the replies allow a path constant at
some relevant \(v\) and exclude every path avoiding \(v\). Begin
writing \(v\) to \(U_v\) in deadline order. No other constant value
is then possible. A constant prefix ruled out by a reply cannot
become possible again. On any path needing \(v\) through \(d_{v,j}\),
the observer therefore starts by \(a_v\). The \(j\)th write fits
by~\eqref{eq:evidence}. Even if the source later changes, all these
writes retain their witnesses.
\end{proof}

In particular, suppose \(m\) copies with arbitrary initial answers
share a deadline \(d\). Let \(k\) be the minimum depth of a single
experiment that separates constant from avoiding paths for every
attainable value. We need one experiment because we do not yet know
which price will hold. Writing \(c=\lceil m/b\rceil\) and substituting
\(|U_v|=m\) into~\eqref{eq:evidence} gives \(d-c+1\ge k\). For
finite \(k\) the best common first deadline is therefore \(k+c-1\).

\paragraph{What the restart record buys.}
Suppose the only possible prices are \(A\) and \(B\) and every
reader initially holds one of them. Let \(\mathcal U\) be the family
of sets of readers that could hold \(B\) according to the record. If the source price is \(A\), every reader in
\(\bigcup\mathcal U\) could be wrong. For \(B\), the potentially
wrong readers are those outside \(\bigcap\mathcal U\). Avoiding
one price means being constant at the other, so the same experiment
distinguishes both cases. The optimal common first deadline is
\begin{equation}\label{eq:recordtime}
 k-1+\left\lceil
 \frac{\max\{|\bigcup\mathcal U|,\ m-|\bigcap\mathcal U|\}}{b}
 \right\rceil .
\end{equation}
Consider four copies (two at each price) and one write per round.
If all we know is the count, any of the four could need either
price, giving a deadline of \(k+3\). With three possible records
we can save one round. Write \(12\) for the pair \(\{1,2\}\) of
readers holding \(B\) and group the six pairs into
\(\{12,13\},\{14,24\},\{23,34\}\). For example, the first record
tells us that reader one holds \(B\) and reader four holds \(A\).
Each record gives a nonempty intersection and a union of size at
most three, as required for \(k+2\). These conditions permit at most
two distinct pairs per record, so three records are necessary.
Meeting \(k+1\) requires all six, one for each pair. The calculation
assumes the observer knows the pair before encoding it. A lost
response can leave it uncertain even then.

\subsection{Keeping the copies current}\label{sec:continuous}

On a restart we know when to begin the experiment. A later price
change can occur halfway through it, without the observer learning
when the new price took effect. We now test agreement at the end of
\emph{every} stable window of length \(L\), still allowing a witness
from any probe since restart.

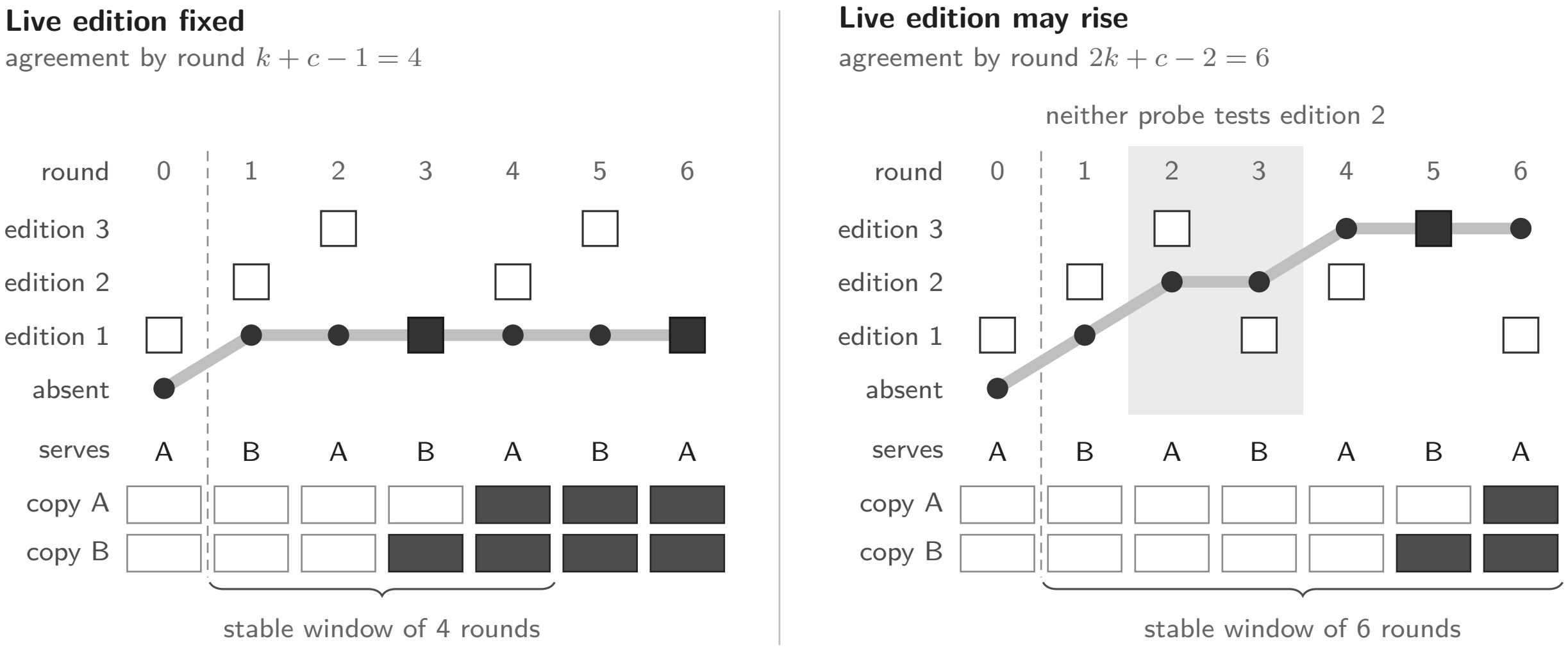
\begin{figure*}[!t]
\begingroup\centering\begin{equation*}
\begin{tikzpicture}[x=1cm,y=1cm,
  every node/.style={font=\sffamily\footnotesize,text=black!88},
  fhead/.style={font=\sffamily\small\bfseries,text=black!88,inner sep=0pt,anchor=west},
  fsub/.style={font=\sffamily\footnotesize,text=black!60,inner sep=0pt},
  frow/.style={font=\sffamily\footnotesize,text=black!70,inner sep=0pt,anchor=east},
  fmiss/.style={draw=black!80,fill=white,line width=.6pt,minimum size=3.6mm,inner sep=0pt},
  fhit/.style={draw=black!90,fill=black!80,line width=.6pt,minimum size=3.6mm,inner sep=0pt},
  fsrc/.style={circle,fill=black!80,minimum size=2.2mm,inner sep=0pt},
  ftrail/.style={draw=black!25,line width=3.4pt,line join=round,line cap=round},
  foff/.style={draw=black!45,fill=white,line width=.5pt,minimum width=7.6mm,
    minimum height=3.8mm,inner sep=0pt},
  fon/.style={draw=black!85,fill=black!70,line width=.5pt,minimum width=7.6mm,
    minimum height=3.8mm,inner sep=0pt},
  fbrace/.style={decorate,decoration={brace,mirror,amplitude=4pt},
    draw=black!70,line width=.6pt},
  fstart/.style={draw=black!45,densely dashed,line width=.5pt}]
\draw[black!25,line width=.5pt] (8.2,5.95) -- (8.2,-0.6);
% left panel: a live edition cannot change
\begin{scope}
  \node[fhead] at (0.2,5.85) {Live edition fixed};
  \node[fsub,anchor=west] at (0.2,5.45) {agreement by round $k+c-1=4$};
  \foreach \y/\lab in {4.3/round,3.7/edition 3,3.15/edition 2,2.6/edition 1,
      2.05/absent,1.4/serves,0.85/copy A,0.35/copy B}
    \node[frow] at (1.3,\y) {\lab};
  \foreach \rr/\who in {0/A,1/B,2/A,3/B,4/A,5/B,6/A}{
    \node[fsub] at (1.85+0.9*\rr,4.3) {\rr};
    \node at (1.85+0.9*\rr,1.4) {\who};
  }
  \draw[fstart] (2.3,4.5) -- (2.3,0.1);
  \draw[ftrail] (1.85,2.05) -- (2.75,2.6) -- (7.25,2.6);
  \foreach \rr/\q in {0/1,1/2,2/3,4/2,5/3}
    \node[fmiss] at (1.85+0.9*\rr,2.05+0.55*\q) {};
  \foreach \rr in {3,6}
    \node[fhit] at (1.85+0.9*\rr,2.6) {};
  \foreach \rr/\lv in {0/0,1/1,2/1,4/1,5/1}
    \node[fsrc] at (1.85+0.9*\rr,2.05+0.55*\lv) {};
  \foreach \rr in {0,...,3} \node[foff] at (1.85+0.9*\rr,0.85) {};
  \foreach \rr in {4,5,6} \node[fon] at (1.85+0.9*\rr,0.85) {};
  \foreach \rr in {0,1,2} \node[foff] at (1.85+0.9*\rr,0.35) {};
  \foreach \rr in {3,...,6} \node[fon] at (1.85+0.9*\rr,0.35) {};
  \draw[fbrace] (2.32,0.05) -- (5.88,0.05);
  \node[fsub] at (4.1,-0.42) {stable window of 4 rounds};
\end{scope}
% right panel: a live edition may rise
\begin{scope}[shift={(8.6,0)}]
  \fill[black!8] (3.2,1.78) rectangle (5.0,4.55);
  \node[fsub] at (4.1,4.85) {neither probe tests edition 2};
  \node[fhead] at (0.2,5.85) {Live edition may rise};
  \node[fsub,anchor=west] at (0.2,5.45) {agreement by round $2k+c-2=6$};
  \foreach \y/\lab in {4.3/round,3.7/edition 3,3.15/edition 2,2.6/edition 1,
      2.05/absent,1.4/serves,0.85/copy A,0.35/copy B}
    \node[frow] at (1.3,\y) {\lab};
  \foreach \rr/\who in {0/A,1/B,2/A,3/B,4/A,5/B,6/A}{
    \node[fsub] at (1.85+0.9*\rr,4.3) {\rr};
    \node at (1.85+0.9*\rr,1.4) {\who};
  }
  \draw[fstart] (2.3,4.5) -- (2.3,0.1);
  \draw[ftrail] (1.85,2.05) -- (2.75,2.6) -- (3.65,3.15) -- (4.55,3.15)
    -- (5.45,3.7) -- (7.25,3.7);
  \foreach \rr/\q in {0/1,1/2,2/3,3/1,4/2,6/1}
    \node[fmiss] at (1.85+0.9*\rr,2.05+0.55*\q) {};
  \node[fhit] at (6.35,3.7) {};
  \foreach \rr/\lv in {0/0,1/1,2/2,3/2,4/3,6/3}
    \node[fsrc] at (1.85+0.9*\rr,2.05+0.55*\lv) {};
  \foreach \rr in {0,...,5} \node[foff] at (1.85+0.9*\rr,0.85) {};
  \node[fon] at (7.25,0.85) {};
  \foreach \rr in {0,...,4} \node[foff] at (1.85+0.9*\rr,0.35) {};
  \foreach \rr in {5,6} \node[fon] at (1.85+0.9*\rr,0.35) {};
  \draw[fbrace] (2.32,0.05) -- (7.68,0.05);
  \node[fsub] at (5.0,-0.42) {stable window of 6 rounds};
\end{scope}
\end{tikzpicture}
\end{equation*}\par\endgroup
\caption{A listing becomes available immediately after the test
of edition one. With three editions and one write per round, the
two copies need four rounds in the fixed case and six if the
edition can increase. The paths shown delay the first hit under
cyclic tests. In rounds two and three on the right the probes
test editions three and one while the listing stays at two.
By the time we test two it has advanced to three. Dots trace the
listing, filled squares mark hits and empty squares mark misses.
Shaded cells below show which copies have become live.}
\label{fig:rolling}
\end{figure*}

\begin{theorem}[Continuous service]\label{thm:rolling}
For arbitrary initial copies and finite \(k\), the least rolling
deadline \(L^*\) satisfies
\[
       k+c-1\ \le\ L^*\ \le\ 2k+c-2 .
\]
Both endpoints occur for every positive \(k,m,b\).
\end{theorem}
\begin{proof}
The first window gives the lower bound. For the upper bound repeat
a depth-\(k\) experiment in consecutive blocks of \(k\) rounds.
At the end of a block, if some value could have held throughout
it, record that value. Separation makes it unique and gives it a
witness. Otherwise retain the previously recorded value, if any.

Divide the copies into \(c\) groups of at most \(b\) each. Starting
with the last round of the first block, visit one group per round
in cyclic order and write the latest recorded value if there is one.
Even if a stable window starts just after a block begins, its first
\(2k-1\) rounds contain a whole block. From that block's end until
the window closes, every write carries the right value. Counting
the last round of the block, \(c\) rounds suffice for all groups.

To see why both bounds are sharp, consider a book with \(k\)
editions numbered \(1,\ldots,k\) (Figure~\ref{fig:rolling}).
The catalog lists at most one edition at a time. A probe tests
for one particular edition, but the readers display only whether
the book is available. Any edition can appear after an absence
or disappear. While the book remains available, the edition must
stay fixed in the first example and may increase in the second.

In both examples a single pass testing \(1,\ldots,k\) in order
suffices. If a continuously available listing escapes the first
\(j\) tests, its edition must exceed \(j\) by the \(j\)th test.
Fewer than \(k\) probes on the all-negative branch can miss a
fixed edition. Thus the minimum depth is \(k\) in both examples.
With fixed editions, test cyclically and use the last \(k\)
replies in each round. A hit witnesses availability and \(k\)
misses witness absence. Every stable window of \(k\) probes
therefore supplies the right answer. Cycling through the groups
gives the deadline \(k+c-1\).

For increasing editions, follow any policy on an absent source
until all copies must remain absent. Pick a block of \(k-1\)
probes sufficiently late to leave at least \(k-1\) rounds of
agreement before the block. Some edition \(j\) is untested in it.
Begin a continuously available interval \(j-1\) rounds before the
block. During those preceding rounds choose in turn from
\(\{1,2\},\{2,3\},\ldots,\{j-1,j\}\), avoiding the current
probe. Stay at \(j\) through the block. In the following \(k-j\)
rounds choose from \(\{j,j+1\},\ldots,\{k-1,k\}\) in the
same way. These choices never decrease and hide the listing for
\(2k-2\) rounds. Decisions up to then coincide with the absent
execution. All \(m\) copies still require correction, costing
another \(c\) rounds. When \(k=1\) only the service cost remains.
\end{proof}

In these two examples even an exact record of the initial copies
cannot improve the worst rolling deadline. We can wait for agreement
on absence before hiding either a fixed untested edition for
\(k-1\) rounds or the increasing sequence above.

We can still obtain the savings in~\eqref{eq:recordtime} on the
first repair. Probe cyclically, using complete blocks for increasing
editions and the last \(k\) probes for fixed editions. When the first
experiment finishes, order the copies so that those that could need
its result come first. Pack them into groups of up to \(b\) in that
order and keep the same rotation thereafter. If the view is stable
from the start through the first deadline, every result in that
interval agrees. The rotation still visits every group within \(c\)
rounds, preserving the rolling guarantee.

\paragraph{One execution under three contracts.}
Return to the four copies in~\eqref{eq:recordtime}, now taking
\(B\) to mean that the book is available. Suppose the record is
\(\{12,13\}\) and readers one and three actually show the book
as available. Allow two editions whose numbers may increase and
one write per round. The probes alternate \(1,2,1,2,\ldots\).

The listing is absent through round five. Two misses certify a
past absence, so in round two the observer begins writing absence
to copies \(1,2,3,4\) in that order. The write to copy two is
redundant on this path, but the record also allows \(12\). Copy
three changes in round four, just in time for the first deadline.

The book appears at edition one in round six, when we test two.
By the time we test one in round seven, it has advanced to edition
two, where it stays.
The hit in round eight lets the same rotation update copies
\(3,4,1,2\) by round eleven, the end of the six-round window
beginning in round six.

If removal requires current certainty, even the first removal
is illegal. Absence in round one followed by edition one in round
two gives the same replies. More generally, for \(k>1\), suppose
the restart record allows a present copy. On an all-absent source
every finite deadline fails under this stronger rule. At any prefix
the listing could have been absent until the last probe and then
appeared in an edition that probe did not test. A complete block
of misses certifies a past absence while leaving the current
availability unknown.

\section{What an observation permits}\label{sec:probes}

A data source need not return a whole record in one atomic call. A
service endpoint or filtered view may expose separate queries for
attributes or predicates while updates continue between calls. At
the end of Section~\ref{sec:tree} the edition number could only
increase while a book stayed available. Suppose now that the shop
can switch freely between a red edition and a blue one, listing at
most one at a time and offering a separate query for each. Once the
row settles, checking both tells us whether it is red, blue or absent.

Suppose neither query returns the book. Absence is the only
\emph{fixed} row consistent with both replies. Yet the shop could
have offered blue when we checked for red and switched to red by
the time we checked for blue. Removing the book from the index
would then have no witness. The same problem arises even if we
give up the witness requirement and ask only for convergence on
the availability bit. The shop can keep offering whichever edition
we are about to miss. The bit stays fixed at one and we see
exactly the replies of an empty catalog.

We can thus maintain the full row whenever it settles and still
fail to maintain one bit of it when that bit settles. To apply the
separation argument of Theorem~\ref{thm:critical} we need to specify
which alternatives a probe must distinguish.

\subsection{Two experiments}

\given{The source starts at any vertex of a finite graph and takes
one edge between successive probes. Every vertex has a self-loop.
At each step the observer chooses one probe from a finite menu of
total deterministic functions, repeatable without side effects.
It sees only the replies. Initial copies are arbitrary and independent
of the source. We can replace each answer independently,
immediately and at no cost. No other writer interferes.}

Occurrence and stability refer to the vertices at probe instants.
We can represent waiting one step by including a constant probe.
For a nonconstant view \(f\) and each attainable value \(v\), put
\(X_v=\{x:f(x)=v\}\). A path within \(X_v\) can visit many states,
as when the color changes but availability stays fixed.

An experiment is a finite tree. Each internal node specifies a probe
and has a child for every possible reply, even one inconsistent with
both hypotheses. A leaf ends the experiment. The tree \emph{separates}
disjoint domains \(A,B\) if a path confined to \(A\) and a path
confined to \(B\) cannot reach the same leaf with identical replies.
Each path can start anywhere in its domain.

For a settled row, we can compare absence with red and absence with
blue in separate experiments. To witness absence we must rule out
\emph{every} continuously live path, including those that switch
colors, in a single experiment. A \emph{rotation} runs the full list
of required experiments for each view in turn, without interrupting
an experiment to probe another view.

\begin{theorem}[From finite experiments to continuous replication]
\label{thm:probe}
For finitely many nonconstant views, the following conditions are
necessary and sufficient, applied to each view separately.
\begin{enumerate}[label=\textup{(\alph*)}]
\item Convergence requires a separating experiment for \(X_v,X_w\)
for each \(v\ne w\).
\item Convergence with witnessed replacements requires a separating
experiment for \(X_v,\all\setminus X_v\) for every \(v\).
\end{enumerate}
If every rotation of the required experiments uses at most \(L\)
probes, with \(L\ge1\), a policy can meet the corresponding
contract with stable-window deadline at most \(2L-1\).
\end{theorem}

\begin{proof}
First consider one nonconstant view.
Suppose a required pair of domains has no separating experiment.
Fix a policy, a common initial state of the observer and an initial
reader answer different from \(v\). For each \(n\), unfold the
policy into a tree of depth \(n\). Its write decisions are determined
by the replies so far. We can represent an idle step by ignoring
the answer to an arbitrary probe. If no probe is available, two
stationary histories with different view values already defeat
the policy.

At every depth there are two paths confined to the respective domains
giving identical replies to this policy. These pairs form a finitely
branching tree closed under prefixes. From the root choose at each
step a child admitting arbitrarily long extensions. The resulting
infinite paths give identical reader traces. In (a) those traces must
eventually show different values. In (b) the first must eventually
show \(v\), which requires a replacement. On the second path that
replacement has no witness. Either conclusion is impossible. This
argument allows the observer to use unbounded memory.

For sufficiency in (a), run the pairwise experiments for a view
consecutively, allowing every vertex at the start of each. At the
end of the pass, if a value could have held throughout, write
that value. At most one qualifies, since any two would have
survived the experiment separating that pair. If the view remained
constant, its value qualifies. The policy may also write a value
that never occurred, as when both color queries miss during the
switch from blue to red.

For (b), run the experiment for each \(X_v\) against its complement.
Write \(v\) whenever the replies exclude all paths that avoided
\(v\) throughout that experiment. Then the actual path must have
visited \(X_v\), even if it also left \(X_v\). If the view stayed
at \(v\), separation forces this write.

Now rotate complete passes for the views. Any window of \(2L-1\)
probes contains a whole rotation begun within the window. For each
view stable throughout the window, that rotation establishes agreement
and subsequent tests preserve it through the end. This also gives
convergence.
\end{proof}

A constant view needs no information. We can install its value
immediately for plain convergence. If we require a witness, the
first probe suffices, even a constant one. Without any probe
there is no observation instant to witness the replacement of
an incorrect initial answer.

We run each experiment without interruption because even one extra
step can change what two replies imply. Suppose the source can stay
put or advance along \(B\to C\to D\), with an additional isolated
state \(A\). Two probes miss on precisely \(\{A,B\}\) and
\(\{A,D\}\), respectively. Consecutive misses in this order
establish \(A\). Insert a probe for another reader between them
and the path \(B,C,D\) can give both misses.

The construction allows distinct witnesses for different views.
If a reader needs a coherent vector, we can treat the vector as
one view and require a witnessed replacement, accounting for the
cost of publishing the whole vector. Plain convergence could allow
a vector that never occurred. A component such as availability may
also settle while the vector keeps changing, in which case we need
to retain its own agreement test if we want it kept current.

\subsection{How to decide separation}

For fixed domains this is an adaptive distinguishing experiment
in finite-state testing~\cite[Definitions~3.1 and 3.4]{turker2023}.
Make a machine for each domain, with every vertex an allowed start.
On input \(p\) at \(x\), the machine outputs \(p(x)\) and follows
any edge within its domain. A reply sequence remains ambiguous as
long as both machines can produce it. We specialize the construction
on pairs of subsets in~\cite[Sections~2 and~4]{kushik2016}.

Track the possible current vertices in each domain, starting
with \((A,B)\). For \(P\subseteq A\) the possible vertices after
reply \(z\) to probe \(p\) and one transition are
\[
 T_A(P,p,z)=
 \{x'\in A:\exists x\in P,\ p(x)=z,\ x\to x'\}.
\]
Define \(T_B\) analogously. A pair with an empty component wins
immediately, since we can rule out that domain. A pair \((P,Q)\)
with both sets nonempty wins in at most \(j+1\) steps if some
probe \(p\) has the following property. For every common reply
\(z\), the pair \((T_A(P,p,z),T_B(Q,p,z))\) wins in at most
\(j\) steps. A reply possible in only one domain ends that branch.

\begin{proposition}[Finite cutoff]\label{prop:depth}
The first winning depth is the shortest worst-case separating length.
If separation is possible it takes at most
\((2^{|A|}-1)(2^{|B|}-1)\) probes.
\end{proposition}
\begin{proof}
Filtering by the reply and following an edge enumerates exactly the
possible next vertices. The last edge is harmless because a self-loop
is always available. Induction on depth thus translates between a first
probe with its subtrees and a winning choice in the recurrence.
Each strict iteration adds at least one pair of nonempty sets and
previously won pairs stay won. Once an iteration adds nothing, no
later one can add anything. Counting pairs of nonempty subsets gives
the bound, which can be restricted to reachable pairs.
\end{proof}

Theorem~\ref{thm:probe} connects this finite test to a reader that
must converge over an unbounded execution. Sensor choice in fault
diagnosis also admits a game formulation~\cite{cassez2010}. Here a
state can return to its former value and the observer need never
report an intermediate visit.

\paragraph{A sharp window.}
Return to the color queries and suppose the shop can switch colors
at most \(b\) times while the book remains continuously available.
The vertex can include the remaining allowance, replenished after
an absence. Alternate red and blue tests and write \emph{live} on
a hit. After \(b+2\) consecutive misses, write \emph{absent}.
A continuously available book would have had to change color
\(b+1\) times to escape those tests. At least one of the probed
states was therefore absent.

\begin{figure*}[!t]
\begingroup\centering\begin{equation*}
\begin{tikzpicture}[
  font=\fontsize{8}{9}\selectfont,
  rd/.style={fill=black!70, text=white},
  bl/.style={fill=black!15, text=black},
  probe/.style={draw=black, rounded corners=2pt, minimum width=1.0cm,
    minimum height=0.4cm, inner sep=1pt},
  bandline/.style={draw=black!80, line width=0.4pt},
  ans/.style={draw=black, fill=white, rounded corners=2pt,
    minimum width=0.75cm, minimum height=0.36cm, inner sep=1pt},
  hit/.style={ans, line width=1.3pt, font=\fontsize{8}{9}\selectfont\bfseries},
  lane/.style={anchor=west, align=left, inner sep=1pt},
  note/.style={anchor=west, align=left, inner sep=1pt},
  guide/.style={draw=black!30, line width=0.4pt, dash pattern=on 1.5pt off 1.5pt},
  cnt/.style={circle, draw=black, fill=white, minimum size=0.42cm, inner sep=0pt},
  flow/.style={-{Stealth[length=4pt,width=3.5pt]}, line width=0.5pt}
]
\path (0,-0.4) rectangle (15,5.05);

\foreach \x in {4.2,6.4,8.6,10.8} \draw[guide] (\x,4.25) -- (\x,0.45);

\node[lane] at (0.1,4.45) {probe color};
\node[probe, rd] at (4.2,4.45) {red};
\node[probe, bl] at (6.4,4.45) {blue};
\node[probe, rd] at (8.6,4.45) {red};
\node[probe, bl] at (10.8,4.45) {blue};
\node[anchor=south, inner sep=1pt] at (4.2,4.7) {probe 1};
\node[anchor=south, inner sep=1pt] at (6.4,4.7) {probe 2};
\node[anchor=south, inner sep=1pt] at (8.6,4.7) {probe 3};
\node[anchor=south, inner sep=1pt] at (10.8,4.7) {probe 4};

\node[lane] at (0.1,3.49) {absent source};
\draw[black!50, line width=0.6pt, line cap=round, dash pattern=on 0.6pt off 2pt]
  (3.1,3.25) -- (11.9,3.25);
\node[ans] at (4.2,3.73) {no};
\node[ans] at (6.4,3.73) {no};
\node[ans] at (8.6,3.73) {no};
\node[ans] at (10.8,3.73) {no};
\node[note] at (12.1,3.49) {four misses possible};

\node[lane] at (0.1,2.39) {live source\\unlimited switches};
\draw[bandline, fill=black!15] (3.1,1.97) rectangle (5.3,2.33);
\draw[bandline, fill=black!70] (5.3,1.97) rectangle (7.5,2.33);
\draw[bandline, fill=black!15] (7.5,1.97) rectangle (9.7,2.33);
\draw[bandline, fill=black!70] (9.7,1.97) rectangle (11.9,2.33);
\node at (4.2,2.15) {blue};
\node[text=white] at (6.4,2.15) {red};
\node at (8.6,2.15) {blue};
\node[text=white] at (10.8,2.15) {red};
\node[ans] at (4.2,2.63) {no};
\node[ans] at (6.4,2.63) {no};
\node[ans] at (8.6,2.63) {no};
\node[ans] at (10.8,2.63) {no};
\node[note] at (12.1,2.39) {four misses possible\\switches unrestricted};

\node[lane] at (0.1,1.29) {live source\\at most two switches};
\draw[bandline, fill=black!15] (3.1,0.87) rectangle (5.3,1.23);
\draw[bandline, fill=black!70] (5.3,0.87) rectangle (7.5,1.23);
\draw[bandline, fill=black!15] (7.5,0.87) rectangle (11.9,1.23);
\node at (4.2,1.05) {blue};
\node[text=white] at (6.4,1.05) {red};
\node at (8.6,1.05) {blue};
\node at (10.8,1.05) {blue};
\node[ans] at (4.2,1.53) {no};
\node[ans] at (6.4,1.53) {no};
\node[ans] at (8.6,1.53) {no};
\node[hit] at (10.8,1.53) {yes};
\node[font=\fontsize{8}{9}\selectfont\itshape] at (9.7,0.68) {budget spent};
\node[note] at (12.1,1.29) {a hit is forced};

\node[lane] at (0.1,0.2) {changes forced\\by the misses};
\node[cnt] (k1) at (4.2,0.2) {0};
\node[cnt] (k2) at (6.4,0.2) {1};
\node[cnt] (k3) at (8.6,0.2) {2};
\node[cnt, line width=1.3pt, font=\fontsize{8}{9}\selectfont\bfseries] (k4) at (10.8,0.2) {3};
\draw[flow] (k1) -- (k2) node[midway, below=1pt] {$+1$};
\draw[flow] (k2) -- (k3) node[midway, below=1pt] {$+1$};
\draw[flow] (k3) -- (k4) node[midway, below=1pt] {$+1$};
\node[note] at (12.1,0.2) {$3>2$ forces absence\\at some probe};
\end{tikzpicture}
\end{equation*}\par\endgroup
\caption{The first three probes can miss the key in all three
histories. With at most two switches per live run, a book available
throughout all four probes must give a hit by the fourth. Four
misses witness absence at some probe, even if the book has already
returned.}
\label{fig:colours}
\end{figure*}
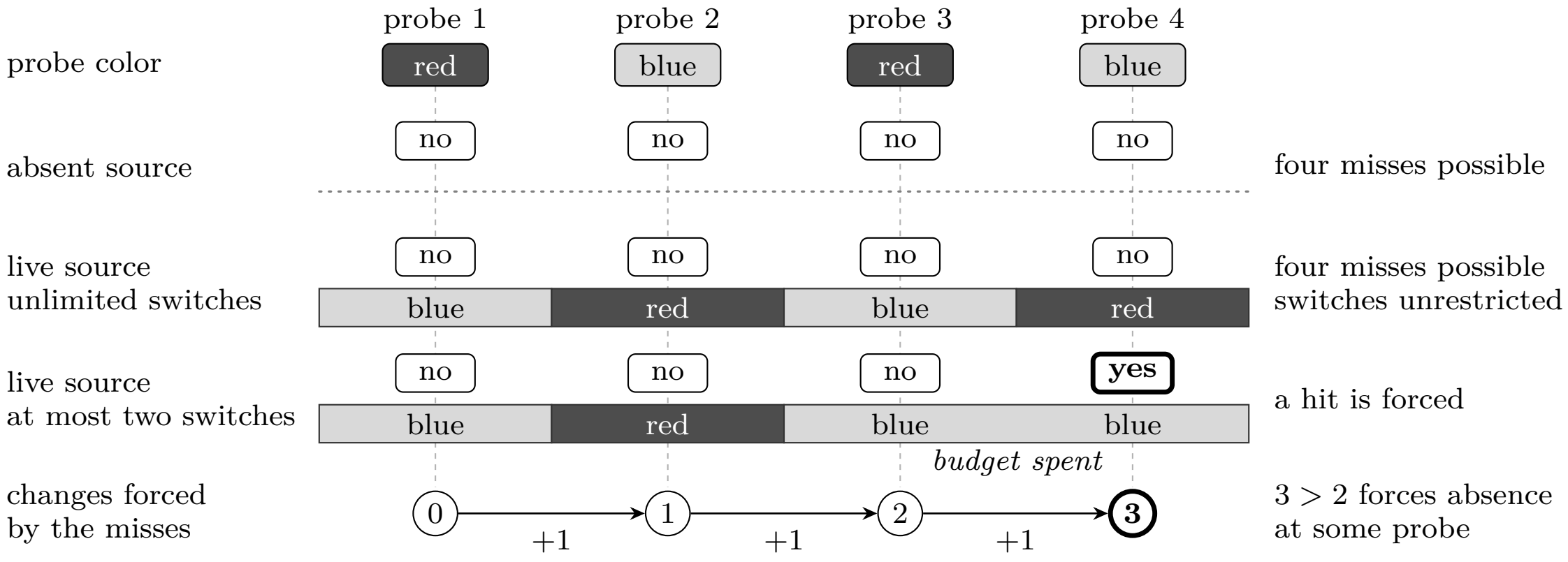

Both writes have witnesses and the rolling deadline is \(b+2\).
A window of that length with the book continuously available
contains a hit, after which too few probes remain to overturn it.
A window of absence gives only misses. Figure~\ref{fig:colours}
shows the fourth probe deciding the case \(b=2\).

To rule out a shorter deadline, follow any deterministic policy
on a sequence of misses. At each of the first \(b+1\) probes
the shop can offer the other color, spending at most \(b\)
switches in total. An absent book gives the same replies. Even
agreement alone therefore takes \(b+2\) steps in the worst case.
This argument counts switches in one uninterrupted period of
availability. A deletion and reinsertion hidden between probes
could reset the allowance.

\subsection{Arbitrary motion}

When the graph is complete, after any ambiguous reply each path
can move to any vertex in its domain. A separating experiment
then exists exactly when a \emph{single} probe gives disjoint
reply sets on the two domains. If every probe admits a common
reply, the paths can always choose vertices producing that reply
as they descend the tree. Consequently, writing
\(R_p(v)=p(X_v)\), the two tests become
\begin{align*}
 &\forall v\ne w\quad \exists p\qquad
 R_p(v)\cap R_p(w)=\varnothing,\\
 &\forall v\quad \exists p\qquad
 R_p(v)\cap\bigcup_{w\ne v}R_p(w)=\varnothing.
\end{align*}
In the second test, a reply in \(R_p(v)\) to the specified
probe gives current certainty of \(v\). The red and blue queries
pass the first test on the three-valued row. They fail the second
for absence, since each miss is also possible with the other
color present. A membership query would settle this ambiguity.
For the availability bit alone the two color queries already fail
the first test, since either can miss a live book.

\paragraph{Random probes.}
Suppose the shop chooses a live color before each private coin
flip. Testing a uniformly random color independently at each
step gives probability \(2^{-r}\) of \(r\) consecutive misses
from a given start. Consider applying this test repeatedly on a
permanently red row. Disjoint blocks of \(r\) probes are independent,
so the probability that at least one of the first \(j\) blocks
contains only misses is \(1-(1-2^{-r})^j\). A policy that deletes
after \(r\) misses will eventually make an unsupported deletion
with probability one, however small the risk in any given block.

\section{Which additional capabilities matter}\label{sec:rights}

\subsection{Minimal permissions for a contract}

When existing read queries cannot meet a freshness or certainty
goal, a team must decide which extra query or write-side hint is
worth adding to the source. Suppose the bookstore can grant a few
additional queries. Even on a frozen row, which ones suffice can
depend on how fast the sinks accept writes.

Freeze the three-state row of Section~\ref{sec:probes}. Search needs
only availability and reporting needs the whole row, both by
round two from unknown initial copies. Allow one probe per round
and require current certainty for each write. The bookstore offers
a whole-row read \(F\) and tests \(A,R,B\) for absence, red and
blue. With two write slots per round, the minimal sets of permissions
are
\[
       \{F\},\quad\{A,R\},\quad\{A,B\},\quad\{R,B\}.
\]
Any two tests determine the row, leaving enough time to update
both copies in round two. A single test can leave two possible
rows even if repeated.

With one write per round, \(\{R,B\}\) no longer suffices.
If the first color query misses, neither view is certain and
only one slot remains for two possibly wrong copies. Starting
with \(A\) lets us write availability in round one. If the book
is absent we also know the row. Otherwise one color test
settles it. Thus tightening the write budget changes which
\emph{source} permissions suffice. Under either budget no single
permission is required in every solution.

Fix the contract, environment and budget. For a finite set \(G\)
of optional permissions, let \(W(P)\) mean that some policy wins
with \(P\subseteq G\). Suppose the permissions are reusable and
independently grantable. Granting one leaves the environment
unchanged and costs nothing until the observer uses it. Then
\(W\) is monotone, since the observer can ignore any additional
permission. The minimal winning sets are
\[
 \mathcal M=\{P: W(P)\ \text{and}\ \forall p\in P,\
                    \neg W(P\setminus\{p\})\}.
\]
Repeated deletion reduces every winning set to a member of
\(\mathcal M\). If this family is empty, the budget and menu
admit no solution. Otherwise its intersection gives precisely
the permissions required in every solution.

Minimality alone tells us little about cost. Two calls using
one permission may cost more than one call using another.
If permissions have prerequisites, minimality requires testing
all proper legal subsets. A rule obliging every writer to take
part changes the allowed histories, so treating it as an optional
query would change the comparison.

\subsection{Classifying all reads on a finite state space}

Two interfaces that solve exactly the same tasks today can
differ once we add the same query to both. Consider a frozen row
with four possible states. One database lets us test for state 1
and for state 2 separately. The other offers a single read returning
1, 2 or \emph{other}. With two calls we can learn exactly the same
things about the row on either database. Now grant both a test for
state 3. On the second database we can use it after \emph{other}
to distinguish 3 from 4. On the first, two misses still leave
two possible states.

For a fixed list of tasks let \(\Obs(P)\) be the vector of feasibility
answers for a menu \(P\) of permissions. Equal vectors give
\emph{direct equivalence}. For \emph{contextual equivalence} require
equal answers after every possible addition to the menu.
\[
 P\sim Q\,\Longleftrightarrow\,
 \Obs(P\cup C)=\Obs(Q\cup C)\quad\text{for every } C\subseteq G .
\]
Contextual equivalence lets us substitute one menu for another
under union. Its classes form a finite join semilattice, with the
empty grant as bottom and \([P]\vee[Q]=[P\cup Q]\). We want to
know which classes we need to generate all the others by union.
A nonbottom class is \emph{join-irreducible} if it cannot be written
as the join of two strictly smaller classes. Every generating set
must contain it, as we can see by considering the last join in a
shortest expression for that class. Conversely, repeatedly splitting
reducible classes terminates and generates every class from the
irreducibles. This gives a unique least set of \emph{classes}.
Many concrete interfaces can represent one class. Agreement on a
test suite alone does not establish a causal simulation at the
same cost.

\given{We allow all deterministic reads on \(n\ge2\) states up to
renaming replies. Each call costs one unit. We test all nonconstant
views and allow independent, immediate writes at no cost. Compare
menus after every extension by such reads.}

Group the states giving the same reply into blocks. A read then
defines a partition and a view defines one in exactly the same
way. A finer read simulates a coarser one by local processing,
since each block of the finer partition lies within one block of
the coarser partition. Discard the constant read. A \emph{split}
is an unordered partition into two nonempty blocks. There are
\(2^{n-1}-1\) splits.

On a frozen database with no deadline, the problem is the classical
one of view determinacy. Offered views
determine a query if any two databases agreeing on those views
must agree on the query answer~\cite{nash2010}. The common
refinement groups states by agreement on all answers, as in the
information order on sets of queries~\cite[Section~III.B]{ahmadian2024}.
With a call budget we may never obtain all those answers. On a
changing row the replies may even describe different states.

\begin{theorem}[Three classifications]\label{thm:classes}
Two menus are contextually equivalent exactly when they agree
on the following invariant for the contract in question.
\begin{enumerate}[label=\textup{(\alph*)}]
\item On a frozen row with no deadline, use the common refinement
of the available partitions.
\item With arbitrary changes, for convergence or for convergence
with witnesses, use the set of splits refined by at least one read.
\item On a frozen row with one call, retain the mutually incomparable
finest partitions after dropping dominated reads.
\end{enumerate}
The last invariant also suffices for comparison across \emph{all}
positive frozen deadlines, including several readers with different
deadlines. In the first two cases the indispensable classes are the
individual splits. In the last they are all single informative reads.
\end{theorem}

\begin{proof}
On a frozen row, reading everything once recovers the common
refinement. Two states in a block answer every experiment identically.
Adding a grant simply refines these blocks by the new answers.
Different refinements can be distinguished by asking for a partition
that one recovers and the other does not. Any partition is the common
refinement of the splits isolating its individual blocks. A split
itself has no strictly coarser informative partition from which we
could generate it.

Under arbitrary changes, the first test at the end of
Section~\ref{sec:probes} asks whether for each pair of value classes
some available split puts them on opposite sides. Indeed, when
the reply sets are disjoint, group all replies possible for the
first value on one side and the remaining replies on the other.
Conversely, a read refining such a split distinguishes the two
values. For the second test the same argument requires each value
class itself to form a side. The sets of available splits thus
suffice and combine by union. Asking for a binary view detects any
missing split under either contract. Every subset of splits can be
offered directly, since a binary read determines no other split.
Hence the two contracts induce the same equivalence relation even
though they can disagree on a particular task.

In one call, a view is feasible precisely when some read refines
it. The feasible partitions form a downward closed set when
we order partitions from coarser to finer. The maximal elements
are precisely the undominated reads. A finer read
can replace a dominated one at any node of an adaptive experiment,
whatever the deadlines. A downward closed set with a single maximal
element cannot be a union of strictly smaller downward closed sets,
since one of them would have to contain that element. Unions of
these single-read classes generate all the others.
\end{proof}

\begin{table*}[!t]
\centering
\begin{minipage}{.75\linewidth}
\small
\caption{Four source states. A direct class records success on the
specified views. A contextual class also tests every added grant.
A generator is an indispensable class under union.}
\label{tab:four}
\begin{tabular*}{\linewidth}{@{\extracolsep{\fill}}lccc@{}}
\toprule
Task family & Direct & Contextual & Generators\\
\midrule
Frozen, one call &346&346&14\\
Frozen, two calls &20&26&7\\
Frozen, three calls or unrestricted &15&15&7\\
Arbitrary changes, convergence &128&128&7\\
Arbitrary changes, witnessed convergence &128&128&7\\
\bottomrule
\end{tabular*}
\end{minipage}
\end{table*}

\paragraph{The penultimate call.}
The two ways of testing for states 1 and 2 account for one of
the distinctions between 20 and 26 classes in Table~\ref{tab:four}.
To see why the difference arises at two calls, let \(B_n\) count
the partitions of an \(n\)-element set, including the constant one.
The observer can always recover the common refinement in \(n-1\)
calls. Whenever two remaining states belong to different blocks,
choose a read distinguishing them. Every reply eliminates at least
one state. With one fewer call, direct and contextual comparisons
can disagree.

\begin{proposition}\label{prop:penultimate}
Start with no information about a frozen row of \(n\ge4\) states.
Fix the budget at \(n-2\) adaptive calls for each view tested
separately, with no earlier obligation. The observer can stop early.
Over all views there are exactly \(B_n+n+1\) direct classes and
\(B_n+2^n-n-1\) contextual classes. The indispensable generators
are again the \(2^{n-1}-1\) splits.
\end{proposition}
\begin{proof}
Call a split separating one state from all the others a singleton
test. If the menu contains any other informative read, use it first.
Its largest block has at most \(n-2\) states, so the remaining
\(n-3\) calls recover the common refinement within that block
by successively splitting candidates. The same argument works
after any additional grant.

We can also read a menu of at most \(n-2\) singleton tests in full.
A menu of \(n-1\) or \(n\) such tests distinguishes every pair
of states but cannot identify the row, since \(n-2\) negative
replies leave at least two states. These \(n+1\) menus give distinct
direct profiles. A missing singleton test cannot be simulated, since
on its state every available test misses and one untested alternative
remains. None of these profiles arises from recovering a common
refinement. Separating every pair would force the discrete partition,
which also identifies the row. All \(B_n\) ordinary profiles are
realized by single reads or the empty menu.

Each ordinary profile determines its common refinement by recording
which pairs some feasible view separates. Among menus containing
a read other than a singleton test, equal refinements still give
equal profiles after every extension. A menu consisting of at most
\(n-2\) singleton tests is itself determined by its refinement,
since the untested states form the unique nonsingleton block.
For sizes zero and one no other realization exists. For each size
\(j\) from two to \(n-2\), we can also offer its refinement as
a single read. Add \(n-1-j\) new singleton tests to both menus.
The first now has \(n-1\) singleton tests and fails to identify
the row. The second succeeds. This gives exactly
\(\sum_{j=2}^{n-2}\binom nj=2^n-2n-2\) additional classes.

Finally, in a partition with at least three blocks we can choose a
union of blocks of size between two and \(n-2\). Take a nonsingleton
block if there is one, or two singleton blocks otherwise. Offer the
corresponding split and the splits isolating each block. The first
split is not a singleton test, so the menu realizes the same
contextual class as the partition. Thus splits generate all menus.
Each split is necessary because every read in a menu is itself an
attainable view and a split has no strictly coarser informative read.
\end{proof}

For the frozen rows of Table~\ref{tab:four}, Appendix~\ref{sec:games}
searches adaptive read trees. For the two rows with arbitrary changes,
it checks the four-state reply criteria against the split classification.
The separate graph search in that appendix uses three source states.

\subsection{Beyond an isolated row}

The color tests presuppose a catalog number. In a changing catalog
we also need to discover new books and find listings that may
survive only in the index.

\paragraph{Addressing an unknown key.}
On an unbounded domain, after any finite sequence of unsuccessful
point reads a new book could still be at an unqueried key.
A known finite set admits a complete scan. An ordered query for
the first \(s\) matching keys after a cursor also tells us, at
its observation instant, that no other key in scope lies between
the cursor and the last key returned. The extent of that interval
depends on the rows. A single pass can miss a later insertion
behind the cursor. Repeated passes suffice for settled rows if
they eventually cover each such row. In an unbounded order a
continual stream of earlier keys can prevent this progress.

\paragraph{Finding and authorizing removals.}
Even a complete inventory of live source keys need never name
an extra key in an existing index. If we cannot enumerate the index
or otherwise cover its key space, we can place an extra at an
untouched key without changing the replies. A finite pass that
leaves such a key cannot certify the absence of extras.

We can find candidates by enumerating a known finite domain,
consulting a retained inventory or scanning the sink.
A fresh authoritative read at the source then tests absence
and a scope rule determines whether that evidence permits removal.
The fresh read avoids relying on an old list of absences. It still
leaves time for an insertion before the removal takes effect.

Even a reliable report can have a narrower meaning than its name
suggests. WebDAV allows a collection member to be reported as
removed when the client loses access~\cite[Section~3.5.2]{rfc6578}.
This may warrant removing the member from that client's view
without establishing that the resource was deleted.

\paragraph{A lost hint and a complete marker.}
Suppose an application commits one edit and loses the hint
identifying the key. Freeze the source at the end of the interval
and allow only point reads, with no other key-dependent replies.
Until the observer reads that key, it sees the same replies as
on an idle source. Over \(n\) known independently mutable keys,
even with at most one persistent edit, the observer must inspect
every key on the idle history to certify agreement. This is the
zero certificate for an OR function~\cite{buhrman2002}.

Suppose instead that each transaction durably marks its changed
keys (including removals) and the observer can close an interval
with no late arrivals. From an exact baseline, reading the \(k\)
distinct marked keys at the frozen endpoint suffices. All \(k\)
reads are necessary if each marked key still admits two independent
endpoint values and no other reply distinguishes them. A marker can
combine several edits without revealing their order or values.

Assigning a timestamp before commit and enforcing commit order
are separate operations~\cite[Sections~2.1 and~2.2]{jensen2001}. A writer
can obtain a smaller timestamp, pause until the cursor advances
past it and commit behind the cursor. The timestamp alone cannot
close the interval.

\paragraph{A quantitative comparison.}
If we can afford to read more than \(k\) keys, a summary of the
touched set may suffice. Suppose the summary depends only on the
set \(S\) of \(k\) touched keys in a closed interval. The observer
has the exact baseline, this summary and point reads of the frozen
endpoint, with no other information. Each touched key can return
to its baseline or take an independent new value.

For each summary run a correct recovery policy with every probe
returning the baseline value. Its probed set must contain every
\(S\) compatible with the summary. Otherwise an unprobed key
could have changed without affecting the replies. With a limit
of \(b\) probes, \(k\le b\le n\), we can enlarge each probed set
to size \(b\). Conversely, given a family of \(b\)-sets covering
all \(k\)-sets, encode one block containing \(S\) and read that
block. The minimum number of summaries is exactly the size of a
smallest such covering, with the familiar counting lower bound
\(\binom nk/\binom bk\)~\cite{schonheim1964,gordon1996}.

Once the all-baseline execution fixes the probe set, the encoding
is precisely the covering step in asymmetric string guessing without
feedback~\cite[Theorem~8]{boyar2015}. This static encoder sees the
entire set \(S\). The bound says nothing about the cost of maintaining
the summary online. A trusted range summary that supplies values
would change the transcript and the bound.

\paragraph{Snapshots and publication.}
The summary argument assumes a frozen endpoint. On a changing
source even a complete list of keys leaves open whether their
values ever held together. Suppose a sink starts at \(00\).
Clients may see only \(00\) and a single replacement pair that
occurred at the source during the refresh. Require eventual
completion at least on a constant source. A common source image
and an atomic sink switch together suffice
(Figure~\ref{fig:cuts}).

To see why these capabilities are incomparable, fix the source at
\(11\). Even with a snapshot, two separately visible writes expose
an intermediate state. Conversely, suppose we have an atomic switch
but only separate source reads. Answer first-bit queries from \(10\)
and second-bit queries from \(01\). The replies match a constant
\(11\) source, although the changing source never holds \(11\).
The switch alone leaves these histories indistinguishable. A single
primitive that acquires and installs a complete image directly
could solve the combined task without giving the observer its own
snapshot.

\section{Reading a changing table}\label{sec:pages}

Return to the initial scan in Figure~\ref{fig:catalog}. A query
for the next hundred rows in primary key order can skip a large
range of unused keys. The number of rows in the table would tell
us how many queries to budget if all pages came from the same
snapshot. We now allow inserts and deletes between page reads.
We first determine how long a scan can take and then ask how
many writes the replies can force at each sink.

\given{The domain consists of \(n\) ordered key positions, at most
\(K\) of which are live at any time, with \(1\le K\le n\). Between
successive observations at most \(a\) previously absent keys
become live. Any number can disappear. Each live key admits at
least two payloads and payloads can change freely. A query returns
the first \(s\ge1\) live rows strictly after a chosen cursor in one
committed image, or all such rows if fewer than \(s\) remain.}

The observer knows the key domain and these bounds. It can place
each cursor at any boundary using all earlier replies, including
payloads. It has no other source of information. In particular,
inserts can fall on either side of the cursor. Even a database
sequence that assigns increasing identifiers can have this
property. Two transactions can obtain consecutive identifiers
and commit in the opposite order.

We first isolate the cost of discovery by allowing immediate
answers for all keys at no charge. At the end of a window we
require the correct answer for every key whose value stayed
constant at the observation instants. Every answer, including
absence, must also have a witness in that window. These witnesses
need not come from the same image.

\paragraph{What a page observes.}
A full page determines the gaps from its cursor through its last
key. A short page also determines the remaining tail, but only
through the upper endpoint actually queried. For the present
contract there is an even simpler way to test a policy. It must
return every key that is live at every probe of the window.
We call such a key continuously live.
Indeed, if such a key is missed, give it either of two constant
payloads during the window. This preserves all the replies, even
when earlier observations determine the cursor. The observer cannot
agree on both paths. Conversely choose any value returned for
each key during the window and answer absent for the rest. Every
unreturned key was absent at some probe. The answer is witnessed
and is right whenever the coordinate was stable. This inference
does not give the primary confirmation required by some deletion
contracts.

\subsection{The size of the apparent catalog}

A lower bound on the number of calls would leave a practical
question unanswered. If a reader accepts only a few prices in
each round, further probes after the initial scan might
eliminate some of the apparent work. We therefore need an
argument that continues to hold after arbitrarily many calls.

Set \(B(t)=\min\{n,K+(t-1)a\}\) for \(t\ge1\) and write
\[
       T=\min\{t\ge1:st\ge B(t)\},\qquad M=B(T).
\]
In any \(t\) consecutive images at most \(B(t)\) distinct keys
can occur. For \(T>1\), minimality gives \(s(T-1)<B(T-1)\le M\),
so \(T=\lceil M/s\rceil\), also true for \(T=1\).

Imagine answering queries from a fixed set of keys, as though
the catalog contained all of them at once. We call this the
\emph{virtual catalog}. Its size can exceed the number of rows
allowed in any one source image. What matters is that for each
key we can find a history in which it was present at every read.
As in Figure~\ref{fig:catalog}, we can use a different history
for each key, provided it explains the entire sequence of replies.

\begin{theorem}[Virtual catalog]\label{thm:page}
Fix a set of positions and reply as if all and only those
positions were live, with arbitrary payloads at each call.
Call the set simulable if, for every finite run of every adaptive
policy and every designated member, there is a legal history
giving those replies and keeping that member continuously live.
A set is simulable exactly when its size is at most \(M\).
The best first discovery deadline is \(T\).
\end{theorem}

\begin{proof}
First scan in increasing order, continuing after the last key of
each full page. A short page or the end of the domain finishes the
scan. Otherwise \(T\) full calls have found \(Ts\) distinct keys,
so the bound \(B(T)\) rules out any further continuously live key.
If a set admits the claimed simulation, this scan must therefore
return every member by \(T\), since each could have persisted.
Any one legal history giving those replies contains at most \(M\)
distinct keys across these calls.

Conversely fix at most \(M\) keys, run the policy on the virtual
replies and reserve a place in every image for the designated
member \(h\). Let \(R_t\) be the keys in reply \(t\) other than
\(h\) and let \(k=K-1\). In any interval of \(\ell\) calls the
union of the requested sets \(R_t\) has size at most
\[
            \min(s\ell,M-1)\le k+(\ell-1)a .
\]
For \(\ell<T\) use \(s\ell<B(\ell)\) and integrality. Otherwise
use \(M\le K+(T-1)a\).

We construct sets \(C_t\) of size at most \(k\) covering the
requests, adding at most \(a\) keys per step. Since we need only
exhibit a history, we may look ahead. Use the next-use ordering
familiar from prefetching and caching~\cite[Rules 1 and 2]{cao1995}.
Initially take up to \(k\) distinct keys needed soonest. At the
next call bring in up to \(a\) missing keys needed soonest, then
keep up to \(k\) of the resulting keys, again in order of next use.
Ignore keys never needed again and break ties arbitrarily.

After call \(t\), the keys still missing among those needed
through \(v\) must fit in the remaining \(v-t\) arrival budgets.
For \(W_{t,v}=\bigcup_{j=t}^v R_j\) maintain, simultaneously for
all \(v\ge t\),
\[
             |W_{t,v}\setminus C_t|\le a(v-t).
\]
The interval inequality gives the initial bound. Put
\(W=W_{t+1,v}\). Members of \(W\) precede all outsiders in the
next-use order, so the number still missing after the update is
\[
 \max\{0,\ |W\setminus C_t|-a,\ |W|-k\}.
\]
The induction hypothesis bounds the second term and the interval
inequality bounds the third by \(a(v-t-1)\). Taking \(v=t\) in
the invariant gives \(R_t\subseteq C_t\). The live set
\(C_t\cup\{h\}\) is a subset of the virtual catalog and contains
every row in the reply. Removing other rows cannot affect the
ordered prefix, even when it ends in a short page. Copy the
virtual payloads onto these sets. The policy receives the same
replies and so chooses the same cursors.

Finally, in fewer than \(T\) calls some member of a catalog of
size \(M\) has not been returned. Designate that member and vary
its price. This proves the discovery lower bound.
\end{proof}

For \(K\le s\) we have \(T=1\). Otherwise \(T=\lceil n/s\rceil\),
except that when \(a<s\) we can take the smaller of this count and
\(\lceil(K-a)/(s-a)\rceil\). For \(K>s\) predetermined linear
cursors always need \(\lceil n/s\rceil\) calls, even on frozen
membership.

Indeed, with fewer calls pick \(h\) outside the first \(s\)
possible positions after each start. A frozen table consisting
of \(h\) and up to \(s\) immediate predecessors hides it.
Any cursor below \(h\) must have at least \(s\) intervening
positions. If there are too few predecessors, no cursor was
below \(h\). Starting fixed pages at consecutive blocks of \(s\)
positions achieves the bound even when rows move.

\subsection{First delivery to several readers}

Suppose now that we have to send the rows to several initially
empty sinks. Each reader subscribes to every key. For
the rest of this section a live row supplies a live value to
every reader, computed from that row alone. Each projection
admits at least two live values per key. If a projected value
is live and unchanged at every observation from round one
through its visible deadline, the reader must show that value
at the deadline. Extra entries may remain.

Each write updates one key at one reader and requires a sample
returned by a query. We assume ordered publication as in
Lemma~\ref{lem:residual}. At a given reader all keys share one
visible deadline and one lag bound. We allow one source call per
round and, for now, unlimited retention. Nonpositive residual deadlines are impossible
since a key can be live at startup.

\begin{theorem}[First deliveries]\label{thm:firstall}
Sort the \(R\ge1\) readers by positive residual deadline,
\(d_1\le\cdots\le d_R\). With \(b\) shared write slots per round,
the deadlines are feasible exactly when
\[
        d_1\ge T,\qquad jM\le b d_j\quad(1\le j\le R).
\]
With separate capacities \(b_j\) the conditions are \(d_1\ge T\)
and \(M\le b_jd_j\) for every \(j\).
\end{theorem}
\begin{proof}
Use fixed prices on \(M\) virtual keys through the last physical
deadline and delay all writes by the maximum allowed at each
reader. For each key some history with those replies makes the key
due at every reader. The observer makes the same decisions
in all those histories. It must therefore issue a write to reader
\(j\) for each of the \(M\) keys by round \(d_j\) to meet the
visible deadline. Discovering them takes at least \(T\)
calls and the first \(j\) readers consume at least \(jM\) slots.

For sufficiency scan forward as in Theorem~\ref{thm:page}.
Suppose the scan returns \(m\le M\) keys. Each arrival supplies
a job for every reader. Serve available jobs in deadline order,
breaking ties by reader number and then arrival order. The scan
releases \(\min(m,st)\) rows through round \(t\). Write \(C_j(t)\)
for the number of writes sent to the first \(j\) readers.
Since they have priority, \(C_j(0)=0\) and
\begin{align*}
 C_j(t)&=\min\{j\min(m,st),C_j(t-1)+b\}\\
       &=\min\{jm,t\min(js,b)\}.
\end{align*}
The second line follows by induction. At \(t=d_j\) both terms
are at least \(jm\). The rule uses only replies received so far
and sends each entry once per reader. If the projection is due,
the sample supplies the correct value and no later write can
overwrite it. Separate budgets follow by
applying the argument to each reader with the same scan.
\end{proof}

A filter that makes a row relevant to only one reader at a time
changes the lower bound. With one position, two disjoint filters
and a full read we can serve the sole interested reader in one
slot even if each reader admits many different live prices.

\paragraph{One more insertion between reads.}
Return to Figure~\ref{fig:catalog}, but allow a million possible
keys. As before, the table contains at most three rows and we
read two at a time. If only one key can enter the table between
successive reads, \(B(2)=4\) and four writes per reader suffice.
If two can enter, then \(B(t)=\min\{n,2t+1\}\) and \(M=n\).
We may now have to write a million rows to each initially empty
sink even though at most three ever coexist.

To see this directly, answer every query as if all one million
keys were present at fixed prices. Pick any key \(h\). At each
read let the table contain just \(h\) and the rows in that
reply. This takes at most two additions between reads. Removing
all other rows cannot change the rows returned by that query. Thus any
one of the million keys could have persisted, however the
observer chooses its cursors.

\paragraph{A row count or an end marker.}
Suppose the database also tells us how many rows the whole
table contains on the snapshot used for each page. We would
still need the million writes. In fact, the same first deadlines
in Theorems~\ref{thm:page} and~\ref{thm:firstall} hold for all
parameters with this additional information.

Answer from the \(M\)-key virtual catalog and report \(K\) on
every call. To justify the count, take the history for any
designated key in Theorem~\ref{thm:page}. Since \(M\ge K\),
we can fill its first image to \(K\) rows from the catalog.
At each step replace just enough rows outside the next image of
the original history to include that entire next image, keeping
the table size at \(K\). At most \(a\) additions suffice since
the preceding image was covered and the next image has at most
\(K\) rows. The resulting
table still contains the requested prefix and no keys outside
the catalog. It gives exactly the same page and now also gives
the promised count.

Consider instead a single bit that tells us whether more rows
follow the page in that snapshot. Suppose \(K=s+1\) and
\(n\ge s+2\), with keys numbered from 1. If the initial deadline
allows up to \(n-s\) page reads and time to drain \(K\) writes
per reader, the minimum worst-case number of writes per reader
is now \(K\), regardless of the insertion bound. In the
million-key example it falls to three.

Start just after key 1. If the reply exhausts the range, send
the returned rows. Read from the beginning and send only key 1
if present. This covers every key that could have persisted.

Otherwise the \(s\) returned rows and at least one more must
all follow the cursor. Together they account for the entire
table. Save the first row returned and query just after its
key. Whenever the bit says more rows remain, replace the saved
row with the new first row and advance in the same way. At
that read no key smaller than the saved one was live, so none
could have persisted.
As soon as the range is exhausted, send the saved row and the
final page. A static table of \(K\) rows forces all \(K\) writes.

Each advance moves the cursor at least one position, to at most
\(n-s\). The policy therefore uses at most \(n-s\) calls, which
can exceed \(T\). For \(n=s+2\) and \(a=1\) it uses two calls and
saves one write per reader. In the three-key case \(s=1\),
\(K=2\), \(a=1\), the required calls also drop from three to
two. This example allows variable page lengths if a nonempty
range returns at least one row. Keep just the first row and
treat a second row as proof that the first did not exhaust
the range. In practice a database may have to examine an
extra row to supply the bit.

\paragraph{Saving rows between calls.}
Return to ordinary pages. At the earliest common residual
deadline \(T\), if the separate write budgets permit that deadline,
we can avoid saving any payload between calls. Take only the first
\(p=\min(s,\min_j b_j)\) results, send them immediately
and advance through this prefix alone. Only a reply with fewer
than \(p\) results exhausts the prefix request. The scan still
works since \(Tp\ge M\). A smaller budget can make storage
necessary at the first feasible delivery deadline, even when that
deadline gives us an extra call.

For example, suppose the table has at most four rows, with at
most two arrivals between calls. We can read three rows and write
two per round. For a domain of at least thirteen keys we have
\(T=2,M=6\), so a single reader needs three rounds. If both pages
are full, sending two rows from each leaves one unsent row from
each page. We need to keep only the second of these rows in memory.

To see why, suppose the unsent row from the first page was present
at every read. At the second read the table contained that row and
the three rows on the second page. All three follow it in key order.
At most two new keys can precede it by round three, so reading
again from the beginning must recover it. If the second page was
short, at most one row remains unsent in total.
Appendix~\ref{sec:threecalls}
proves that one saved row is optimal here and gives the cost
\(\max(m,2m-2)\) for page size \(3m\), write budget \(2m\),
live bound \(3m+1\) and arrival bound \(3m-1\) on a sufficiently
large domain. The option to stop early on a frozen burst in
Section~\ref{sec:readonly-sparse} gives a different answer.

\subsection{Overlapping deadlines in a continuous scan}

Give all readers the same residual deadline and let \(F\) be the
least feasible first deadline. For instance, with \(b>0\) shared
slots, \(F=\max(T,\lceil RM/b\rceil)\). Starting with arbitrary
copies including the empty ones, the optimal rolling deadline
lies in
\[
                            [F,2F-1].
\]
The startup lower bound applies. Repeat the scan and service
construction in disjoint blocks of \(F\) rounds. Every \(2F-1\)
rounds include a whole block. All writes in that block are sent by its end.
Later writes in the window use samples taken in the same window.
Lemma~\ref{lem:residual} then gives the visible guarantee.

The first deadline alone cannot tell us which end of this
range we can attain. Consider two workloads on eleven possible
keys with pages of five rows. In the first, at most seven keys
are live and at most one becomes live between reads. In the
second, at most six are live but two can become live between
reads. Both give \(T=2,M=8\). With five direct writes per reader
per round, the first workload permits a rolling deadline of
two rounds. The second requires three. The difference is in
what can happen after we choose the cursor for the second page.

\begin{theorem}[Two successive pages]\label{thm:twopage}
Suppose \(K>s\). One policy covers all overlapping pairs of
successive linear calls on every history if and only if
\[
                 n\le 2s\quad\text{or}\quad K+3a\le 2s .
\]
\end{theorem}
\begin{proof}
For \(n\le 2s\) alternate two fixed blocks. Otherwise suppose
\(K+3a\le 2s\). Alternate calls from the beginning with calls
after a pivot. Choose the pivot \(p\) as the \(r\)th key on the
preceding head page, where \(r=K+a-s\). Use the last key for a
shorter result and zero for an empty one.

If we found \(r\) keys, at most \(K-r+a=s\) live keys lie after
\(p\) at the next call. Otherwise at most \(a\) do. Thus the suffix
call covers its side. At the following head call the prefix through
\(p\) contains at most \(r+2a\le s\) live keys. Consequently both
the head followed by the suffix and the suffix followed by the new
head cover every continuously live key in the respective pair.
Both workloads have \(r=3\). In the first, \(r+2a=5\) fits the page.
In the second, \(r+2a=7\) and even the tighter live bound of six
exceeds the five slots. We still have to rule out other cursor
choices for the second workload.

For necessity let \(n>2s\). If \(K+a>2s\) the first pair already
fails by Theorem~\ref{thm:page}. Suppose then that
\(K+a\le2s<K+3a\). We have \(a\ge1\) and \(2\le r\le s\).
Start with the following \(K\) positions live, numbering from one,
\[
       \{1,2s+1\}\ \cup\ [s-r+3,2s-a].
\]
If the first cursor is positive, repeat this membership. The second
call must start at zero or the pair misses key one. We therefore
reach a call from zero on the stated membership in at most two
calls. Call this page \(H\). It misses \(2s+1\). The adversary
can now spoil one of two overlapping pairs, either \(H\) and
its successor or that successor and the page after it.

If the cursor after \(H\) is at most \(s\), fill positions \(2s-a+1\)
through \(2s\), evicting \(a\) low keys. The \(s\) positions
immediately before \(2s+1\) are full. Both calls miss the last key.
If instead the cursor exceeds \(s\), this call misses both one and
\(s+1\). Keep those keys and, over this transition and the next,
fill positions \(2\) through \(s-r+2\), evicting high keys. This
takes \(s-r+1=2s-K-a+1\le 2a\) additions. The evictions are possible
since there are \(r-1\ge a\) low keys in the first case and
\(s-a\ge s-r+1\) high keys in the second. The next page cannot return
both endpoints of the now full interval \([1,s+1]\). Vary the
payload of the missed endpoint over this latter pair of calls.
Its earlier payload places no restriction on that variation.
\end{proof}

\paragraph{Allowing a page to wrap.}
Suppose a call returns the first \(s\) distinct live successors in
circular order, wrapping once in the \emph{same image}. It can reach
the starting position last. With separate capacities the rolling
residual deadline \(T\) is now feasible exactly when \(Tb_i\ge M\) for every
reader. The virtual catalog argument still gives necessity since
discarding keys outside the circular reply preserves it. For
sufficiency use the prefix of size at most \(p\) as before,
continuing from its last member. After an empty reply start
anywhere. Until a continuously live key is reached no position
can recur in these prefixes. A prefix shorter than \(p\)
returns that key. Thus \(Tp\ge M\) gives coverage from every
starting round. No payload waits.

To implement this call, read the suffix strictly after the cursor
and then the prefix through the cursor, in that order, from one
snapshot under a combined limit of \(s\) rows. Two SQL statements
reading independent snapshots do not provide this guarantee.

For ordinary linear pages
we return to finite delivery budgets in Section~\ref{sec:sample}.
The case \(M=n\) is particularly useful. Every sequence of replies
from a full table can then be simulated for each book, even when
no full table is legal.

\section{Recovering a common image}\label{sec:images}

The page scans of Section~\ref{sec:pages} can give a witness
for each entry separately. Suppose the bookstore transfers its
last copy of a book from the shop to the warehouse in one transaction.
Reading the shop count before the transfer and the warehouse count
afterwards can count the same copy twice. Each reading was right
when taken. To publish the two counts together we need to establish
that they held at the same time. We cannot infer one from the other,
since separate transactions may add or sell copies.

One solution is to hold a snapshot for the duration of the scan.
Consider instead the complete reports of touched keys introduced
in Section~\ref{sec:rights}. A report need not contain a single
price or quantity. What lets us combine readings taken at different
times is the \emph{omission} of a key from the report between them.

\begin{figure*}[!t]
\begingroup\centering\begin{equation*}
\begin{tikzpicture}[x=1cm,y=1cm,font=\sffamily\small,
 entry/.style={draw=black!60,rounded corners=1pt,minimum width=9mm,minimum height=5.5mm,fill=black!8,inner sep=1pt},
 read/.style={entry,fill=black!80,text=white,font=\sffamily\bfseries\small},
 note/.style={font=\sffamily\footnotesize,text=black!72}]
\foreach \origin/\title/\b in {0/All three readings hold at image 2/2,8.35/No common image is guaranteed/3}{
 \begin{scope}[shift={(\origin,0)}]
  \node[anchor=west,font=\sffamily\small\bfseries] at (0,3.5) {\title};
  \foreach \y/\lab in {2.90/Image,2.15/Key a,1.45/Key b,.75/Key c,.06/Report}{
   \node[note,anchor=east] at (1.1,\y) {\lab};
  }
  \foreach \i in {0,...,4}{
    \node[note] at (1.74+1.27*\i,2.90) {\i};
    \foreach \y in {2.15,1.45,.75}{
      \node[entry,fill=white,densely dotted,text=black!50] at (1.74+1.27*\i,\y) {\(\cdot\)};
    }
  }
  \foreach \i/\y/\val in {2/2.15/5,3/2.15/5,1/1.45/7,2/1.45/7,4/.75/2}
   \node[entry] at (1.74+1.27*\i,\y) {\val};
  \foreach \i/\y/\val in {1/2.15/5,0/1.45/7,3/.75/2}
   \node[read] at (1.74+1.27*\i,\y) {\val};
  \foreach \i in {0,3}
   \node[note] at (2.375+1.27*\i,.06) {a};
  \ifnum\b=2
   \node[entry] at (4.28,.75) {2};
   \node[note] at (3.645,.06) {c};
   \node[note] at (4.915,.06) {b};
   \draw[line width=1pt,rounded corners=2pt] (3.70,.36) rectangle (4.86,2.56);
  \else
   \node[note] at (3.645,.06) {none};
   \node[note] at (4.915,.06) {b, c};
  \fi
 \end{scope}
}
\draw[black!25] (7.95,3.68)--(7.95,-.22);
\node[note] at (7.95,-.57) {Dark cells are reads. Pale cells follow from omitted names. Dots are undetermined.};
\end{tikzpicture}
\end{equation*}\par\endgroup
\caption{The observer reads \(b=7\), \(a=5\) and \(c=2\)
at images zero, one and three, respectively. The intervals in
which the three readings apply meet at image two on the left.
Moving the report of a possible change to \(c\) one interval later
breaks that intersection. The right side admits a history in
which \((5,7,2)\) never occurs.}
\label{fig:anchor}
\end{figure*}
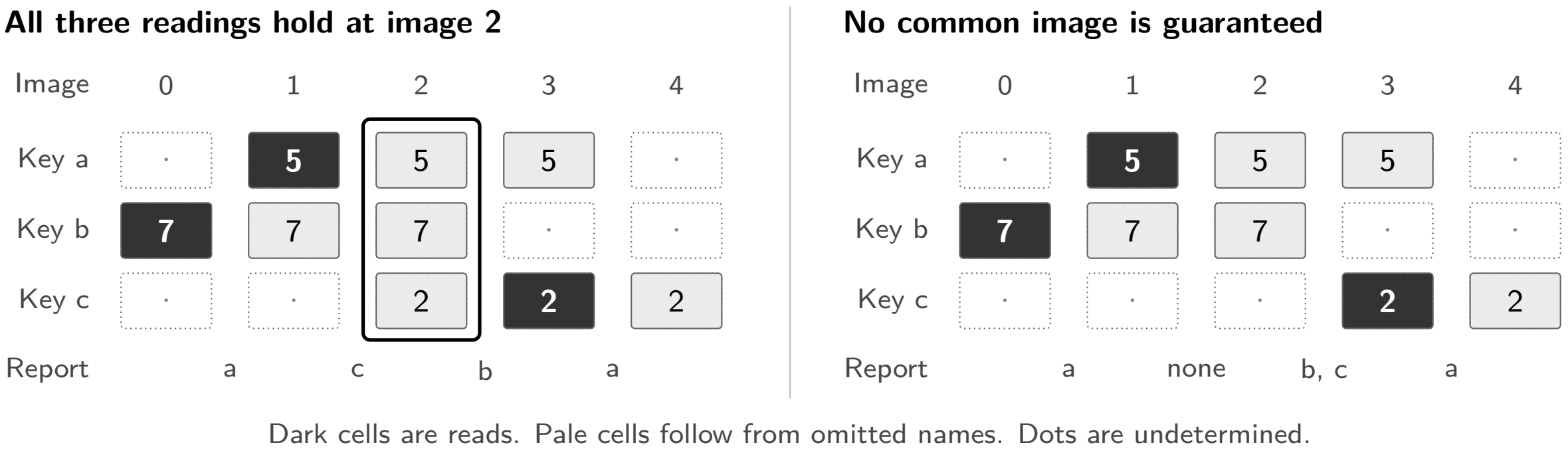

\subsection{Recognizing an image in the observations}

Number the committed images under consideration in order.
A read fixes individual entries at its image (including any
absences it establishes) and supplies no further predicate on
the unread entries. A report for an interval between two images
names every key touched in it. A conservative report may include
additional keys, whereas an exact report names only touched keys.
Reports may overlap. A touch need not change the value and can
even leave a key absent. Assume consistent replies, independently
assignable values with at least two choices per key and no
additional constraints on touches.

If any report covering the boundary between consecutive images
omits a key, link its entries at those images. All entries in a
connected component must agree. Call a component \emph{anchored}
when a read determines its value. On the left of Figure~\ref{fig:anchor}
the links carry the earlier readings of \(a\) and \(b\) forward
to image two and the later reading of \(c\) back to it. The observer
can reconstruct that image without having read a single key there.

\begin{theorem}[Common image]\label{thm:image}
Fix the transcript, a proposed vector \(v\) and any set of
permitted image indices. Every compatible history contains \(v\)
at some permitted image if and only if there is one permitted
image at which each key's component is anchored to its entry
in \(v\).
\end{theorem}
\begin{proof}
An image with the stated anchors works in all compatible histories.
For the converse, give every unanchored component of key \(h\)
a value different from \(v_h\) and leave anchored values as read.
Touch each key at every boundary where no report excludes that
touch. This respects all omissions. By consistency, for every key
named by an exact report at least one such boundary lies in its
interval. Since a touch may preserve a value, we realize all reports
at once. At every image missing even one required anchor, the
proposed vector is now wrong.
\end{proof}

For a fixed transcript, it therefore makes no difference whether
the matching instant \(t\) may vary with the compatible history
\(H\) (\(\forall H\,\exists t\)) or must be the same for all of
them (\(\exists t\,\forall H\)). The observer can choose that
common instant \emph{after} seeing the replies. It need never
commit to an instant before it starts reading.

The assumptions on writes and replies matter here. If an unread
bit must flip between two images, both compatible paths \(01\)
and \(10\) contain a one, yet neither instant is known to contain
it. A constraint tying the two inventory counts together could
likewise change what follows from one reading.

Even one additional predicate in a reply can invalidate the
criterion. Suppose the links give three images of the form
\((1,b),(a,b),(a,1)\) for two bits. We read only the first bit
of the first image and the second bit of the last image.
A query in the middle also tells us that \(a\lor b=1\). If \(a=1\)
the last image is \(11\) and if \(b=1\) the first image is \(11\).
Every compatible history therefore contains \(11\), yet no single
image has to contain it. We can no longer fill the two unanchored
components independently.

\subsection{Reconstructing the present and the recent past}

Suppose there are \(n\) keys and in each round the observer can
read a batch of at most \(q\) individual keys from one fresh image,
where \(1\le q<n\). From the second round on, the observer first
receives a complete report of the keys touched since the previous
image. The report lists at most \(d\) names, including any false
positives. The observer then chooses its keys and reads them
from the very image at which the report closed. A list of recent
changes followed by an ordinary fresh query would be weaker.
If the report instead closed at \(00\) before a change to
\(11\), reading the second bit after the change and reusing the
old first bit could give \(01\).

The observer has no prior knowledge, retained snapshot handle or
other channel. It may stop as soon as it knows a whole image.
If we require the \emph{current} image, this must be the image of
the final batch. Allowing any image since the start changes what
the observer can do when each report names as many keys as it can
read.

\begin{theorem}[Current and retrospective images]\label{thm:delay}
A deterministic observer can obtain the current image in bounded
worst-case time exactly for \(d<q\). Its optimal number of rounds is
\[
             1+\left\lceil(n-q)/(q-d)\right\rceil .
\]
It can obtain \emph{some} image since the start exactly for
\(d\le q\). At \(d=q\) the optimal number is
\[
             1+\sum_{j=1}^{n-q}\lceil j/q\rceil .
\]
Appendix~\ref{sec:recurrence} gives the optimum for all \(d\le q\).
\end{theorem}

The observer can always read a full batch of distinct keys and
ignore any extra answers. After the first batch it lacks \(n-q\)
current entries. Each report can invalidate at most \(d\) known
entries. For \(d<q\), reading unknown entries first therefore
reduces the number missing by at least \(q-d\) per round or
completes the image if fewer remain.
Conversely, naming \(\min(d,q)\) known keys each round attains
that rate or prevents completion. By Theorem~\ref{thm:image},
guessing an unanchored entry cannot improve the guarantee.

At \(d=q\) the observer may never catch up with the current image.
Consider instead the oldest image it could still reconstruct.
As long as the reports omit its unresolved keys, read those
keys first and spend any remaining slots on other unknowns in the
current image. Each priority read fills a gap in both images.
If a report names an unresolved key of the older image, the
chance to learn its old value is lost. But that key was also unknown in
the preceding round, so the report can invalidate at most \(q-1\)
known entries. Reading unknowns first, the observer can finish or start
again with at least one fewer missing entry.

Starting from \(j\) unknowns, the adversary can wait until the
\(\lceil j/q\rceil\)th further round to destroy the candidate by
naming only known keys before then. Appendix~\ref{sec:recurrence}
shows why no more recent candidate escapes that loss. With five
keys and \(q=d=2\), the first batch leaves three unknowns. The
adversary can wait two rounds to invalidate the first candidate,
then force one more round at two unknowns and another at one.
By round five the observer can reconstruct a common image.

\begin{table}[tb]
\centering\small
\caption{Reconstructing image four in round five. The last
column lists the oldest surviving image and its unresolved keys.
A blank report in the first round means no transition yet.}
\label{tab:earlier}
\begin{tabular}{@{}cllcc@{}}
\toprule
Round & Report & Read & Missing now & Oldest\\
\midrule
1 & & \(AB\) & \(CDE\) & \(1,\ CDE\)\\
2 & \(AB\) & \(CD\) & \(ABE\) & \(1,\ E\)\\
3 & \(CE\) & \(AB\) & \(CE\) & \(3,\ CE\)\\
4 & \(CD\) & \(CD\) & \(E\) & \(4,\ E\)\\
5 & \(AB\) & \(EA\) & \(B\) & \(4,\ \varnothing\)\\
\bottomrule
\end{tabular}
\end{table}

In Table~\ref{tab:earlier} the observer still needs \(E\) for
image one when the report in round three names it. The report in
round four similarly names \(C\) before the observer learns its
value for image three. The last report leaves \(E\) untouched.
Reading it in round five fills the final gap in image four even
though the latest \(B\) remains unknown.

When \(d>q\), the adversary can name all \(q\) known keys and
one unknown at every transition. The unknown key rules out the
previous image. After each batch only the new image survives,
again with just \(q<n\) known entries.

\paragraph{Closing the interval.}
The links in Figure~\ref{fig:anchor} rely on accounting for
every relevant writer through the report endpoint, including
deletions. Suppose two transactions reserve numbers in order and
commit in the opposite order. Seeing the larger committed number
does not establish that the smaller one has been processed.
Advancing past both could falsely link images across the later
commit. Conversely, a handle for querying a past snapshot can
supply a common image without telling us which later changes to
investigate. Neither capability follows from ordinary point reads.
Even after the observer reconstructs the image, switching clients
to it atomically remains a separate requirement.

\section{What the observer must remember}\label{sec:forget}

If most prices stay the same between catalog scans, we can save
many writes by comparing each price with the one we saw on the
previous pass. Suppose search and reporting both show \(A\) for
a book. The shop lowers the price to \(B\), after which either an
operator asks for an immediate update to search alone or a write
to reporting fails during fan-out. By the next scan, search
shows \(B\) and reporting still shows \(A\).

\begin{figure*}[!t]
\begingroup\centering\begin{equation*}
\begin{tikzpicture}[x=1cm,y=1cm,font=\sffamily\small,
 stageBox/.style={align=center,minimum height=.92cm,minimum width=3.7cm,
 rounded corners=2pt,draw=black!55},go/.style={-{Stealth[length=5pt]},semithick},
 bad/.style={fill=black!82,text=white,rounded corners=1pt,inner sep=3.2pt},
 title/.style={font=\sffamily\footnotesize\bfseries}]
\node[stageBox] (a) at (2,4) {Both copies agree\\\(A\quad A\)};
\node[stageBox] (b) at (7.25,4) {Price drops to \(B\)\\\(A\quad A\)};
\node[stageBox,fill=black!7] (c) at (12.5,4) {Refresh search only\\\(B\quad A\)};
\draw[go] (a)--(b);
\draw[go] (b)--(c);
\draw (c.south) -- (12.5,3.15) -- (3.45,3.15);
\foreach \x/\base/\price/\reader/\a/\b in
{3.45/B/Price stays at/Reporting/B/A,11.05/A/Price returns to/Search/B/A}{
\draw[go] (\x,3.15) -- (\x,2.78);
\fill[black!5,rounded corners=3pt] (\x-3.35,0) rectangle (\x+3.35,2.74);
\node[title] at (\x,2.38) {Shared baseline \(\base\)};
\node at (\x,1.86) {\price{} \(\base\). The scan skips the book.};
\node[font=\sffamily\footnotesize] at (\x-1.2,1.12) {Search};
\node[font=\sffamily\footnotesize] at (\x+1.2,1.12) {Reporting};
}
\node at (2.25,.55) {\(B\)};
\node[bad] at (4.65,.55) {\(A\) stale};
\node[bad] at (9.85,.55) {\(B\) stale};
\node at (12.25,.55) {\(A\)};
\end{tikzpicture}
\end{equation*}\par\endgroup
\caption{Each pair at the top gives the prices displayed by search
and reporting, in that order. After the repair, either choice of a
shared baseline can leave one copy stale indefinitely if the observer
issues writes only on a mismatch.}
\label{fig:fork}
\end{figure*}
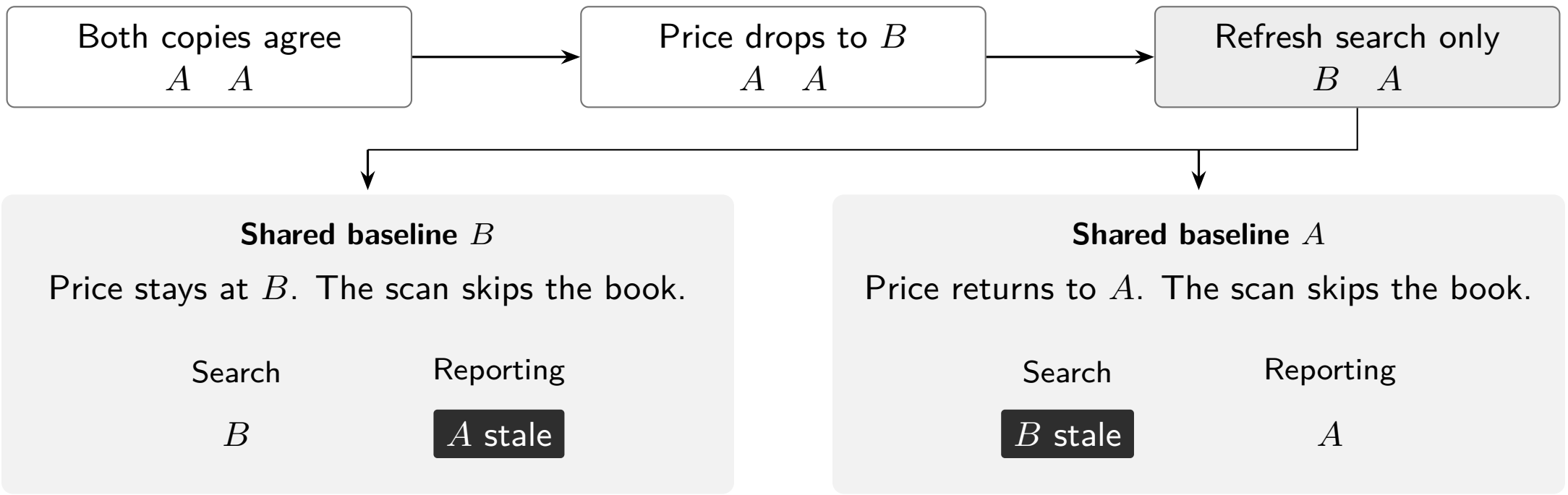

Figure~\ref{fig:fork} shows the risk of keeping a single price as
the comparison baseline for both copies. If we record \(B\) and
the sale continues, each scan finds a match and reporting never
gets the sale price. If we keep \(A\) and the sale ends before
the next scan, we again find a match. This time search continues
to advertise the discount.
We could mark the book for an update at every sink on the
next pass. With many copies, almost all those writes might be
redundant. How many we can avoid depends on what we remember about
delivery and which copies we can inspect.

Even a complete record of local events can leave every copy in
doubt. Suppose the price has settled at \(A\). The observer issued
one write to each of \(m\) sinks and lost every response.
Each write either set its copy to \(A\) or failed and left the
old, incorrect price in place. All combinations are possible and no
write can take effect later. Consider the execution in which all
succeeded. After inspecting \(q\le m\) copies the observer must
still issue a write for every unchecked copy. Changing any one of
those outcomes to failure would leave its decisions unchanged.
Thus \(m-q\) redundant writes are unavoidable. Checking \(q\) copies and
replacing every unchecked or incorrect copy attains the bound.
Whether the checks pay for themselves depends on the cost of reads
and reindexing compared with blind batched writes.

As in Section~\ref{sec:tree}, we can also start with deadlines and
work backwards. Suppose we know the settled price and that exactly
one copy is wrong, but have no indication of which one. We may inspect
individual copies \emph{before} service begins. These checks are
exact and use no service time. Once service begins we have
\(b\ge1\) blind replacements per round with immediate visibility
and no further feedback. Assume no failures or interference.
For positive integer deadlines let \(N(t)\) count the copies due
by round \(t\). The minimum worst-case number of inspections is
\[
          q_*=\max_{t\ge0}\bigl(N(t)-bt\bigr).
\]
Indeed, \(0\le q_*\le m-1\), since \(N(0)=0\) and \(b\ge1\).
As long as one copy remains unchecked, all inspections can have
returned the correct price. Any unchecked copy could then be the
one in error. By round \(t\) the observer must be able to replace
all unchecked copies due by then, so at least \(N(t)-bt\) of the
due copies must have been checked. Conversely, inspect the \(q_*\)
copies with the earliest deadlines. If we find the error we can
correct it in the first slot. Otherwise at most \(bt\) unchecked
copies are due by each \(t\), so replacing them in deadline order
suffices.

\subsection{Which writes a recovery record forces}

\given{One key, \(m\) labeled readers and two values \(A,B\).
No effects in flight, no further failures or interference. One reliable
round of individual replacements.}

To isolate the effect of storage, suppose the observer knew the
state of every copy before a crash. Let \([m]=\{1,\ldots,m\}\).
A configuration \(X\subseteq[m]\) lists the readers showing \(B\).
The others show \(A\). For a given family of reachable configurations,
an ideal recorder sees \(X\) exactly and encodes it in one of \(s\)
durable states. We count the states it needs, leaving open how to
make a remote effect and a local record atomic.

On restart the observer can inspect copies while waiting for the
next scheduled source read. It makes at most \(q\) adaptive checks
of the form \(i\in X\), then learns the source value. Either \(A\)
or \(B\) is possible for every \(X\). It chooses which copies to
replace with that value, with at most one write per copy.

The cost of a run counts \emph{redundant} writes, those to copies
that already match. The \emph{paired cost} for \(X\) adds this cost
over the two possible source values given the same record and check
replies. Only one continuation occurs, but the observer must choose
its checks before it knows which one.

To see why this order matters, take \(m=4\) and suppose one record
represents precisely the five pairs
\[
 \{1,2\},\ \{1,3\},\ \{1,4\},\ \{2,3\},\ \{2,4\}.
\]
Whichever reader we check, one possible reply leaves all three
other prices uncertain. The lemma below gives a worst paired cost
of three with this single check. If we learned the source price
first, on \(A\) we could check reader 3. Either reply leaves at most
three candidates for \(B\), of which exactly two show \(B\). On
\(B\) we could check reader 1. If it shows \(A\), reader 2 must
show \(B\), so either reply identifies one copy we can leave alone.
Each run now needs at most one redundant write, giving a sum of at
most two for every configuration.

\begin{lemma}[Residual uncertainty]\label{lem:uncertain}
For the nonempty family \(\family\) consistent with a record and its
check replies, let \(U=\bigcup\family\) and \(I=\bigcap\family\).
The least write sets are \(U\) on \(A\) and \([m]\setminus I\) on
\(B\). The minimum costs on the two runs with actual configuration
\(X\in\family\) are \(|U\setminus X|\) and \(|X\setminus I|\).
Their sum is \(|U\setminus I|\), independent of \(X\).
\end{lemma}
\begin{proof}
On source value \(A\), omitting a reader in \(U\) leaves its copy
wrong in some configuration giving the same replies. Every reader
outside \(U\) already shows \(A\). Of the necessary writes, those to
\(U\setminus X\) are redundant. On \(B\) only the readers in \(I\)
are certain to agree, so the redundant writes go to \(X\setminus I\).
The sum follows from \(I\subseteq X\subseteq U\).
\end{proof}

The two write sets coincide with \(U_A,U_B\) in
Theorem~\ref{thm:critical} after conditioning the restart record
on the check replies. Since we inspect the copies first, the replies
narrow the family of configurations without restricting the possible
source paths. Substituting these sets into~\eqref{eq:evidence}
measures the cost of uncertainty in rounds. Here we count the extra
writes it requires.

\begin{figure*}[!t]
\begingroup\centering\begin{equation*}
\begin{tikzpicture}[x=1cm,y=.79cm,font=\sffamily\small,
 s/.style={minimum width=1.45cm,minimum height=.55cm,inner sep=0pt},
 w/.style={s,fill=black!80,text=white,rounded corners=1pt},
 r/.style={s,draw=black!65,rounded corners=1pt},
 lab/.style={anchor=west,font=\sffamily\footnotesize}]
\fill[black!7] (5.04,.0) rectangle (8.9,5.12);
\foreach \n/\x/\f/\g in {1/4/B/B,2/6/B/A,3/8/A/B,4/10/A/A}{
\node at (\x,5.5){\(\n\)};
\node[s] at (\x,4.55){\(\f\)};
\node[s] at (\x,3.55){\(\g\)};
}
\foreach \y/\lab in {5.5/Reader,4.55/Actual copies,3.55/Also possible,1.85/Source \(A\),.65/Source \(B\)}
\node[anchor=west] at (0,\y) {\lab};
\draw[black!45] (.08,2.73)--(14.3,2.73);
\foreach \x/\y in {4/1.85,6/1.85,8/.65,10/.65}\node[w] at (\x,\y){repair};
\foreach \x/\y in {8/1.85,6/.65}\node[r] at (\x,\y){repeat};
\node[s] at (10,1.85){skip};
\node[s] at (4,.65){skip};
\node[lab] at (11.05,4.55){\(X=\{1,2\}\)};
\node[lab] at (11.05,3.55){\(X'=\{1,3\}\)};
\node[lab] at (11.05,1.85){write the union};
\node[lab,align=left] at (11.05,.65){write outside\\the intersection};
\end{tikzpicture}
\end{equation*}\par\endgroup
\caption{Two configurations fit one record. In the first, either
source price forces one redundant write. Checking reader 2 tells us
which configuration we have and thus also what reader 3 shows.}
\label{fig:waste}
\end{figure*}
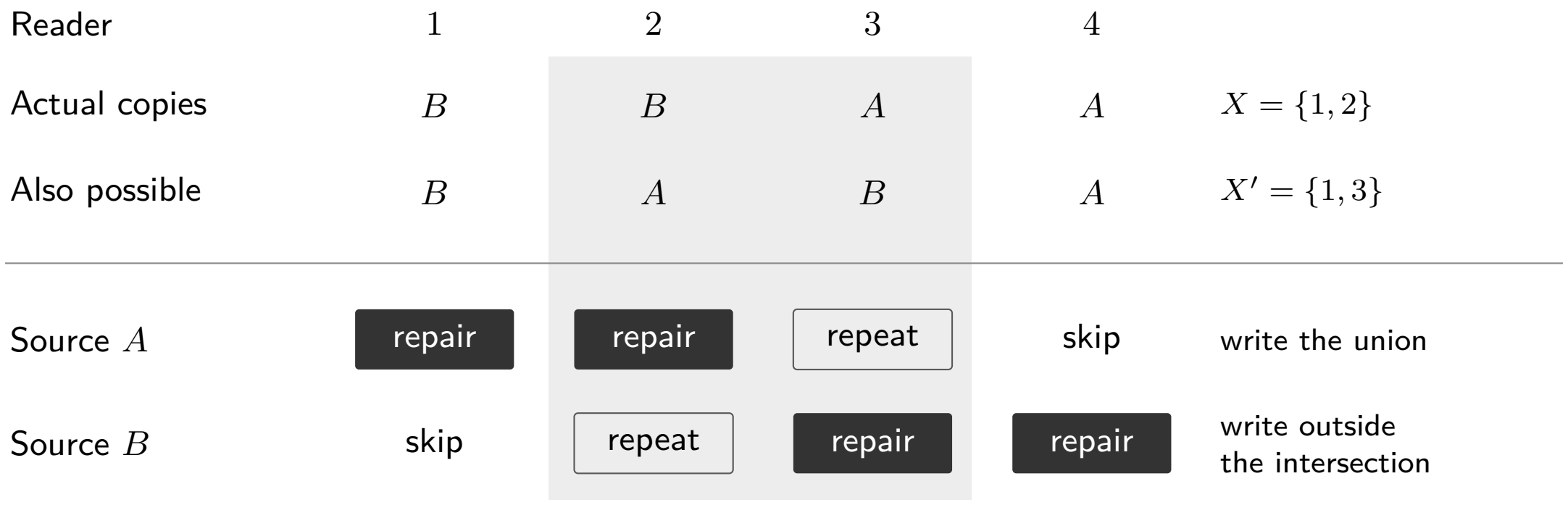

\paragraph{Omitting writes when all copies agree with the source.}
Suppose we require zero writes in this case, with \(m\ge2\), all
configurations possible and no checks. The all-\(A\) configuration
needs its own record. Sharing it with any configuration containing
a \(B\) would force a write on \(A\). The same reasoning isolates
the all-\(B\) configuration, leaving the mixed cases in need of at
least a third state.

With exactly three states, every mixed configuration has the same
record. Its family has union \([m]\) and empty intersection, so the
observer must issue writes for all \(m\) copies even if only one is
wrong. That costs \(m-1\) redundant writes. The paired cost is \(m\)
for every mixed configuration. Recording either unanimous value or
a mark to update all copies attains these bounds. The mark loses
the identity of the copy repaired in Figure~\ref{fig:fork}.
Section~\ref{sec:service} shows how to retain it.

\subsection{Arbitrary recipients and a known order}

We now drop the zero-write requirement and minimize the worst cost
over all reachable configurations. With \(M\) retained bits we can
encode \(s=2^M\) states. Since one check can reveal the prices of
several copies (Figure~\ref{fig:waste}), the lower bound must allow
the observer to choose each check in light of all previous replies.
Let \(x_+=\max(x,0)\).

\begin{theorem}[Two families of partial repairs]\label{thm:forget}
For arbitrary subsets, the exact minimum worst paired cost is
\[
                     (m-M-q)_+ .
\]
For the \(m+1\) prefixes of a known reader order, with any \(s\ge1\)
retained states, the exact minimum worst paired cost and the exact
minimum worst single-run cost are both
\[
              \left\lceil\frac{m+1}{s\,2^q}\right\rceil-1 .
\]
\end{theorem}
\begin{proof}
Each record determines a binary decision tree of depth at most
\(q\), giving at most \(s2^q\) terminal transcripts in total.
If the worst paired cost is \(w\), every residual family varies on at
most \(w\) coordinates by Lemma~\ref{lem:uncertain}. It contains
at most \(2^w\) configurations. Thus \(2^m\le 2^{M+q+w}\) for all
subsets. To attain the bound, record \(M\) positions and check \(q\)
more, stopping when none remain. Replace the copies at all unknown
positions and correct the known mismatches.

For prefixes let \(a\le b\) be the shortest and longest lengths at
a leaf. On the shortest prefix, the \(A\) continuation alone costs
at least \(b-a\) redundant writes, since all of the first \(b\)
copies could show \(B\). A bound \(w\) on either cost therefore
allows at most \(w+1\) lengths per leaf, giving
\(m+1\le s2^q(w+1)\).

Conversely, when this inequality holds, partition the lengths into
at most \(s\) consecutive intervals of size at most \(2^q(w+1)\)
and store the interval index. Checking a reader at the midpoint
halves the interval up to rounding. After at most \(q\) checks,
at most \(w+1\) consecutive lengths remain. Their extremes differ
by at most \(w\), so Lemma~\ref{lem:uncertain} bounds even the
paired cost by \(w\).
\end{proof}

For eight readers, two bits and one check give a worst paired cost
of five for arbitrary subsets and one for prefixes. The second
calculation requires the copies showing \(B\) to form a prefix.
Even if the observer \emph{issues} the writes in order, they can
take effect out of order.

\subsection{The cost on a single run}

For arbitrary subsets, the paired cost can hide an imbalance.
If we record only the first few bits and make no checks, we must
replace all remaining copies. They may all show \(A\), in which
case the entire paired cost falls on the \(A\) continuation. A
different record can spread the uncertainty across both continuations.

We next bound the memory needed to limit the cost on either run.
With no checks and one known continuation we would have the one-sided
covering problem of asymmetric string guessing~\cite[Theorem~8]{boyar2015}.
Represent \(A\) by zero and \(B\) by one. Among the positions
still uncertain after the checks, each zero costs a redundant write
on \(A\) and each one costs a redundant write on \(B\). Grouping
configurations by their number of ones lets us count the two costs
separately. We measure storage in bits, using base-two logarithms.

\begin{proposition}[A bound in bits]\label{prop:single}
Allow all subsets without the zero-write requirement. Let \(s_*\) be
the smallest number of retained states ensuring at most \(t\) redundant
writes on either continuation with \(0\le q\le m\) checks. Put
\(n=m-q\). For \(0\le l\le n\) let
\[
 a_l=\min(t,l),\quad b_l=\min(t,n-l),\quad
 C_l=\binom{a_l+b_l}{a_l}.
\]
Put \(C_l=0\) outside that range. Define
\[
 D_k=\sum_{j=0}^q\binom qj C_{k-j},\qquad
 R=\max_{0\le k\le m}\frac{\binom mk}{D_k}.
\]
Then
\[
              R\le s_*\le (m+1)(1+m\ln 2)R .
\]
The memory bounds differ by at most a logarithmic number of bits
in \(m+1\), up to rounding.
\end{proposition}

\begin{proof}
We show that one record can cover at most \(D_k\) configurations
in the layer with \(k\) ones. Eliminate repeated checks from each
record's decision tree and pad short branches to \(q\) distinct
checks, ignoring the extra replies. Even with adaptive checks,
the reply string determines which positions were checked. If it
contains \(j\) ones, the remaining \(n\) positions contain \(l=k-j\)
ones.

Restrict the leaf to this layer. Every configuration at the leaf
has the same number of ones and the same number of zeros among
the uncertain positions, since all other positions are fixed.
By Lemma~\ref{lem:uncertain}, these counts cannot exceed \(a_l\)
and \(b_l\), respectively. This leaves at most \(C_l\) choices,
since \(\binom{a+b}a\) is nondecreasing in each argument \(a,b\).
Summing over reply strings gives \(D_k\) and hence the lower bound.

To attain this coverage in layer \(k\), use the same \(q\)
checks on every path. For each reply string with \(0\le l\le n\),
fix all but \(a_l+b_l\) of the remaining positions with \(l-a_l\)
ones among the fixed bits. This is possible since \(b_l\le n-l\).
Allow all \(C_l\) assignments with \(a_l\) ones among the free
positions. Correcting the known mismatches and replacing every free
position costs at most \(t\) redundant writes on either continuation.
The record thus covers exactly \(D_k\) members of the layer. Replies
impossible for the layer can be handled arbitrarily.

Let \(N_k=\binom mk\). A uniform permutation of the coordinates
of this record covers each configuration with probability
\(D_k/N_k\). By averaging, some permutation covers at least that
fraction of the remaining configurations. Choosing such a record
at each step leaves fewer than one configuration uncovered after
\(\lfloor(N_k/D_k)\ln N_k\rfloor+1\) steps, by
\(1-z\le\exp(-z)\). Store the index of any record covering the
actual configuration. Summing over the \(m+1\) layers and using
\(\ln N_k\le m\ln 2\) gives the upper bound.
\end{proof}

To see what we gain by counting layers separately, consider a
leaf with \(u\) uncertain positions. These positions contain at
most \(t\) ones and \(t\) zeros in each configuration. Padding
the uncertain string to length \(2t\) with exactly \(t\) ones gives
an injection into \(\binom{2t}t\) strings. The resulting lower bound
\(2^{m-q}/\binom{2t}t\) can be weak. With \(q=0,m=160,t=80\)
it is less than 16. The layer of weight 40 alone requires at least
\(\binom{160}{40}/\binom{120}{40}>754{,}043\) records.

The construction counts records for an ideal recorder. The greedy
search can be expensive and gives neither an online update rule
nor the exact minimum at every size. Even with four readers and no
checks, dividing the optimal paired cost by two can underestimate
the best single-run bound. Four records suffice for paired cost two,
but single-run cost one requires at least \(16/\binom21=8\)
records. Pairing configurations that differ only at the first
reader attains eight.

\subsection{Many keys and a shared stream}

Suppose delivery to several sinks pauses at different points
in a common stream of updates. For each one we want to remember
the distinct keys that need attention when delivery resumes.
Count a \emph{touch} whenever the observer records work for a key.
Several source changes can give rise to one touch or none. We count
only the information needed to name the keys, excluding their payloads.

There are \(n\) possible keys and \(p\) live checkpoints in known
order of registration. Each checkpoint starts with an empty set.
Every touch adds its key to all live sets. We can drop any checkpoint
but cannot remove individual keys. A query returns the distinct keys
since registration up to a cap \(0\le t<n\), or reports overflow.
Keeping the most recent distinct objects with their timestamps is
a known way to count small sets exactly in sliding
windows~\cite[Section~3]{zhang2010}. Here the live checkpoints
determine the windows. We can count the states needed even if
queries report only whether a set has overflowed.

\begin{proposition}[Nested outstanding sets]\label{prop:checkpoints}
At a fixed order of live checkpoints the exact number of persistent
states is
\[
                1+\sum_{u=1}^p\sum_{j=0}^t\binom nj u^j .
\]
The same number is necessary even for reporting only overflow if
further touches are allowed.
\end{proposition}
\begin{proof}
Fix the \(p\) live checkpoints in registration order. Each set
contains all younger sets, so the overflowing checkpoints form
a prefix. Retain the number \(u\) of remaining
exact sets. Their union has at most \(t\) keys. Label each key with
the number of exact sets containing it. By nesting, a label \(i\)
places that key in precisely the oldest \(i\) exact sets. This gives
\(\binom nj u^j\) choices for a union of size \(j\) when \(u>0\)
and a single code when \(u=0\). To update the representation, even
when checkpoints change, decode overflow as the set of all keys,
perform the operation and encode again. A set cannot shrink while
registered, so this substitution preserves every future answer.

Every code is reachable. Register the overflowing prefix and touch
all keys if the prefix is nonempty. Register the remaining checkpoints
in order, touching the keys with label \(i\) just after the \(i\)th
exact registration. Distinct codes differ on some query. Even if only
flags are observable, two different exact sets \(A,B\) at a checkpoint
can be separated. Orient the pair so \(k\in B\setminus A\). Touch
a \(t\)-set containing \(A\) and missing \(k\). One answer now
overflows and the other still fits.
\end{proof}

With five keys, cap two and three checkpoints the count is
\(1+16+51+106=174\). If any subset of recipients can be selected
on every touch, each checkpoint can independently be in one of
\(1+1+5+10=17\) states, for \(17^3=4913\) combinations. Independent
touches can realize each choice after all registrations. The smaller
encoding relies on every touch reaching all live checkpoints.

\subsection{Recording possible late effects}\label{sec:register}

Return to one book. Even if every copy now shows the correct price
\(A\), an earlier request might still restore the old price. Call a
reader \emph{exposed} if such a request could affect its copy.
Without feedback we cannot tell a request that never arrives from
one that arrives very late. We want to know how much to remember
about the exposed readers once the price has settled.

\given{All \(m\) copies are correct at restart. A record \(z\)
permits a family of possible sets of exposed readers, with union
\(U(z)\). Only exposed readers can suffer damage. Each member of
the union can be damaged alone, without warning, at any later round
boundary. At restart the observer can permanently protect up to
\(f\) readers. Thereafter it has \(b\) reliable, immediately
visible replacements per round, each for one copy. It receives
no feedback.}

Require agreement by the end of the \(L\)th service round after
the last disturbance and thereafter. In the two examples of
Section~\ref{sec:continuous} we had to reserve capacity for future
changes in the book's availability. Here the price is known and
fixed, so we need only guard against old effects. The exact
condition for each record is
\[
             |U(z)|\le w=\min(m,f+bL).
\]
To see necessity, take any \(L\) consecutive rounds on a path with
no disturbance. If the observer omits an unprotected reader in
\(U(z)\), damage just that copy at the opening boundary. The observer
receives no new information and misses the deadline. Conversely,
protect as many members of \(U(z)\) as allowed and cycle through the
remainder. Every such window then covers them.

Suppose the possible sets of exposed readers are exactly the sets
of size at most \(a\) and the recorder knows the set before
encoding it. For \(a\le w\), the least number
of records is the minimum number of \(w\)-sets covering all
\(a\)-sets. Each record covers only subsets of its union and any
containing block gives a policy. For \(a>w\) even the exact set can
be too large. This is the covering calculation of
Section~\ref{sec:rights} applied to sinks.

In a running system the observer may have to record each new risk
as it arises. After any one of these registrations the observer
could crash and have to resume from the record it just saved.

When \(a=w=m-1\), this is the \emph{missing item finding}
problem~\cite{stoeckl2023}. After \(m-1\) registrations, possibly
with repetitions, the record must identify a reader whose name
never appeared. Conversely, knowing one such name lets us cover
all other readers. The deterministic one-pass lower bound is
already linear in bits at this stream length. We count exactly
how many distinct records are needed when the observer knows
how many registrations it has processed.

\begin{proposition}[Recording as requests arrive]\label{prop:register}
Register \(a\) exposed readers one at a time, allowing repetitions
and no intervening retirements. A crash may follow \emph{each}
registration, after which the encoder must be able to resume with
any suffix. On a run with a crash after every step the update is
\(z_{i+1}=F_i(z_i,\text{new name})\), with the stage \(i\)
public and no further state. When \(a=w=m-1\), an encoder seeing
the final set needs \(m\) record values. The minimum peak number
for a deterministic online encoder is \(\max_i\binom mi\).
\end{proposition}
\begin{proof}
For \(w<m\), let \(U_i(z)\) be the union of the exposed sets
consistent with record \(z\) after \(i\) registrations. We claim
\(|U_i(z)|\le w-a+i\). Otherwise append the same sequence to
all prefixes with that record. Add names outside their union
until the union exceeds \(w\), which takes at most \(a-i\) more
names. Complete the suffix by repetition. All these histories
produce the same final record, whose union is now too large.

At \(a=w=m-1\) this bound is \(i\). Two different \(i\)-sets
cannot share a record. Conversely retain a superset of size exactly
\(i\). On a new registration add the name if missing and otherwise
pad with any unused name. This preserves containment at every stage.
With the stage supplied, codes can be reused across stages. An
encoder seeing the final set only needs to name one excluded
identity. Every identity can be the only exclusion.
\end{proof}

Since the \(m+1\) layers contain \(2^m\) sets in total, the
largest has at least \(2^m/(m+1)\) members. This recovers the
linear space bound even with the stage supplied for free.
Randomized approximate membership uses a different
error criterion, bounding the probability of a false positive for
a nonmember~\cite{pagh2013}. The separation also relies on the
record being the only surviving information about registrations.
If a crash ended registration, an encoder could keep the exact
set in volatile memory and repeatedly recompute an excluded name.
A durable queue retaining those names would itself be part of the
record.

\section{From an observation to a visible correction}\label{sec:service}

Section~\ref{sec:forget} asked how much a restart record can
tell us about the copies. In a running system we may never
learn whether a particular request succeeded. We can still
record what work remains and which requests could have a late
effect. One source read may supply several sinks,
each progressing at its own pace. A write can take effect long
after the observer stops waiting for a reply. The observer may
even have to discard a row before it can issue the write. We start
with deletion, where the source can lose the very key we need to
look up again.

\subsection{Two ways a deletion can fail}

Suppose the catalog no longer lists a book. Having confirmed its
absence, an observer with deletion rights issues a removal to
the search index and receives an acknowledgment. An earlier
request to insert the same book still has an unknown outcome. If
the index accepts it tomorrow, the listing returns, however often
we repeat the removal today. A controller that restarts while a
request for an earlier desired state is still in transit faces the
same difficulty~\cite[Section~5.1.1]{anvil2024}.

In recovery from a commit log, an unseen request in transit
can cause a duplicate even after a correct read of the
recipient. The Wire Bound and Arrival Fence results show how
this can happen and when a generation check at the recipient
prevents it~\cite[Section~6]{dualwrite2026}. Here the risk is
that a deleted row becomes visible again.

\Needspace{9\baselineskip}
\begin{proposition}[An uncertain earlier effect]\label{prop:late}
Suppose a previously issued live replacement can arrive arbitrarily
late or never, can still override absence and is invisible to the
observer before arrival. No protocol using reads and blind replacements
alone can both complete removal in finite time when the request
never arrives and ensure uninterrupted absence thereafter, even
if the key remains absent from the source.
\end{proposition}
\begin{proof}
Take the execution in which the insertion never arrives. Delay it
instead until just after the observer reports completion. The
replies and actions up to that time are identical. Let the
insertion take effect and serve a client read before the next
corrective action.
\end{proof}

A sink can reject obsolete requests by retaining the
highest accepted order number through deletion, provided all
issuers respect that order. A barrier certifying that earlier
requests can no longer take effect would also suffice. To report
uninterrupted absence, we must further establish that the removal
is visible through the specified reader and that publication cannot
regress. An acknowledgment may precede visibility. Finite completion
requires progress of the operation, publication and confirmation.
Recurring repair after disruptive effects cease gives a weaker
promise of eventual agreement.

Deletion records in anti-entropy protocols address the related
risk of an older replica reintroducing a removed
item~\cite[Section~2]{demers1987}. Chubby uses sequencers to let the recipient
check a request against a lock generation~\cite[Section~2.4]{chubby2006}.
Here we order successive observations of one key, including
observations of absence.

The second failure needs no delayed message. If a crash erases the
observer's record of a key just as the source deletes it, a scan
of the source alone may never discover that key again. A mirror
promising convergence from arbitrary initial contents must be able
to find persistent extra rows, for instance by enumerating keys at
the sink. Even then an insertion may still be waiting to
become visible to that enumeration.

A policy that preserves extras can face a similar difficulty when
a book returns. Consider an execution in which the listing stays
at price \(A\) and the observer eventually stops issuing writes for
it. Now vary the execution between two probes after the last
write. The shop withdraws the book, an application deletes the
search document and the shop restores the listing at \(A\).
Every source reply is unchanged.
Without sink feedback the observer that stays silent in
the first execution must also stay silent in the second, leaving
the book missing from search even if the application never
intervenes again.

\subsection{How recovery lost a pending insertion}\label{sec:vanish}

A pending insertion can disappear even when the observer is the only
writer to a reporting database and every query and response
succeeds. Suppose the observer keeps one comparison record per book
across sinks and a separate delivery queue for each.
\begin{enumerate}
\item While one queue drains for a repair on another key, an
ordinary scan finds a new book at price \(A\). The observer
records \(A\) for comparison. It cannot append the new row to
this queue, so it records that it must reread the table for
this sink.
\item The shop withdraws the book before recovery begins. The
observer scans all live source keys and all visible sink
keys. Neither scan finds the book, since its insertion never
reached the replica. The observer clears the reread obligation
but retains \(A\) for comparison.
\item The book returns at \(A\) before the next ordinary scan.
That scan finds a match, as can every later scan. The queue
can stay empty while the replica lacks the book indefinitely.
\end{enumerate}

The only remaining record of the key was in the observer's own
comparison state. Scanning both databases missed it. Even storing
the full row in place of a digest would give exactly the same
match in step 3. What the observer lost in step 2 was the fact
that it still owed work for this key.

If the recovery scan also visits the keys in the comparison
records, the observer finds the key in step 2 and checks that the
book is absent from the catalog. When the book returns at \(A\),
the observer sends it to reporting. To see which keys a recovery
scan must include, we first specify when a comparison justifies
omitting a write.

\subsection{Sharing an observation without losing an obligation}

\given{Identities are fixed after the last reconfiguration or
invalidation. Each admitted read has a committed observation point
and a stable scope. Crashes preserve durable decisions. Service
times have no fixed bound.}

Index events by the natural numbers. For a pair \(i=(r,k)\), the
reader \(r\) returns a projected row or absence for key \(k\) in
an ordered key space. We call a nonabsent projection \emph{live}.
Here a live projection requires a live source row at that key.
A single source read may cover many such pairs. We date the
opening of the read to the instant the source fixes the image
that supplies its result. Querying a snapshot again does not
give it a later opening time. Each read can give rise to at most
one admission per pair.

\paragraph{From a read to a write.}
Fix the scope and deletion policy for each reader. For a pair
in scope, an authorized read is \emph{actionable} if it determines
a live projection or establishes absence on a mirror. Under a
policy that preserves extra rows, an authoritative absence is
a \emph{known exclusion}.

Permission to send a write can change while the work is pending.
The observer must have permission at each attempt, including
retries. A removal also requires authority over the key and
enough remaining deletion allowance. Losing permission can delay
a write without changing which values are actionable. A failed
read advances no coverage. Serialize overlapping reads of a key
from acquisition through the durable decision, or enforce the
same order.

To \emph{admit} a value is to record a durable obligation to update
that copy. At admission the observer assigns an immutable number,
strictly increasing for the pair. The number orders the observer's
decisions and says nothing about transaction positions at the source.
The value and number form a \emph{packet}. A pending packet awaits
dispatch. Once dispatched it is \emph{in flight} until the observer
resolves the attempt. A \emph{receipt} supplies evidence of a matching
sink effect. Work may pass to a successor or require another
source read, so an intermediate value need never become visible.

\paragraph{What the sink accepts and what a client sees.}
A search service may accept a new price while a lookup still
returns yesterday's price. Call the value installed by the most
recently accepted effect for the pair the \emph{winner}.
Publication makes a winner visible through the reader, whose
current answer is \(y_i\).

A \emph{managed} sink accepts a new effect only above its
current \emph{order floor}. It advances that floor atomically with
the effect, including when the value stays the same or a removal
finds the key already absent. A retry with the same number must
agree on the contents. Publication exposes only the current winner.
The floor survives deletion. If the store removes the row or later
collects a tombstone, it may discard the floor only after excluding
all obsolete effects, including reordered requests from the same
session and retries arriving after tombstone expiry.

Every managed effect on a pair must come from a dispatch for
that pair in this ordered history. If another mapping writes the
same document or a cascading update changes the answer, we must
account for that interference.
If a restart loses the old orders, the observer must exclude
outstanding effects and publications and reestablish coverage.
An installed maximum of one cannot rule out a delayed request
numbered ninety. A
\emph{shared} sink allows other writers, for example an
application that also updates search. It permits late effects and
delayed publication of superseded values.

\paragraph{When a comparison can save a write.}
A \emph{baseline} records a previous source observation. A sound
comparison never equates different projections. With digests this
requires excluding collisions on the comparisons used. A
\emph{revisit} disables skipping on a match for one pair. A
\emph{required reread} obliges the observer to obtain a fresh
observation and account for the result, including any exclusion.
Both requirements survive a crash.

Return to Figure~\ref{fig:fork}. When the repair gives search the
sale price \(B\), keep the ordinary baseline at \(A\) and mark
search for a revisit. If the next ordinary scan sees \(B\), the
difference from \(A\) prompts an update to reporting. If it sees
\(A\), the revisit prompts an update to search despite the match.
The first two rules below implement these decisions. The others
preserve the resulting obligations as work moves through the queues.
\begin{enumerate}
\item An \emph{ordinary} observation covers every enrolled subscriber
to the baseline. Compare each actionable projection with the old
baseline. Admit the value or, on a sound match, skip it if neither
a revisit nor a required reread applies. On equality the observer
may instead defer to a pending reread covering the pair. Deferral
leaves the obligation intact and does not count as a skip.
In the same durable decision, install the new baseline and clear
the revisits discharged by ordinary admissions or exclusions.
If the observer cannot send a required write to a reader,
this decision must still record the packet or a covering
reread under rule 3. Otherwise the baseline cannot advance.
A joining reader starts with a required reread of its entire scope
even if a baseline already exists.
\item All other admitted observations are \emph{targeted}, including
recovery for one reader. Leave the common baseline unchanged and
admit every actionable value for the selected pairs, even on a
match. In the same decision mark a revisit whenever equality
cannot be established, including when exactly one side is live.
If neither side has a live value, any later insertion will differ.
Keep any earlier revisit until an ordinary admission or ordinary
exclusion clears it.
A required reread must account for its result even on a match.
On either path an excluded absence can retire an unsent live
packet without issuing a removal. A targeted exclusion against
a retained live baseline must leave a revisit.
\item Unsent work can pass to a later covering packet or to a
durable requirement to reread its authorized scope. Track at most
one attempt per pair. At dispatch, durably move the latest pending
packet into flight before issuing the write. Retain its identity
until resolution. A receipt must match an actual effect of that
packet. For managed delivery, observing the installed order with
matching contents can supply this evidence. On a shared sink,
reading back the desired price alone cannot tell us which writer
installed it. Retiring an attempt cannot clear a pending successor.
In shared delivery the observer may transfer an uncertain attempt
to repair, retaining any successor and otherwise requiring a fresh
read. The earlier write may still take effect.
\item To discharge a covering reread for a retained live comparison,
reobserve the key and account for the result, or establish that a
newer decision superseded the comparison and accounted for its
successor. Passing the upper key of a range suffices only with such
a coverage argument. Work arriving behind the cursor remains due
separately.
\item If a deletion is displaced, retain its key until revalidation
or drop any comparison that could suppress removal and require
membership checks covering the possible effects. A walk can miss a
key if an earlier insertion becomes visible too late. Exclude
earlier effects and publications before the walk or repeat forced
membership coverage after they can no longer interfere. For an
enumerated live extra, always admit a removal when a fresh source
read confirms absence and the observer has
deletion rights.
\end{enumerate}

Suppose the price changes from \(A\) to \(B\) while the observer
has lost permission to update reporting. If it records \(B\)
for comparison but saves work only for search, all subsequent
scans can find a match. Restoring permission alone would leave
reporting at \(A\).

Even when both readers accept writes, the write of \(B\) to
search may still be in flight when the next scan sees \(A\).
The observer records \(A\) as pending.
A receipt for \(B\) can now retire that attempt without canceling
the correction to \(A\).

\begin{lemma}[Projection of shared decisions]\label{lem:project}
Whenever a pair can skip an actionable value on equality, its
baseline projection is its latest admitted value. The corresponding
packet is pending, in flight or backed by an accepted effect in
the sink history. Replacing a packet by a covering required
reread disables skipping until a new admission. If these conditions
hold initially, the rules preserve them across shared decisions
and crashes.
\end{lemma}
\begin{proof}
Project the execution onto the events touching this pair, retaining
every update of the common baseline that affects it. Track the
last ordinary admission, its successors and any revisit. The
invariant holds initially by hypothesis.

By rule 1 every ordinary advance includes this pair. A skip leaves
the projection unchanged. A deferral preserves the covering reread,
which continues to forbid a skip. An ordinary admission records
both the new baseline and a new packet, possibly superseding a
pending one. If dispatch is blocked, the packet remains pending
or passes to a covering reread under rule 3. Restoring permission
changes neither record.

A targeted admission leaves the baseline unchanged. If the new
value differs from it or equality is unknown, rule 2 disables
skipping. On a sound match, the new pending packet itself carries
the baseline value, even if another packet is in flight. Any
previously permitted skip remains justified and any earlier revisit
remains in force.

Where the policy preserves extra rows, confirmed absence can
exclude an unsent value. An ordinary exclusion drops the live
comparison. A targeted exclusion that retains it leaves a revisit.
In both cases the old comparison cannot suppress a returning row.
If a removal is displaced, rule 5 either keeps the key covered or
disables the absence comparison and preserves the obligation to
look for the extra.

At dispatch the packet becomes the tracked attempt. By rule 3
only a matching receipt can retire it as successful. Any successor,
including a covering reread, survives. Transferring an uncertain
attempt to repair preserves a successor or requires a fresh read.
Whenever a broader obligation replaces a packet, the pair must
belong to the part of the scope still to be traversed or to a
separate successor. By rule 4 finishing the pass cannot lose that
obligation. Equality can save a duplicate packet but cannot
discharge the reread.

Each durable decision survives a crash as a whole. The remaining
events leave this pair's local record unchanged, completing the
induction. The invariant tracks the observer's work. An outside
writer can still change the sink independently.
\end{proof}

Advancing the baseline for reporting after updating only search in
Figure~\ref{fig:fork} would violate the invariant. So would restoring
the baseline alone after losing pending work.
In either case equality could suppress every future correction.

For a new reader, begin including it in ordinary observations as
soon as it registers. Require a full pass opened after registration
and force admission even on a match during that pass. An earlier
pass may already have crossed unchanged keys. Delaying ordinary
service until the new pass finishes can miss intervening changes.
The same initialization works after state loss once outstanding
effects and orders have been accounted for.

\subsection{Implementing a covering reread}\label{sec:coverage}

In Section~\ref{sec:vanish} the missing book would have appeared
in the recovery pass if the observer had also scanned its own
comparison records. More generally, to implement rule 4 we merge
the live source keys, keys with retained live comparisons and keys
marked for a revisit for this reader. For a mirror authorized to
remove extras, include the sink keys as well.

At opening, freeze the upper endpoint at the greatest in-scope key
across these inputs, including local keys under the same
serialization used to open the obligation. The set can change
during the pass. An admission requiring a key behind the cursor or
above the endpoint leaves a separate successor obligation. A source
change the observer has yet to see may await ordinary observation.

Use the same key order on every input. For a page of size \(s\),
request the first \(s\) distinct keys in the remaining interval
from each input. A shorter reply must exhaust the queried range.
If the other inputs already supply at least \(s\) distinct candidates,
we may query the source last and clip its range at the \(s\)th
smallest candidate, inclusive. The source query still has a limit
of \(s\) rows.

Process just the first \(s\) distinct keys of the merged replies,
or all if fewer. For each of these keys missing from the source
page, obtain a fresh authoritative point result. An unknown result
leaves the cursor and obligations unchanged. Commit the decisions
and the cursor advance past the last processed key together.
Close the interval on exhaustion.

If an interface can truncate a page before exhausting the range or
reaching the row limit, this procedure can miss a key. With \(s=2\),
source keys 1, 2, 7 and local keys 1, 7, a source reply containing
only 1 lets the observer confirm 7 and advance past 2. Repeating the
same replies can hide 2 forever. Using a one-key prefix on every input
suffices when each nonempty range returns at least its first key.

\begin{lemma}[Reaching a deferred comparison]\label{lem:renew}
Suppose the frozen interval is finite, the local prefix remains
complete through each page commit and decisions commit together
with progress. The observer can ensure local completeness by
serializing admissions from acquisition of that prefix through
commit, even if it queries the sink earlier. A pass cannot
cross a retained live comparison unless it processes that key or
an intervening decision supersedes the comparison. With continuing
successful service of the pass and every required successor, a
deferred live comparison is eventually reobserved or superseded.
\end{lemma}
\begin{proof}
Consider each input at the instant it was read. Within any queried
range, a key omitted because the query reached its row limit has
at least \(s\) smaller distinct keys in that input. This includes
a source query that reaches the row limit inside a clipped range.
A source key beyond the clipping point has at least \(s\) smaller
distinct candidates from the other inputs. In either case the
omitted key cannot be among the first \(s\) distinct keys of the
union. The merged prefix is therefore complete for the acquired
inputs, even when their observation times differ.

When the pass opens, each deferred live comparison in scope is
present locally and its key lies at or below the endpoint. Until
superseded it remains in the local input while ahead of the cursor.
Completeness of the prefix forces a decision, possibly an exclusion,
before the cursor can pass it. Each successful page either closes
the interval or strictly shortens its finite remainder. An obligation
added behind the cursor survives in a successor pass with the same
opening rule. Continued service therefore reaches the key.
\end{proof}

In step 2 of Section~\ref{sec:vanish}, the retained entry for the
book now prompts a point read at the primary, which confirms
absence. For a mirror with deletion rights the observer admits a
removal. For a copy that preserves extras it records an exclusion. Either way, this
targeted read leaves the common baseline at \(A\) and marks the
pair for a revisit. If the book returns at \(A\) before the next
ordinary observation, that revisit forces admission of \(A\).
If the book is still absent, the ordinary observation clears the
live comparison. Neither case requires a permanent tombstone at
the source.

Lemma~\ref{lem:renew} accounts for retained comparisons. It cannot
prevent a new edit behind the cursor or discover an extra row hidden
from sink enumeration. Conversely, a scan of sink
membership alone can miss a retained comparison, as the example
shows.

For a managed mirror the observer can wait for earlier attempts
to complete and become visible before opening a replacement
membership scan. With no outside writer, an earlier insertion
then cannot first appear after the scan has passed its key. At
a shared sink where a timed-out write may still take effect,
we need renewed coverage or a record of the key.

An observer may store only live projections for
comparison. A missing entry never certifies completion of a
deletion. For instance, an ordinary read prompted by a hint may
find a key absent at the source when the observer has neither a
live comparison nor a revisit for the pair. Outside initial
seeding the observer may ignore this result. We model that as an
idle step preserving all obligations and counting as neither a skip
nor a visit. For an extra row present only at the sink,
the observation in the next proof comes from a membership scan
or explicit repair.

\subsection{Progress with and without ownership}

A scheduler could deliver every queued packet in
Section~\ref{sec:vanish} and still miss the book forever. Conversely,
even a scan that reaches every key need not lead to a write. On a
busy key every packet could be replaced before its turn. We need
both coverage and service, with fairness stated for a pair even
when its packet keeps changing. The following assumptions can hold
for that pair while another sink is down.
\begin{itemize}
\item \emph{Coverage.} Recurring scans advance through finite
ordered intervals by successful durable page commits and begin
again. Every sufficiently late pass includes any persistently live
source key and, for a mirror, any key with a persistently live
winner. Crossing the key supplies a fresh authoritative read.
Forced coverage bypasses equality suppression. A mirror can
find a persistent extra through retained keys or by enumerating
the reader. In the latter case visibility at the sampling times
matters, as we explain below.
\item \emph{Dispatch.} The scheduler repeatedly sweeps pending work
with a finite endpoint fixed for each sweep. Replacing a packet
by a covering reread leaves the pair pending, including when the
packet was a removal of a still-live extra. Every sufficiently
late sweep includes a continuously pending pair. Crossing the pair
protects its turn through packet replacements and restarts.
A protected reread eventually succeeds and accounts for the result
without suppression. A stable actionable result supplies a new
packet. The observer cannot replace an available protected packet
with another reread before dispatch. Once any earlier attempt
clears, dispatch remains enabled across packet replacements and
eventually occurs.
\item \emph{Completion and publication.} Every attempt ends with a
matching receipt or the shared transfer to repair allowed by rule 3.
If shared dispatches for the pair continue indefinitely, then for
every cutoff there must be a dispatch after that cutoff that obtains
a matching receipt.
In both modes, if the reader continuously disagrees with the
winner, the sink must eventually publish its then current
winner. This applies even when the winner changes or disagrees
with the source.
\end{itemize}

In managed delivery every admission number exceeds the initial
floor and a successor waits for the outstanding attempt to finish.
After a shared transfer a fresh correction must remain eligible.
These conditions allow queues to stay nonempty indefinitely.

Even a reliable sink can fail to get this service when local
space is limited. Suppose an ordinary page always takes the only
slot freed by the preceding write. A waiting repair may never fit.
If the repair page fits on its own and earlier writes complete,
reserving the next turn for the interrupted repair, including any
repeated membership read, rules out this execution.

To see why publication matters for coverage, consider a book
removed from the source whose row still wins at a shared
sink. Suppose the index publishes the row between
membership queries, but a delayed removal hides it again before
the next query. If this repeats indefinitely, every scan can
finish and the sink can keep publishing its winner,
yet the scans never find the book. Even the delayed removals
agree with the source.

For a managed reader this execution is impossible. If the winner
stays live, the reader cannot keep showing absence forever.
Once the row appears, only a live winner can be published. The same argument
works on a shared route after the last delayed publication of
absence, or we can retain the key independently of the reader.

\begin{theorem}[Visible convergence]\label{thm:recover}
Suppose the actionable projection for a pair settles at \(x\).
Assume the initial invariant of Lemma~\ref{lem:project}, the
preceding rules (including coverage of displaced removals) and
publication service. For recurring scans, require service of pending
work and attempts only if the source key or a mirror's winner
remains live from some point on. The reader eventually shows \(x\)
permanently under either of the following conditions.
\begin{enumerate}
\item Managed delivery accounts for every possible effect in
admission order, with sound comparisons and ordinary coverage.
\item Shared delivery has a cutoff after which no external effect,
delayed publication or effect of a write based on a read opened
before settlement introduces a value other than \(x\). This includes
earlier attempts transferred to repair. Require recurring forced
coverage or a single forced read opened after settlement, admitted
after the cutoff and served under the stated work conditions.
\end{enumerate}
\end{theorem}

\begin{proof}
In managed delivery, only finitely many reads opened before
settlement. Each supplies at most one admission number for the
pair and each such number can advance the floor at most once.
Thus even if retries continue indefinitely, there is a cutoff
after the last successful advance by an obsolete packet. In shared
delivery use the assumed cutoff.

Once the winner equals \(x\) after the cutoff, it stays correct.
Publication service then gives permanent agreement. In particular,
a deferred insertion can disappear before the observer ever issues
the write. If \(x\) is absence and the winner is already absent
after the cutoff, agreement needs no new removal or receipt.

Suppose then that the winner stays wrong. Either the source key is
live or \(x\) is an authorized absence and the winner is live.
With recurring coverage, progress through finite passes supplies a
fresh read after both settlement and the cutoff. In the single
repair case the read need only open after settlement, provided
admission follows the cutoff.

Consider first a managed decision to skip. By
Lemma~\ref{lem:project} the latest admitted packet carries \(x\),
even if admitted before settlement. If it had already taken effect,
the winner would be correct. If it is in flight, managed completion
requires a matching receipt. No lower order can undo its effect
and all successors carry \(x\). The remaining possibility is that
the packet is pending.

An ordinary decision that does not skip can admit a new packet or
defer to a covering reread. Lemma~\ref{lem:renew} ensures renewed
observation of a retained live comparison unless it is superseded.
Rule 5 covers a displaced removal. In shared delivery a forced read
admits work even on a match.

In all these pending cases, serialization of observations ensures
that any successor carries \(x\) or requires a reread. If dispatch
never occurs, the pair stays pending and a sweep must protect its
turn through replacements. A required reread then supplies \(x\).
Once any earlier attempt clears, dispatch remains enabled and must
occur. In managed delivery the packet must install \(x\) unless an
order at least as high has already installed it.

In shared delivery, if no correct effect occurs, each transfer to
repair leaves work requiring another dispatch. The same argument
then gives infinitely many new dispatches of \(x\). By the
completion assumption some such dispatch obtains a matching
receipt, which requires an effect of \(x\). Both cases contradict
persistent disagreement.
\end{proof}

For finitely many pairs satisfying the hypotheses, the maximum of
their convergence times gives simultaneous agreement on the settled
pairs. It supplies neither a common transaction cut during copying
(Figure~\ref{fig:cuts}) nor a detectable instant when remote
uncertainty ends. The shared cutoff concerns \emph{effects}.
Stopping an external writer today need not prevent one of its
requests from taking effect tomorrow.

\paragraph{The cost of forgetting one key.}
Suppose the observer learns a new price for one of \(n\) books
while repairing a book outside this set. It updates the baseline but has
room to record only that the whole catalog needs repair. In
history \(i\) the index and source agreed on every price until
book \(i\) changed. Suppose all \(n\) histories leave the
same current catalog and exactly the same information at the
observer, including its baseline, repair flag, cursor and any
record of earlier requests. Assume prices now stay
fixed, the index has no other writer and a replacement reveals
nothing about the previous price.

Even with the current catalog supplied for free, the observer must
replace all \(n\) entries in the worst case. After any proper
subset has been replaced, any untouched book could still be the
one with the old price. With \(q<n\) preliminary checks of
individual prices, the exact worst case drops to \(n-q\)
replacements by the argument of Section~\ref{sec:forget}.
Remembering which key changed would have sufficed for a single
write. This cost arises even if the observer never needs to reread
the source.

A new admission during each repair can keep the flag set for
another traversal. Individual books can converge while repair
continues indefinitely. To bound the time to agreement we need to
know how often the observer and each sink can serve each
book.

\section{Budgets over many keys}\label{sec:price}

Suppose the shop can look up three prices per round. Search can
accept all three updates, but reporting can take only two. With
six books we can read the catalog in two rounds and send every
price to reporting in three. Yet if we require search to show
each price after two stable rounds and reporting after three,
we can serve only five books.

Consider what the search deadline would force us to do with six.
In any two consecutive rounds we must read every book, since the
price of an unread book could change without our knowing it. This
uses all six read slots. Sliding the window forward one round shows
that we must read each book every other round. For a book read in
rounds 1, 3 and 5, only the middle read tells us the price of a
sale lasting from round 2 through round 4. By the end of round 4
reporting must show the sale price.

If every read required a corresponding write to reporting, we
would need three writes per round on average. The difficulty is
to force that much work in a \emph{single} execution. The observer
can skip a write if the price already agrees, save a sample to
send later or even guess the price. As in Section~\ref{sec:tree},
one observation can serve every subscriber. Here each extra look
at one book also costs a chance to inspect another.

\subsection{Two readers}

\given{At each round boundary each of the \(N\) known keys can
take any of its possible values, independently of the other keys
and of earlier rounds. We require agreement after every stable window, starting
from arbitrary copies. Writes become visible within the round.
No hints are guaranteed.}

The observer can make up to \(q\) point reads per round, choosing
each key in light of earlier replies and retaining arbitrary state.
A read returns the whole current row, including authorized absence
where applicable. This is the only source of information about
changes. Each reader's required answer at a key is a nonconstant
function of that row alone.

The \emph{fast reader} can accept an update for every row we read.
The slow reader has \(b\) write slots per round. In one slot the
observer can replace the answer at any key it chooses,
unconditionally and independently of all other answers. It may
use a read from that round or write a key it did not read.
We charge one slot per row when sending a write, even if a
request batches many rows. Switching the whole table with a
single pointer change would require a different model.

Write \(D\) and \(d\) for the rolling deadlines of the fast and
slow readers, respectively. All parameters are positive integers.
Typically \(D\le d\).

\begin{theorem}[Joint capacity]\label{thm:ro-frontier}
Write \(d=hD+e\), \(0\le e<D\). A deterministic policy exists
exactly when
\begin{equation}\label{eq:ro-capacity}
 N\le C(q,b,D,d)=\min\{qD,\ bd,\ h(D-e)b+eq\}.
\end{equation}
The upper bound on capacity holds even on fault-free executions
with speculation and unlimited memory, charging only distinct reads
and net key changes per round.
A fixed schedule using only same-round observations attains the bound,
charging every replacement. It also repairs silent disturbances that
restart the affected window.
\end{theorem}

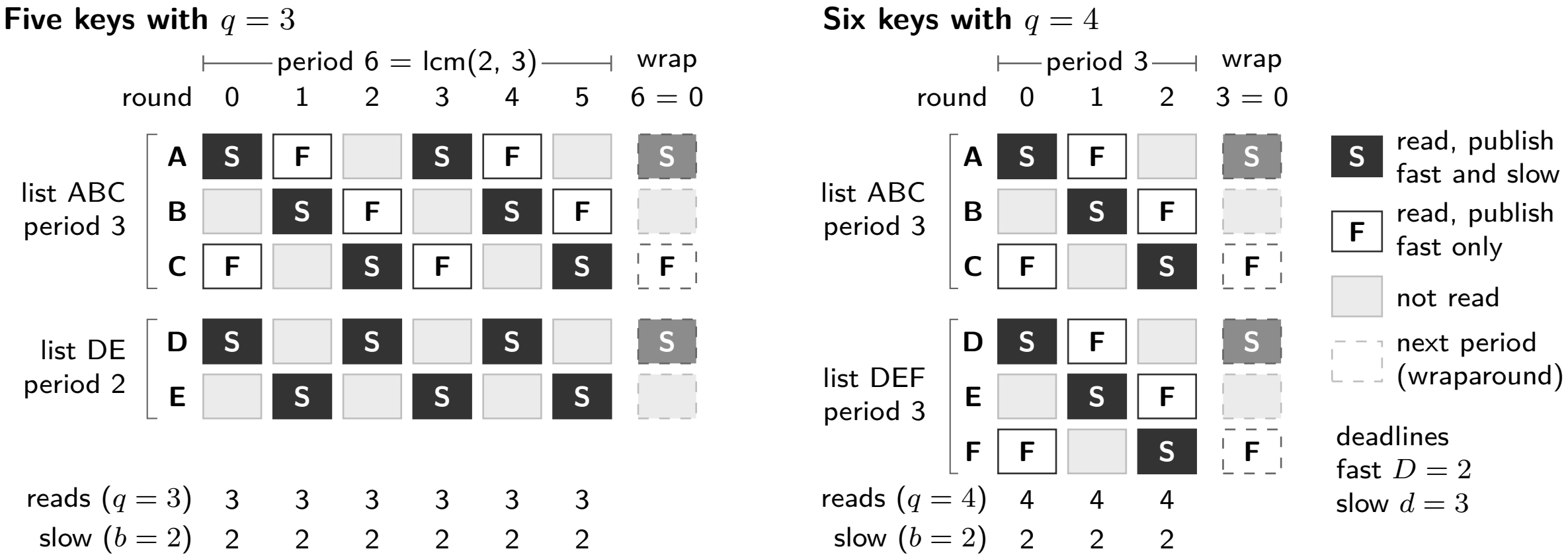
\begin{figure*}[!t]
\begingroup\centering{\setlength{\abovedisplayskip}{0pt}\setlength{\belowdisplayskip}{0pt}
\begin{equation*}
\begin{tikzpicture}[
  x=1cm, y=1cm,
  font=\sffamily\footnotesize,
  cell/.style={minimum width=0.58cm, minimum height=0.44cm, inner sep=0pt, line width=0.5pt},
  cS/.style={cell, fill=black!80, draw=black!80, text=white, font=\sffamily\footnotesize\bfseries},
  cF/.style={cell, fill=white, draw=black!80, font=\sffamily\footnotesize\bfseries},
  cI/.style={cell, fill=black!8, draw=black!25},
  gS/.style={cS, fill=black!45, draw=black!60, dashed},
  gF/.style={cF, draw=black!60, dashed},
  gI/.style={cI, dashed},
  hdr/.style={inner sep=1pt},
  key/.style={inner sep=1pt, font=\sffamily\footnotesize\bfseries},
  ttl/.style={font=\sffamily\small\bfseries, inner sep=0pt, anchor=west}
]
% ================= Left panel: q = 3, five keys =================
\node[ttl] at (0,6.8) {Five keys with $q=3$};

% period bar and wrap marker
\draw[black!60, line width=0.5pt] (2.01,6.3) -- (2.01,6.46) (2.01,6.38) -- (6.09,6.38) (6.09,6.3) -- (6.09,6.46);
\node[hdr, fill=white] at (4.05,6.38) {period 6 = lcm(2, 3)};
\node[hdr] at (6.65,6.38) {wrap};

% round header
\node[hdr, anchor=east] at (1.95,6.05) {round};
\foreach \x/\t in {2.3/0,3.0/1,3.7/2,4.4/3,5.1/4,5.8/5} \node[hdr] at (\x,6.05) {\t};
\node[hdr] at (6.65,6.05) {6 = 0};

% keys and lists
\foreach \y/\k in {5.45/A,4.9/B,4.35/C,3.6/D,3.05/E} \node[key] at (1.75,\y) {\k};
\draw[black!60] (1.55,5.67) -- (1.45,5.67) -- (1.45,4.13) -- (1.55,4.13);
\node[hdr, anchor=east, align=right] at (1.28,4.9) {list ABC\\period 3};
\draw[black!60] (1.55,3.82) -- (1.45,3.82) -- (1.45,2.83) -- (1.55,2.83);
\node[hdr, anchor=east, align=right] at (1.28,3.325) {list DE\\period 2};

% cells: S = read and publish fast and slow, F = read and publish fast only
\foreach \x/\y in {2.3/3.6,3.7/3.6,5.1/3.6, 3.0/3.05,4.4/3.05,5.8/3.05,
                   2.3/5.45,4.4/5.45, 3.0/4.9,5.1/4.9, 3.7/4.35,5.8/4.35}
  \node[cS] at (\x,\y) {S};
\foreach \x/\y in {3.0/5.45,5.1/5.45, 3.7/4.9,5.8/4.9, 2.3/4.35,4.4/4.35}
  \node[cF] at (\x,\y) {F};
\foreach \x/\y in {3.0/3.6,4.4/3.6,5.8/3.6, 2.3/3.05,3.7/3.05,5.1/3.05,
                   3.7/5.45,5.8/5.45, 2.3/4.9,4.4/4.9, 3.0/4.35,5.1/4.35}
  \node[cI] at (\x,\y) {};

% ghost column: round 6 repeats round 0
\node[gS] at (6.65,3.6) {S};
\node[gI] at (6.65,3.05) {};
\node[gS] at (6.65,5.45) {S};
\node[gI] at (6.65,4.9) {};
\node[gF] at (6.65,4.35) {F};

% per-round totals
\node[hdr, anchor=east] at (1.95,2.02) {reads ($q = 3$)};
\node[hdr, anchor=east] at (1.95,1.62) {slow ($b = 2$)};
\foreach \x in {2.3,3.0,3.7,4.4,5.1,5.8} {
  \node[hdr] at (\x,2.02) {3};
  \node[hdr] at (\x,1.62) {2};
}

% ================= Right panel: q = 4, six keys =================
\begin{scope}[xshift=8mm]
\node[ttl] at (7.4,6.8) {Six keys with $q=4$};

\draw[black!60, line width=0.5pt] (9.16,6.3) -- (9.16,6.46) (9.16,6.38) -- (11.14,6.38) (11.14,6.3) -- (11.14,6.46);
\node[hdr, fill=white] at (10.15,6.38) {period 3};
\node[hdr] at (11.7,6.38) {wrap};

\node[hdr, anchor=east] at (9.1,6.05) {round};
\foreach \x/\t in {9.45/0,10.15/1,10.85/2} \node[hdr] at (\x,6.05) {\t};
\node[hdr] at (11.7,6.05) {3 = 0};

\foreach \y/\k in {5.45/A,4.9/B,4.35/C,3.6/D,3.05/E,2.5/F} \node[key] at (8.91,\y) {\k};
\draw[black!60] (8.76,5.67) -- (8.68,5.67) -- (8.68,4.13) -- (8.76,4.13);
\node[hdr, anchor=east, align=right] at (8.48,4.9) {list ABC\\period 3};
\draw[black!60] (8.76,3.82) -- (8.68,3.82) -- (8.68,2.28) -- (8.76,2.28);
\node[hdr, anchor=east, align=right] at (8.48,3.05) {list DEF\\period 3};

\foreach \x/\y in {9.45/5.45,10.15/4.9,10.85/4.35, 9.45/3.6,10.15/3.05,10.85/2.5}
  \node[cS] at (\x,\y) {S};
\foreach \x/\y in {10.15/5.45,10.85/4.9,9.45/4.35, 10.15/3.6,10.85/3.05,9.45/2.5}
  \node[cF] at (\x,\y) {F};
\foreach \x/\y in {10.85/5.45,9.45/4.9,10.15/4.35, 10.85/3.6,9.45/3.05,10.15/2.5}
  \node[cI] at (\x,\y) {};

% ghost column: round 3 repeats round 0
\node[gS] at (11.7,5.45) {S};
\node[gI] at (11.7,4.9) {};
\node[gF] at (11.7,4.35) {F};
\node[gS] at (11.7,3.6) {S};
\node[gI] at (11.7,3.05) {};
\node[gF] at (11.7,2.5) {F};

\node[hdr, anchor=east] at (9.1,2.02) {reads ($q = 4$)};
\node[hdr, anchor=east] at (9.1,1.62) {slow ($b = 2$)};
\foreach \x in {9.45,10.15,10.85} {
  \node[hdr] at (\x,2.02) {4};
  \node[hdr] at (\x,1.62) {2};
}

\end{scope}
\begin{scope}[xshift=11mm]
\node[cS, minimum width=0.5cm, minimum height=0.4cm] at (12.45,5.45) {S};
\node[hdr, anchor=west, align=left] at (12.8,5.45) {read, publish\\fast and slow};
\node[cF, minimum width=0.5cm, minimum height=0.4cm] at (12.45,4.7) {F};
\node[hdr, anchor=west, align=left] at (12.8,4.7) {read, publish\\fast only};
\node[cI, minimum width=0.5cm, minimum height=0.4cm] at (12.45,4.05) {};
\node[hdr, anchor=west] at (12.8,4.05) {not read};
\node[gI, fill=white, minimum width=0.5cm, minimum height=0.4cm] at (12.45,3.4) {};
\node[hdr, anchor=west, align=left] at (12.8,3.4) {next period\\(wraparound)};
\node[hdr, anchor=north west, align=left] at (12.2,2.8)
  {deadlines\\fast $D=2$\\slow $d=3$};
\end{scope}
\end{tikzpicture}
\end{equation*}}\par\endgroup
\caption{Serving five and six books with two reporting slots per
round. Each dark cell sends a price to both readers and each
outlined cell sends it only to search. The dashed column repeats
the first round. Numbering ABC from zero, in column \(t\) we
read \(t\bmod 3\) for both readers and \((t+2)\bmod 3\) for
search alone. A fourth read lets us do the same for DEF.}
\label{fig:matrix}
\end{figure*}

The first two terms count how many keys we can read in \(D\)
rounds and write in \(d\) rounds. The third reflects how those
reads and writes must fit together. With \(D=2,d=3\) it reduces
to \(b+q\), so the sixth book requires either a fourth read or a
third reporting slot per round. Figure~\ref{fig:matrix} shows how
the extra read helps. Since the schedule sends only values it
just observed, the same capacity holds if every replacement
requires a witness.

With deadlines and \(b\) fixed, each extra read per round adds
\(D\) keys up to \(q=bh\), then \(e\) keys for each of the next
\(b\) reads. Beyond that point reporting is at capacity.
Monotonicity gives a simple Pareto test for integer budgets.
A feasible allocation is minimal exactly when reducing any one
positive budget by one makes~\eqref{eq:ro-capacity} fail.

\paragraph{Forcing useful inspections.}
For the upper bound on capacity it suffices to find two rows
at each key that both readers distinguish. Take two that differ at the fast reader.
If they agree at the slow reader, choose a third row with a
different slow answer. Its fast answer differs from at least one
of the first two. Restrict the input to the resulting pair and
call the two values bits. Mapping any other output to either bit
preserves all required agreements and can only reduce the number
of changes at a reader.

We construct an execution in which the source starts each round
with the bit opposite to the one that reporting showed at the end
of the preceding round. We do this for every key. Since the policy
is deterministic we can generate the whole sequence in advance by
simulation, with no hints or disturbances.

The same construction will be useful with several slow readers.
For that case suppose each key holds a vector of \emph{independently
mutable} bits. The fast reader sees the whole vector and slow
reader \(r\) sees bit \(r\), with budget \(b_r\) and deadline
\(d_r\). We can then choose each bit to oppose its own reader
in the same execution.

\begin{lemma}[Inspection boundaries]\label{lem:ro-anchor}
Fix a key. Let \(u(t)\) be the round of its latest read through
round \(t\). If slow reader \(r\)'s answer last changed in round
\(v\le t\), put \(w_r(t)=u(v)\). This is the latest read that
could have informed the change, even if the policy guessed. Start
rounds at one and use zero for a missing read or change. Every
feasible policy satisfies
\[
             t-u(t)<D,\qquad t-w_r(t)<d_r .
\]
The first inequality holds on every input. The second holds
simultaneously for every key and reader on the opposing input.
\end{lemma}

\begin{proof}
If the last \(D\) rounds contain no read of this key, setting its
row to either of two constants throughout those rounds gives the
same transcript through \(t\) but requires different fast answers.

For the slow reader put \(w=w_r(t)\). No read of the key occurs
in \((w,v]\). In \((v,t]\) every read returns the complement of
the reader's final bit on coordinate \(r\), since its answer no
longer changes. We can therefore hold just that coordinate at
the complement throughout \((w,t]\) without altering any reply.
The policy makes the same decisions and leaves the same final
bit at the reader. If \(t\ge w+d_r\), that bit is wrong at the
deadline on the modified input.
\end{proof}

For one slow reader, omit the subscript \(r\). Let \(D=2,d=3\)
and suppose reporting initially shows zero. We read in rounds
1 and 3, forward the first sample
in round 2 and leave reporting unchanged through round 4. The
opposing values are \(1,1,0,0\). We see exactly the same replies
on \(1,0,0,0\), where reporting must show zero by the end of
round 4. It still shows one. Our last read was in round 3, so
\(u(4)=3\). At the time reporting changed, however, the last
read was in round 1. That leaves \(w(4)=1\), already three
rounds old.

Suppose instead that we also read in round 4 and update reporting
then. The two changes in rounds 2 and 4 now correspond to reads
in rounds 1 and 4. Between those reads are two gaps, from 1 to 3
and from 3 to 4, of total length three. Even if we send the zero
saved in round 3, we cannot postpone the second write to round 5.
The alternative history still requires zero in round 4.

\begin{proof}[Necessity in Theorem~\ref{thm:ro-frontier}]
On the opposing input, list the gaps between successive read
rounds for each key, starting at zero. Each gap has length at
most \(D\). Whenever the slow answer changes, close a block of
gaps, including any gap ending in that round. A block closed at
\(t\) has total length \(u(t)-w(t-1)\le d\) by the lemma, even
if the block is empty. At horizon \(T\) each key has at most one
unfinished block, of length less than \(d\).

This gives the count we wanted for six books. A block of length
at most three can contain only one gap of length two. In general
the gaps can have different lengths, so we split their cost
between reads and changes. Charge \(e\) to the read ending a
gap of length \(g\) and the excess \((g-e)_+=\max(g-e,0)\)
to the block. This covers the length of the gap. If at most
\(h\) gaps in a block exceed \(e\), the excesses sum to at most
\(h(D-e)\). Otherwise they sum to at most
\(d-(h+1)e=h(D-e)\).

Through round \(T\) we have at most \(qT\) reads and \(bT+N\)
blocks. Each key contributes completed gaps of total length
\(u(T)\ge T-D+1\), giving
\[
             N(T-D+1)\le eqT+h(D-e)(bT+N).
\]
Dividing by \(T\) and letting \(T\) grow gives the third bound
in~\eqref{eq:ro-capacity}. Charging \(D\) per read or \(d\) per
block gives the other two. The deadline windows overlap, but the
gaps we counted for a key are disjoint.
\end{proof}

\begin{proof}[Attainment]
Give each of the \(b\) slow write slots its own cyclic list of
keys, with no key on two lists. With \(g\) read slots per round
a list can hold any \(L\le\min(gD,d)\) keys. For each nonempty
list, in round \(t\) read the distinct positions
\((t+jD)\bmod L\) for \(0\le j<g\). Send all these answers to
the fast reader and the one at \(t\bmod L\) to the slow reader.

From any starting round \(s\) a key is \(w<L\) steps from its
turn at the slow reader. Write \(w=jD+x\) with \(0\le x<D\).
Since \(L\le gD\), we have \(j<g\). The fast reader therefore
gets a sample taken in round \(s+x\) and the slow reader one
taken in round \(s+w\). The two rounds may coincide. Both
deadlines hold even if \(s\) is the first round after startup
or a disturbance.

Distribute \(\min(q,bh)\) read slots with at most \(h\) per list,
giving \(D\) positions per slot. If \(q>bh\), assign one more
read to each of up to \(b\) lists to extend it from \(hD\) to \(d\).
The resulting capacity
\[
 D\min(q,bh)+e\min((q-bh)_+,b)
\]
equals the minimum in~\eqref{eq:ro-capacity}, by considering \(q\)
below \(bh\), between \(bh\) and \(b(h+1)\) and above \(b(h+1)\).
Pad unused positions with idle entries. The construction includes
\(d<D\), where \(h=0\) and capacity is \(d\min(q,b)\).
\end{proof}

\subsection{Bounded publication delay}\label{sec:lag}

Suppose now that a write can take several rounds to become
visible. We still charge a slot in the round when the observer
issues the write. Use ordered publication as in
Section~\ref{sec:residual}, starting with arbitrary copies and
no pending effects.

\begin{corollary}[Residual deadlines]\label{cor:lag}
Use the two-reader model with visible deadlines \(L_i\). If every
lag from zero to \(\delta_i\) is possible, including simultaneous
maximum delays, feasibility is exactly Theorem~\ref{thm:ro-frontier}
with the two positive deadlines \(L_i-\delta_i\). A nonpositive
residual deadline is impossible for a nonempty instance.
\end{corollary}

\begin{proof}
Apply Lemma~\ref{lem:residual} to each reader and use the
same-round schedule for sufficiency. At a nonpositive residual
deadline the initial answer could still be wrong when first due.
\end{proof}

With \(q=3,b=2\), visible deadlines of two and four rounds fit
six keys under immediate publication. Allowing one round of
reporting delay reduces the capacity to five.

To see why order matters, allow two rounds of delay. Suppose the
observer sends a live row in round one and a removal in every
round thereafter. The next two removals take effect immediately.
The live row arrives late in round three, after both removals.
Delay all subsequent removals by two rounds. With blind
replacement the reader still shows the row at the end of round
four despite three stable rounds of absence and a fresh removal
in each.

\subsection{A shared calendar}\label{sec:calendar}

Return to immediate publication and suppose several slow readers
share the same reads. Even if we can serve each one separately,
their preferred read schedules may differ. We need to know when
a single schedule will work for all of them.

A \emph{calendar} fixes which keys we read in each round and
which keys we write to each slow reader. The values come from
the actual replies. Initially \(u_k=w_{rk}=0\). On reading key
\(k\) in round \(t\) set \(u_k=t\) and send the fast reader its
answer. A scheduled write to slow reader \(r\) forwards the newest
sample (including a read in that round) and sets \(w_{rk}=u_k\).
If \(u_k=0\), the slot stays idle.

\begin{theorem}[Fixed calendars]\label{thm:ro-calendar}
Suppose each key has one independently variable bit per slow
reader. The fast reader sees the whole vector and each slow
reader requires its own bit. A policy exists if and only if
there is a fixed calendar within the budgets with \(t-u_k<D\)
and \(t-w_{rk}<d_r\) at every boundary. Only the necessity
argument needs independence. Any such calendar suffices for
arbitrary per-key functions of the observed row with the same
subscriptions and repairs silent boundary disturbances.
\end{theorem}
\begin{proof}
Record the read sets and the slow readers' net changes on the
opposing execution. Scheduling a write at each recorded change
gives exactly the two times in Lemma~\ref{lem:ro-anchor}, so the
calendar meets the bounds.

Conversely, \(t-w_{rk}<d_r\) puts the read for the last write
inside the window of \(d_r\) rounds ending at \(t\). That write
must also be inside the window, since it cannot precede the read.
If the projection was stable, the reader has its required answer.
The fast guarantee follows directly from \(t-u_k<D\). Both
arguments apply to windows starting after a disturbance.
\end{proof}

The proof of necessity can fail if all readers copy one price.
Opposing two readers might require two different prices for the
same book at once. We return to identical copies in
Section~\ref{sec:silent}.

For independent coordinates the ages \(t-u_k,t-w_{rk}\) give
an exact finite test. Form a graph with one vertex per safe
vector of ages. For each allowed round increment all ages,
reset the read ages of the inspected keys to zero and copy the
updated read age into the corresponding reader age on each write.
Discard transitions that reach a deadline. An infinite path exists
exactly when a cycle is reachable from all-zero ages. We can even
start with the actions on that cycle, since starting with smaller
ages can only decrease subsequent ages.

Keys with identical age vectors can be counted as a group and
assigned back to slots by any bijection, as in control under
population constraints~\cite[Section~V.A]{nilsson2020}. Requiring every write
to coincide with a read of its key gives an instance of
combinatorial pinwheel scheduling~\cite{mendoza2026}. The calendar
test also allows cached observations and covers policies that
adapt their choices to earlier replies.

\paragraph{A simple approximation.}
If the exact test is too large, we can choose a simple rotation
at the cost of relaxing the slow deadlines. When \(D\le d_r\)
and \(N\le qD\), give key \(k\) a read on
rounds congruent to \(k\bmod D\) and send to reader \(r\) on
rounds congruent to \(k\bmod P_r\), where
\[
 P_r=D\left\lceil N/(Db_r)\right\rceil .
\]
Since \(P_r\) is a multiple of \(D\), each write coincides with a
read. The largest residue classes have sizes \(\lceil N/D\rceil\)
and \(\lceil N/P_r\rceil\), within \(q\) and \(b_r\) respectively.
Reader \(r\) alone needs at least
\(L_r=\max(D,\lceil N/b_r\rceil)\) rounds when its deadline is
constrained to be at least \(D\). The rotation gives \(P_r<2L_r\)
for all readers simultaneously.

For five keys with \(D=2,q=3,b=2\) it gives four rounds even
though three are feasible. For \(D\ge2,q=D+1,b=D,N=D^2+1\),
the joint bound admits \(d=D+1\), while this rotation uses \(2D\).
The factor for this construction approaches two.

\paragraph{Pairwise tests can miss a key.}
Take \(D=4,q=6\) and two independent slow coordinates with
\((b_r,d_r)=(5,5),(3,7)\). Each reader together with the fast
reader allows 21 keys by~\eqref{eq:ro-capacity}. They limit
different gaps in the shared scan. To see this, count each gap
of length \(g\) once for every threshold \(i\) that it reaches,
using \(g=\sum_{i=1}^D{\bf1}_{g\ge i}\). At most \(qT\) gaps
reach \(i\). Each block for reader \(r\) can hold at most
\(\lfloor d_r/i\rfloor\) such gaps, giving another bound of
\((b_r T+N)\lfloor d_r/i\rfloor\). Taking the smallest bound at
each threshold, summing and letting \(T\) grow gives
\[
 N\le\sum_{i=1}^D\min\bigl(q,\min_r b_r\lfloor d_r/i\rfloor\bigr)
       =6+6+5+3=20 .
\]
The first slow reader limits gaps of length at least three and
the second limits gaps of length four. To serve twenty keys, in
round \(t\) add \(t\) modulo 20 to read offsets
\(0,4,7,9,13,17\) and to publication offsets \(0,4,9,13,17\)
and \(0,7,13\), respectively. The maximum circular gaps are
\(4,5,7\). The upper bound on capacity used a single execution
opposing both readers, which requires the independent choices above.

\subsection{What survives common scaling}\label{sec:scaled}

A schedule can fit an average budget yet need too many slots in
one round. Suppose a single key follows a cycle of length \(\ell\).
If we have \(\ell\) keys, we can start one at each point on the
cycle. In every round the keys together then use exactly the
resources that one key uses over the whole cycle. This observation
lets us determine which demands become feasible when the catalog
and all budgets grow by the same factor.

For a single key take the safe age graph of
Section~\ref{sec:calendar}, requiring a read in the round of
each write. Keep the \(v\) vertices where the read age is at
most each slow reader's age. Label each edge by a vector in
\(\{0,1\}^{r+1}\) recording the read and the writes to the
\(r\) slow readers. For every simple directed cycle \(C\), let
\(\ell_C\) denote its length and \(a_C\) the sum of its labels.
For budgets \(B=(q,b_1,\ldots,b_r)\), define
\[
 U(B)=\max\left\{\sum_C x_C\ell_C:\quad x_C\ge0,\quad
                        \sum_C x_C a_C\le B\right\}.
\]
An integer unit of \(x_C\) stands for one key at each phase of
\(C\). Allowing fractional weights gives a circulation problem.
Any balanced nonnegative flow decomposes into cycles by repeatedly
choosing a cycle of positive flow and subtracting the smallest
flow on its edges. Coordinating the reads of one key with the
writes that use them has a close analogue in joint replenishment
under uniform demands~\cite[Section~4]{jrp2015}. Here the peak
constraints apply to all keys together.

\begin{theorem}[Common scaling]\label{thm:ro-scale}
For independent slow coordinates, let \(M(B)\) be the maximum number
of keys with budgets \(B\) and fixed deadlines. Then
\[
       U(B)-(r+1)v < M(B)\le\lfloor U(B)\rfloor.
\]
Any rational demand \(N\le U(B)\) is feasible after multiplying
\(N\) and every budget by a suitable common positive integer.
No larger demand is feasible at any scale. The construction
uses only samples read in the round of the write.
\end{theorem}
\begin{proof}
First take a feasible calendar, which may forward saved samples.
Extract a reachable cycle from its finite safe age graph and
repeat the cycle periodically in both directions. Move each write
back to the most recent read of its key at or before that write,
merging duplicates. Every window that contained a read and its
forwarding still contains a write using a read in the window.
The peak in a round may increase, but the total use of each
resource over the period cannot.

Each key now traces a closed walk in the single-key graph.
Counting edge traversals over all keys and dividing by the period
gives a circulation of mass \(N\) within \(B\). Thus \(N\le U(B)\).
For a scaled calendar divide the circulation by the scale as well.

Conversely, for each integer unit of \(x_C\) place \(\ell_C\)
keys in distinct phases of \(C\). Together they use each edge
once per round, at cost \(a_C\), as in the uniform phase
construction of population scheduling~\cite[Section~VI.B]{nilsson2020}.
Starting with all ages zero only helps.

Every cycle uses a read, so the feasible polytope is bounded.
An optimal vertex is rational and has at most \(r+1\) positive
entries, since a linear dependence among the corresponding
columns would allow perturbations in both directions. Each
cycle has length at most \(v\), so rounding down the weights
loses fewer than \((r+1)v\) keys. To attain the exact scaled
optimum, clear denominators in both the cycle weights and the
rational target \(N\le U(B)\). We can then omit surplus keys
to meet the scaled demand.
\end{proof}

At the original scale, saving one projection for a single round
can help even with free choice of the scan. For \(D=3\), slow
deadlines \(4,6,8\) and \(B=(9,7,4,3)\), the capacity is 23 with
forwarding and 22 if every change requires a read of the same
key in that round.
Appendix~\ref{sec:cache-gap} proves this and shows how a fifth reader
forces a one-key loss below the fractional optimum \(23m\) at every
odd scale \(m\) under both rules. Both examples use independent
coordinates.

\subsection{When identical copies can share a scan}\label{sec:silent}

Suppose two readers show opposite values of the same availability
bit. We cannot choose a source bit that disagrees with both, but
we can oppose each reader in a \emph{separate} execution. With
predetermined point reads we can still combine the two calendars
we obtain. Their reads agree round by round and each reader has
its own write slots. The same reasoning applies whenever we can
fit all the read sequences into a common scan.

\begin{proposition}[Common inspections]\label{prop:embedding}
Consider a fixed finite menu of subsets of always-live keys, with
one such read per round. All readers subscribe to all keys. At
each key their views are nonconstant functions of that row.
Rows can change freely by key and time. The fast reader can accept
every observed row and slow readers have separate write budgets.
Suppose there is one admissible sequence of read sets with the
following property. For any sequence meeting fast coverage we
can drop a finite prefix and permute interchangeable keys so
that each remaining set is contained in the corresponding set
of the common sequence. Then
feasibility with each slow reader separately suffices for joint
feasibility, even for identical views.
\end{proposition}
\begin{proof}
For each slow reader choose two rows per key that both it and
the fast reader distinguish and extract a calendar by
Lemma~\ref{lem:ro-anchor}. The argument depends only on the
sets read and the ability to replay equal
replies. Apply the permitted permutation separately to each
calendar, ignoring any surplus rows in the common scan. We can
omit writes that relied on the discarded prefix, since every
remaining deadline window contains both a read and its
corresponding write. The construction also works with separate
limits on retained samples, using Theorem~\ref{thm:sample} below.
\end{proof}

For six books the search deadline forced a partition into two
groups of three. More generally,
with \(N=qD\) keys and \(q\) point reads per round we must inspect
each key exactly once in every \(D\) successive rounds. Sliding
this window forces the same groups of \(q\) keys to repeat.
All such partitions agree up to relabeling, so the criterion
from~\eqref{eq:ro-capacity} reduces to
\[
                 q\le b_i\lfloor d_i/D\rfloor
                 \quad\text{for every slow reader }i.
\]
Each reader can rotate the keys in a group through its own write
slots over successive visits, without saving any samples.

\paragraph{Spare point reads.}
Even when we have room to vary the groups, a shared scan can
sometimes attain all the individual bounds. Write
\(d_i=h_iD+e_i\) with \(h_i\ge1\) and \(0\le e_i<D\).
Over \(h_i\) visits reader \(i\) can write \(b_i h_i\) keys,
leaving a deficit \(k_i=(q-b_i h_i)_+\) for a group of \(q\).
Assume \(k_i\le b_i\). If all deficits vanish, capacity is \(qD\).
Otherwise define
\[
    K_0=\max_i k_i,\qquad \Delta=\max_{i:k_i>0}(D-e_i).
\]
The joint capacity \(C\) satisfies
\begin{equation}\label{eq:spare}
 qD-K_0\Delta\le C\le qD-\max_i k_i(D-e_i).
\end{equation}
Apply Theorem~\ref{thm:ro-frontier} to each slow reader in turn.
For \(k_i>0\) its third term is
\(qD-k_i(D-e_i)=b_i h_iD+k_i e_i\le b_i d_i\).
A zero deficit allows \(qD\). For the lower bound start with
\(q\) gaps of length \(D\) on a circle and shorten \(K_0\) of
them by \(\Delta\). Appendix~\ref{sec:rotate} shows how to
rotate the read positions so that every reader can write directly
from the current reads. The pairwise tests are therefore jointly
exact if one reader attains both maxima.
For example, this holds when all positive deficits are one, or all
constrained readers have the same remainder.

For \(D=2,q=8\) and \((b_i,d_i)=(5,3),(3,5),(2,7)\) the deficits
are \(3,2,2\). The common remainder is one, so thirteen keys fit.
Rotate the read offsets \(0,1,3,4,6,8,9,11\) modulo 13 and
write at offsets \(0,3,6,9,11\)
for the first reader, \(0,4,9\) for the second and \(0,6\) for the
third. The largest gaps are \(2,3,5,7\) respectively. All three
readers can ask for exactly the same price.

\paragraph{What a silent fault forces.}
An unreported overwrite gives us another way to force work
at several readers of the same price. Even if the price never
changes, the observer must allow for a copy becoming wrong
without warning. Return to slow deadlines \(4,6,8\) and budgets
\(B=(9,7,4,3)\).

\begin{proposition}[One silent overwrite]\label{prop:fault}
Take fast deadline three and identical or nested nonconstant
views of each key, with arbitrary transitions and independent
keys. Require the policy to tolerate one unreported overwrite
at a reader. It changes one answer before the observations of a
round and persists until replaced. That round starts the new
window for the affected answer. The policy receives only point
replies and each replacement costs a slot for one key, even
when the value is unchanged. Capacity is 23 with forwarding
and 22 if each replacement requires a read of its key in the
same round.
\end{proposition}

\begin{proof}
Consider an execution with a constant source and no fault. Every
slow reader needs a write for each key in every window of its
deadline length. Otherwise a silent overwrite at the start of
the window could leave the answer wrong throughout, with no
change to the observer's decisions. Fast coverage follows by
substituting a different value at an unread key. If all writes
require same-round reads, these actions give a calendar, so
Appendix~\ref{sec:cache-gap} limits capacity to 22. Both attaining
schedules in the appendix tolerate disturbances by
Theorem~\ref{thm:ro-calendar}.

It remains to rule out 24 keys with forwarding, since the
six-round reader already excludes any larger catalog. At 24
the readers with deadlines six and eight have exactly enough
capacity for one write per key per window. Subtracting the
counts for a key in consecutive windows shows that its writes
repeat with periods six and eight starting in round one.

Even with forwarding, each such write at \(t\) requires a read
of its key in that round. Otherwise give the key a different
projected value from \(t\) through \(t+d_r-1\). All replies and
actions through \(t\) stay the same. On this new execution each
of the other 23 constant keys still needs a slot in that window,
as we can see by replaying it with a separate single fault for
each key. Neither execution has room for a second write to the
chosen key. The answer at the end of \(t\) is the same on both
executions and cannot meet both final requirements.

The forced six- and eight-round read positions have two possible
relative phases up to translation, since \(\gcd(6,8)=2\).
In a period of 24 the circular gaps are, up to rotation,
\[
        (6,2,4,4,2,6)\quad\text{or}\quad(1,5,3,3,5,1,6).
\]
Fast coverage requires at least \(\lceil g/3\rceil\) reads per
gap of length \(g\), counting its right endpoint only. Both sums
are ten. For each key start just after its first six-round slot
(at most round six) and count two periods. All these intervals fit
in rounds 2 through 54. They need at least \(24\cdot20=480\)
reads where \(53\cdot9=477\) are available.
\end{proof}

The unreported overwrite is a genuine hypothesis of the argument.
Without it, a policy on a constant source may suppress every equal
write after initialization.

\subsection{When the next read depends on the last answer}\label{sec:adaptive}

Consider two reports A and B that both list a book as sold out.
We find it back in stock and update A. Until we update B, the two
reports disagree. If the only possible answers are in stock and
sold out, one of the reports must already be correct when we next
look up the book. With three possible answers, both reports could
be wrong. We will use this difference to show that adapting the
sequence of reads to the replies can increase the number of keys
we can serve.

\begin{theorem}[Adaptive inspection]\label{thm:adaptive}
Suppose search and reports A and B require identical views of
independently changing keys. Initial copies are arbitrary, there
are no faults and publication is immediate. Count the distinct
answers of the common view at each key and require agreement for
every answer. Search, A and B have rolling deadlines
\(4,5,7\). Allow twelve point reads per round (all publishable
to search) together with ten writes to A and seven writes to B.
For a binary field the exact capacity is 41 keys with predetermined
reads and 42 with adaptive reads. With three or more possible
values per key both capacities are 41. Predetermining the reads
fixes only the choice of keys. Writes may still depend on replies.
\end{theorem}

It is the number of answers the reports must display that matters.
For instance, a column with values \(0\), \(1\) and \code{NULL}
still gives a binary view if both \(0\) and \code{NULL} mean
unavailable. If the reports must distinguish all three outcomes
at every key, the gain disappears for these budgets.

For the upper bounds we can fix the initial copies and choose one
representative source row per answer at each key. This leaves no
other column from which to learn about future changes. If a policy
displays a value outside the answer set, we can count it as a
fixed answer in the set. This preserves every required agreement
and can only reduce the number of changes we count.

\paragraph{How to make room for an earlier read.}
Let zero mean sold out. Both reports show the zero we read for
book 12 in round one. We read one in round five, send that
sample to A in round six and defer the decision for B until
round eight. If the answer in round eight is still one, A
already agrees and we update B.

Suppose instead that the book has sold out again. The second
change restores the bit that B still shows. A can wait until
round ten, since the earliest the book could have sold out again
was round six and A has a five-round deadline. Neither report
needs a write in round eight.

Ordinarily we would read book 12 again in round twelve. We
could save the zero from round eight and send it to A in round
ten. Moving the next read forward by two rounds gives us a
fresher sample to send to A and still meets the deadline.

All the read slots are taken. In the same group of books, suppose
we read book 19 in round seven and planned to read it again in
round ten. We give its slot to book 12 and move the read of
book 19 to round eleven, within the four rounds allowed for
search. Its write to B stays in round ten and uses the sample
from round seven. The construction must ensure that such
exchanges fit together for all keys, whatever answers we receive.

\begin{proof}
\emph{Predetermined reads.}
For fixed reads apply Lemma~\ref{lem:ro-anchor} to A and B
in separate executions. The writes may differ but the two
lists of inspection gaps agree. At thresholds one through
four, summing the bounds in Section~\ref{sec:calendar} gives
\(N\le12+12+10+7=41\). To attain this bound, add the round
number to the following offsets modulo 41,
publishing to A at all except 6 and 19 and using the bold offsets for B.
\[
 \mathbf0,4,\mathbf6,9,\mathbf{13},17,\mathbf{19},22,
 \mathbf{26},29,\mathbf{33},\mathbf{37}.
\]
The maximum gaps for search, A and B are \(4,5,7\), respectively.

\paragraph{Adaptive reads with two values.}
Search and A alone give an upper bound of 42 keys by
Theorem~\ref{thm:ro-frontier}. Appendix~\ref{sec:binary} gives
the schedule attaining 42 for all three readers. It chooses
each round's keys from the replies of earlier rounds alone.
We split the keys into two groups of 21.
Each group gets six reads, five writes to A and three to B per
round. The groups share the seventh write to B. The proof shows
which read to postpone and how long a write can wait when both
groups need the shared slot.

\paragraph{Adaptive reads with at least three values per key.}
For read and write budgets \(q,a,b\) we show
\(2N\le3q+4a+b\), giving \(2N\le83\) and hence \(N\le41\) here.
Changing a price to disagree with A can interrupt a stable
interval that would have forced B to act. Instead hold each
reply fixed until A agrees. We will count how often the same
replies also force B to change.

At each key count repeated reads in a round once.
A block starts at a read. It closes at the first boundary
at or after that read where A shows the chosen price, even
by a guess. Its endpoint is its last read round, possibly
before closure. Start with endpoint zero. From the
preceding endpoint \(e_0\), search requires a read by \(e_0+4\).
The block must close by \(e_0+5\). Otherwise we could fill the five
rounds after \(e_0\) with its price, preserving every reply but
requiring A to agree.

For a block with endpoint \(e\), charge a change to B
exactly when \(e-e_0\ge4\) and the next read occurs in
round \(e+4\).
In the seven rounds ending at \(e+3\), every read of this key
returned the block's price. Filling the unread rounds with that
price forces B to show it at \(e+3\). This counts even a change
made earlier on a guess.

Choose each new price to differ from the preceding block's price
and from the last price charged to B. Use the initial answers
of A and B to start. This choice can be made just after each
closure. If the wait for the next read causes a new charge to B,
it will be for the price we have just excluded. Thus successive
closures force changes at A and successive charges force changes
at B. By simulating the deterministic policy we can fix the
whole input in advance, including replies to reads chosen within
a round.

It remains to count how many rounds we can cover with these
changes. Number the blocks of one key from one. In block \(i\)
let \(k_i\) count distinct read rounds and \(L_i\) the distance
between consecutive endpoints. Set \(s_i=1\) if \(L_i<4\) and
zero otherwise, with \(s_0=1\). Let \(b_i\) indicate that the
first read of this block charged its predecessor to B. Then
\[
       2L_i+s_i\le 3k_i+4+s_{i-1}+b_i .
\]
With at least two read rounds, \(L_i\le5\) gives the inequality.
With just one read round we have \(L_i\le4\). Only \(L_i=4\)
needs an argument. Either the preceding block was short (or this is the
first block), giving \(s_{i-1}=1\), or the wait just forced
a change at B.

Sum over the blocks closed by round \(T\) and over keys.
The short-block terms cancel apart from at most one unit per
key. There are at most \(qT\) reads, \(aT\) closures and \(bT\)
charges to B. For each key let \(e_*\) be the endpoint of
the last block closed by \(T\), or zero if none has closed.
The first closure \(c\) after \(T\) satisfies
\(T+1\le c\le e_*+5\). Hence
\[
  2N(T-4) \le 2\sum L_i \le (3q+4a+b)T+N .
\]
Dividing by \(T\) and letting \(T\) grow gives the bound.

The predetermined schedule already attains 41, which proves
the claim for the larger value set.
\end{proof}

\subsection{When the reply determines coverage}

So far a point read has returned an entire row. If a probe reveals
only part of it, choosing the next probe from the last reply can
help even on a frozen row with no limit on writes. Suppose the
row contains two bits and we have one probe per round. One
reader wants the first bit by round one and another the second
by round two. One probe returns the first bit. Two other probes
test equality with \(01\) and \(11\), respectively. Read the
first bit, then test the string that begins with it. A positive
answer tells us the second bit is one. No fixed pair of probes
works, since the first deadline forces the first probe and
neither remaining test distinguishes both pairs of possibilities.

Now let the row change freely. A single call may cover different
fields on different inputs, much as a range query with a limit
can end at different keys. The following example shows how far
apart the resulting deadlines can be.

\begin{proposition}[Conditional reads]\label{prop:conditional}
A row consists of a selector \(c\in\{1,\ldots,k\}\) and \(k\ge2\)
independent bits, with arbitrary changes between rounds. A wide
probe returns \(c\) and every bit except bit \(c\). A narrow probe
returns any one named bit. Allow one probe per round, no other
information and immediate free publication to one reader per field.
With selector deadline two, the best common bit deadline is three
for adaptive probes and \(2k\) for predetermined probes.
\end{proposition}
\begin{proof}
Every window must cover its field. Otherwise substitute two different
constant values of the uninspected bit during that window, keeping the
earlier prefix and all other fields fixed. A window missing the selector
uses only narrow probes, so the same argument applies. Publishing
each field when returned is sufficient.

Alternate each wide probe with a narrow read of the bit it
omitted. Every three rounds contain a complete pair. To see why
two rounds cannot suffice, consider the probe after a narrow
read of \(j\). Another narrow read misses the selector twice,
while a wide read can omit some \(i\ne j\), missing \(i\)
twice. Using only wide probes fails on a constant selector.

For a fixed sequence consider separately each constant selector
\(i\). A wide probe always omits bit \(i\) on that input, so
every \(d\)-round window on the common schedule needs a narrow
read of each \(i\). In \(2d\) slots we must fit at least \(2k\)
narrow calls and \(d\) wide ones. Thus \(d\ge2k\), attained
by alternating wide probes with a rotation through the narrow
probes.
\end{proof}

This comparison counts calls. A wide reply carries the selector
and \(k-1\) bits. The dependence on the reply also explains why
we cannot simply apply a rotation for full point reads to SQL
pages. Which rows a call returns and how long we can keep them
will both matter in the next section.

\section{Continuous scans with bounded storage}\label{sec:sample}

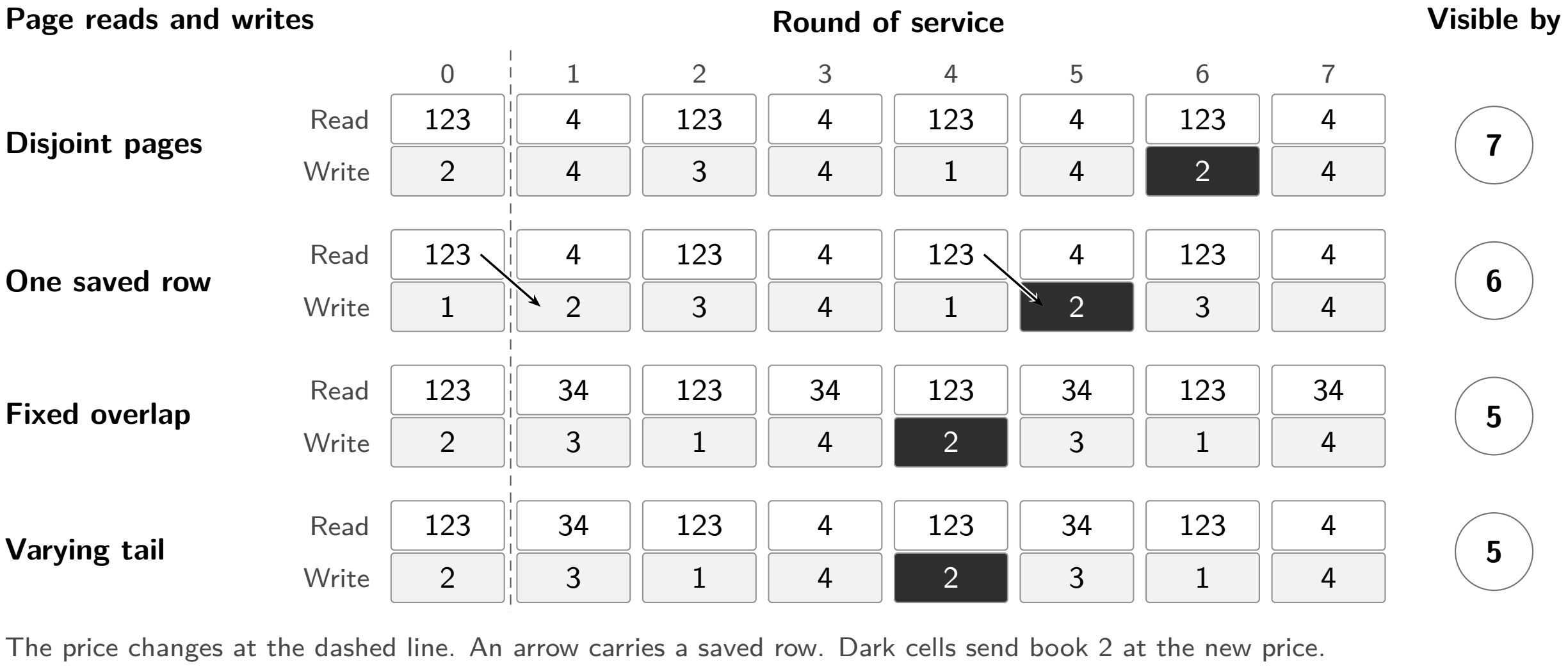
\begin{figure*}[!t]
\begingroup\centering\begin{equation*}
\begin{tikzpicture}[x=1cm,y=1cm,font=\sffamily\small,
 hdr/.style={font=\sffamily\small\bfseries},
 captionB/.style={font=\sffamily\footnotesize,text=black!72},
 entryB/.style={minimum width=11.7mm,minimum height=5.1mm,inner sep=.5pt,
 rounded corners=1pt,draw=black!42,fill=black!5,font=\sffamily\small},
 hit/.style={entryB,fill=black!82,text=white}]
\node[hdr,anchor=west] at (0,5.73) {Page reads and writes};
\node[hdr] at (9.25,5.73) {Round of service};
\node[hdr] at (15.51,5.73) {Visible by};
\foreach \t in {0,...,7}
  \node[captionB] at (4.7+1.30*\t,5.19) {\t};
\foreach \y/\name/\limit in {4.45/Disjoint pages/7,3.05/One saved row/6,1.65/Fixed overlap/5,.25/Varying tail/5}{
 \node[hdr,anchor=west] at (0,\y) {\name};
 \node[captionB,anchor=east] at (4.02,\y+.27) {Read};
 \node[captionB,anchor=east] at (4.02,\y-.27) {Write};
 \node[hdr,draw=black!55,circle,minimum size=8mm] at (15.51,\y) {\limit};
}
\foreach \t/\page/\head/\cost/\disjoint/\carry/\over in
 {0/123/123/123/2/1/2,1/4/34/34/4/2/3,2/123/123/123/3/3/1,
  3/4/34/4/4/4/4,4/123/123/123/1/1/2,5/4/34/34/4/2/3,
  6/123/123/123/2/3/1,7/4/34/4/4/4/4}{
 \pgfmathsetmacro{\x}{4.7+1.30*\t}
 \foreach \y/\p/\iss/\slot in {4.45/\page/\disjoint/6,3.05/\page/\carry/5,1.65/\head/\over/4,.25/\cost/\over/4}{
  \node[entryB,fill=white] at (\x,\y+.27) {\p};
  \ifnum\t=\slot \node[hit] at (\x,\y-.27) {\iss};
  \else \node[entryB] at (\x,\y-.27) {\iss};\fi
 }
}
\draw[black!65,densely dashed] (5.35,5.43)--(5.35,-.37);
\foreach \x in {4.7,9.9}
 \draw[-{Stealth[length=3.8pt]},line width=.65pt,preaction={draw=white,line width=1.6pt,-{Stealth[length=4.5pt]}}] (\x+.34,3.32)--(\x+.96,2.78);
\node[captionB,anchor=west] at (0,-.76) {The price changes at the dashed line. An arrow carries a saved row. Dark cells send book 2 at the new price.};
\end{tikzpicture}
\end{equation*}\par\endgroup
\caption{Four ways to update reporting after the price of book 2
changes. The entry \(123\) means one call returning books 1, 2
and 3. We align each cycle at the read that supplies the last
old price of book 2, showing the longest wait for that book.
The highlighted writes take one more round to become visible.
The last two schedules meet the same deadline, returning ten and
nine rows per four calls respectively.}
\label{fig:books}
\end{figure*}

Suppose four books are always in the catalog. Search needs to
show whether each book is in stock within two stable rounds and
can accept every observation immediately. Reporting tracks prices.
We can send it one price per round and it takes up to one further
round to make that price visible. Each round we can ask for books
\(1,2,3\) together or for book 4 alone. Search forces us to
alternate the two pages, since missing either page for two rounds
would let a book's availability change unseen.

Follow book 2 in Figure~\ref{fig:books}. Its price changes just
after round zero. If we can send only prices from the current
page, books 1 through 3 share a reporting slot available every
other round. In the first schedule book 2 has just had its turn.
We read the new price in round 2, but the next turns belong to
books 3 and 1. We send the new price in round 6 and reporting
shows it by round 7.

Saving one row lets us use a visit to book 4 to send a price
from the preceding page. In the second schedule we now send
books \(1,2,3,4\) in rotation. The write for book 2 in round 1
still carries the old price read in round zero. The next such
write, in round 5, uses the price saved in round 4. Allowing for
publication, the visible deadline drops to six rounds.

We can do better if the second call may also return book 3.
Then we can send books 2 and 1 on alternate visits to the first
page and books 3 and 4 on alternate visits to the second. The
new price of book 2 goes out in round 4 and is visible by round 5.
The last schedule needs the larger second page only when book 3
is due for a write, saving one returned row every four calls.

To tell whether an adaptive observer could do better, we first
ask when it suffices to consider fixed schedules of reads, writes
and saved rows. Even if every such schedule needs a certain number
of rows in memory, an observer might encode partial information
about several rows in one word and use the next reply to recover
the one it needs. We will also determine how much storage remains
necessary with arbitrary encoding.

\subsection{When a moving table behaves like a fixed one}

\given{All readers subscribe to every position. Use ordered
publication with positive residual deadlines, arbitrary initial
copies, no pending effects, no external writes and no delivery
feedback. Only live values are due. Each reader maps a live row to
a live answer using that row alone. At every key the map must
distinguish at least two live rows. Live rows can vary freely
by key and round.}

Allow one call per round. The interface offers either a
fixed collection of subsets of \(n\) always-live keys or
linear pages as in Section~\ref{sec:pages}. The fast reader can accept every
returned row. Each slow reader \(i\) has \(b_i\) write slots
per round. In one slot the observer supplies the entire new
answer for one key, subject to the sample rule below. The
replacement is unconditional.
Charge the slot when the write is sent, even if the value is
unchanged. Use residual deadlines \(D\) for the fast reader
and \(d_i\) for each slow reader, after subtracting publication
lag as in Lemma~\ref{lem:residual}. With several slow readers
assume each key admits two values of each slow projection in
every combination. The fast reader may see the whole row or
just one field.

For now we count a saved \emph{sample} separately for each key
and slow reader. To issue a write to that reader, the observer
must use a sample for that key and reader, either from the
current reply or kept continuously since the read. Writes to
the fast reader use the current reply. The buffer starts empty
and at most \(Q\) slow samples can cross any round boundary.
The observer can inspect values and remember decisions for free,
but cannot manufacture a sample, change its identity or retrieve
an old answer from a reader.

Extend a calendar to specify the query, the samples to keep and
the writes in each round. On revisiting a key, use the newest
sample. For every key, each fast window must contain a read
and each slow window must contain both a read and a write using
it, possibly in the same round. These are residual windows.
To test a calendar on a fixed ordered domain, let a page cover
the next \(s\) \emph{positions} after its cursor, stopping at
the end.

\begin{theorem}[Schedules of retained samples]\label{thm:sample}
On a fixed menu feasibility is equivalent to existence of such
a calendar. For moving linear pages a calendar on \(n\) positions
suffices and one on the first \(M\) positions is necessary, where
\(M\) is the virtual catalog size. In particular the test is exact
when \(M=n\).
\end{theorem}
\begin{proof}
An actual page returns up to \(s\) live rows in order, including
every live key among the first \(s\) positions after the cursor.
To run a calendar on \(n\) positions, ignore any rows beyond
that block of \(s\). If a scheduled position is absent, discard its old
sample and skip writes depending on the missing sample. In a
window where agreement is due the scheduled read finds the live
value and the write uses that sample or a newer one. No later
write through the test can revert to an older sample. Ordered
publication gives sufficiency. On a fixed menu we can use the
calendar directly.

For necessity, answer queries as if exactly the first \(M\)
positions were live. A cursor at or beyond \(M\) gives an empty
suffix. By Theorem~\ref{thm:page}, for each key separately we
can realize any finite prefix with that key continuously live.
Repeating the final image lets us test the virtual answer as
in Lemma~\ref{lem:residual}. This is the last value sent, or
the initial answer if no write has been sent. On a fixed menu
we already have an actual history. In either case a missed key
in a fast window would permit two distinct constant fast answers
with the same replies.

For the slow readers run one opposing execution as in
Lemma~\ref{lem:ro-anchor}. At each key choose for each slow
projection a value different from the preceding virtual answer.
Use a fixed choice for each possible answer and a fixed row for
each resulting tuple. With just one slow reader this needs no
independence across projections.

For reader \(i\) and a key, let \(v\) be the last round through
\(t\) when the virtual answer changed and \(w\) the latest read
through \(v\), using zero for missing times. If \(t-w\ge d_i\),
keep the key live throughout \((w,t]\) with coordinate \(i\)
fixed at the alternative to its answer at \(t\). This preserves
the replies. There was no read of the key in \((w,v]\) and all
later reads already gave that coordinate. The virtual answer
would therefore be wrong at its deadline.

We can now schedule a write at each recorded change and assign
it to the read at \(w\). The actual write used a sample from
\(w\) or earlier. If \(w<v\), that sample occupied a buffer
slot from the end of \(w\) through the boundary before \(v\).
Using the sample from \(w\) can only shorten that interval.
If several changes for one subscription use the same read in the
calendar, keep only the earliest write. Every window containing
the read and a later write also contains that first write. This
gives a calendar within both the peak buffer limit and the
write budgets.
\end{proof}

To test for a calendar, add the set of occupied buffer slots to
the age graph of Section~\ref{sec:calendar}. Ages start at zero,
giving us time for a first read but supplying no sample. Each
round increments the ages, resets the read ages of inspected keys
and copies the read age into the corresponding slow answer age
on each write. We can send or keep only samples just read or
already held. Replacing a saved sample on each revisit keeps
its age equal to the tracked read age. Discard a step if a read
age reaches \(D\) or a slow answer age reaches \(d_i\). With a
finite menu this graph is finite. An infinite schedule exists
exactly when a reachable cycle closes on both the ages and the
occupied slots.

For instance, take \(n=5,K=4,s=3,a=1\) and \(D=2\). Here
\(M=5\), so we can reason about all five books even though
only four can be live at once. Covering both ends of the virtual
catalog forces alternating head and tail calls. With one reporting
slot per round a residual deadline of five would consume all
five slots in every five rounds, one per book. A write using an
earlier sample cannot serve the window starting in its own round,
so each write must use the current page. Sliding the window
forces the writes to repeat every five rounds. Since five is
odd, book 1 would have to appear on both head and tail pages.

Six rounds suffice. Alternate pages \(123\) and \(345\), sending
books \(1,4,2,5,3\) followed by an idle slot every six rounds.
When \(M<n\), the earlier eleven-position example in
Section~\ref{sec:pages} shows why using \(M\) alone can lose
information.

\subsection{Counting bits instead of saved rows}

Suppose we know two bits that will remain fixed and a future
read will return one of them. Saving their parity suffices to
recover the other bit, whichever it is. Charging a bit for each
possible omission would overcount. To rule out this saving we
will force several values to wait at the same boundary, each
needed before we can read it again. If we hide those values
and reveal the rest of the input, the observer's state at the
boundary will let us recover every hidden value.

We now count every bit carried from one round to the next,
including volatile memory. Even a schedule that sends every
price immediately may need a counter. For tables with different
scan periods the counter can require as many states as their
least common multiple (Appendix~\ref{sec:control}). We therefore
hold the schedule parameters fixed as the row alphabet grows.

\begin{theorem}[Cost of encoding]\label{thm:bits}
Keep a fixed finite menu or moving pages with \(M=n\). Use a single slow
reader requiring the whole live row. Each row has \(q\) possible
values, freely selectable at every position and round. Fix the
domain, menu, deadlines and write limits. Let \(Q_*\) be the least
feasible peak in Theorem~\ref{thm:sample}, assumed finite. The
observer may use any deterministic encoding and may guess values
in place of the sample rule. It must still supply the entire new
answer on each write. The minimum worst-case number of bits
carried across a boundary is
\[
                    Q_*\log_2 q+O(1)
\]
as \(q\) grows. This counts control, timing and data together.
\end{theorem}

\begin{proof}
For the upper bound follow a finite prefix into a reachable cycle.
The phase, sample identities and occupancy bits take bounded
space independent of \(q\). We store at most \(Q_*\) payloads
of \(\lceil\log_2 q\rceil\) bits each.

For the converse suppose \(Q_*>0\). The age graph with \(Q_*-1\)
slots has no reachable cycle. Let \(d\) be the slow reader's
residual deadline. Each key has a read age below \(D\), a slow
answer age below \(d\) and one bit recording whether we kept its
sample. A legal prefix of \(H=(2Dd)^n\) rounds would visit
\(H+1\) vertices and hence repeat one. Thus every such calendar
fails a test by round \(H\), independently of \(q\).

Give each key a tape of \(H+1\) independent uniform symbols.
The first symbol is the initial row. Keep it fixed until a round
ends with that symbol as the slow reader's virtual answer for the
key. Call that round a \emph{hit} and advance the tape one cell
for the next round. Simulate the deterministic observer this way,
using the full virtual catalog for moving pages. Fix the initial
copies to arbitrary live values independently of the tapes.
We can even give the observer the round number for free in this
lower bound. Randomness here serves only to count inputs.

Except on a fraction \(O(1/q)\) of inputs, no first symbol
matches the initial answer, adjacent symbols differ and no hit
precedes the first read of its cell. To see the last assertion,
fix all other cells. From the time the cell becomes active,
simulate the branch on which every guess fails until the first
read or the end of the simulation. Count leaving the old answer
in place as a guess too. Until the first hit or read, the
observer gets the same replies for every remaining choice of
that symbol. Each round can therefore eliminate at most one
choice. There are \(P=n(H+1)\) cells. The first two exclusions
together rule out at most a fraction \(P/q\) of the inputs.
The last rules out at most a fraction \(PH/q\).

On every remaining input a hit requires a write, since the
preceding boundary had a different answer. Pair each hit with
the latest read of its key through that round. Let \(v\) be
the last hit for a key through \(t\) and \(w\) its paired read
(both zero if there was no hit). If \(t-w\ge d\), hold the key at the symbol
active just after \(v\) throughout \((w,t]\). There was no read
of that key in \((w,v]\) and all subsequent replies already
carried this symbol. It differs from the answer at \(t\) because
there has been no further hit, or, when \(v=t\), because adjacent
symbols differ. This would violate the deadline with the same
replies. Fast coverage follows by varying a missed key. Thus
the reads and hits meet all calendar tests through \(H\).

For each hit retain its sample from the paired read through the
boundary just before the hit. The intervals for one key cannot
overlap, since each new cell needs its own read. By the choice
of \(H\), some
boundary must have at least \(Q_*\) distinct keys waiting.
Select \(Q_*\) of them and withhold their active tape cells.
Record the boundary, the chosen keys and all hit times by
key. This takes at most \(C=(H+1)2^{n(H+1)}\) possible
descriptions, independently of \(q\).

A decoder given this description, the observer's state at the
boundary and the remaining cells can simulate forward. Each
hidden cell has already been read for its hit. No intervening
hit could have advanced that tape, since the new cell would
need a fresh read. By choice of the paired read, the key is
never read again between the boundary and its hit, including
the hit round. The decoder can therefore supply every reply.
At the recorded hit the write reveals the hidden symbol. The
recorded times determine all future tape indices without access
to the earlier contents of the reader.

Counting tapes by their descriptions, the \(S\) possible retained
states and the cells left in the clear gives
\[
       \left(1-\frac{P(H+1)}q\right)q^P\le C S q^{P-Q_*}.
\]
For \(q\ge2P(H+1)\) we obtain \(S\ge q^{Q_*}/(2C)\).
Even allowing variable lengths, strings of at most \(B\) bits
give fewer than \(2^{B+1}\) states. Hence
\(B\ge Q_*\log_2 q-O(1)\).
\end{proof}

The same argument works for independent fields with a full Cartesian
product of \(q\)-symbol alphabets, one per slow reader. Count
retained fields separately. A read returns the entire key, so a
withheld field cannot be requested indirectly by reading another
field before its hit. Correlation can change the cost. Even the
bounded additive term here depends on keeping the other parameters
fixed and can include the description of a long period.

\subsection{Two pages and one reporting reader}\label{sec:twobudget}

We can now determine the best schedules for the four books in
Figure~\ref{fig:books} and for larger pairs of pages. Let the
first page have \(n\) exclusive keys and the second \(m\), with
\(c\) keys common to both. All are live, with \(n\ge m\ge1\)
and \(N=n+m+c\). Search has residual deadline two, forcing the
pages to alternate. Reporting has \(b\) write slots per round
and we may save at most \(Q\) rows. A saved row can be useful
on the next visit to the other page. By the time we return to
its own page we have a fresh sample.

\begin{theorem}[Alternating pages]\label{thm:pageslots}
A residual reporting deadline below two is impossible. For
\(h\ge1\) the exact tests for the two parities are as follows.
\begin{itemize}
\item For \(d=2h\), put \(S=2hb-N\), \(x=(n-hb)_+\).
Require \(S\ge0\) and \(x\le(h-1)\min(Q,S)\).
\item For \(d=2h+1\), put \(z=\min(b,db-N)\).
Require \(n+m\le2hz\) and \(n\le h(z+Q)\).
\end{itemize}
\end{theorem}

A window of even length visits both pages equally often. If
it starts on the second page, however, the first visit cannot
use a sample carried in from the preceding round. A window of
odd length gives one extra visit to the page where it starts.
Both the number of visits and the number of usable saved
samples enter the tests.

With four books and \(b=1\), a residual deadline of four leaves
no spare slot. Every write must use the current page, leaving
only two visits to the first page for its three exclusive books,
regardless of storage. Including book 3 on the second page
reduces the exclusive counts to two and one. Four rounds then
suffice, giving the five-round visible deadline in the figure.

More generally, take \(b=1\) and disjoint pages of sizes \(N-1\)
and one for \(N\ge3\). The tests give \(2(N-1)\) rounds without
storage and \(N+1\) with one or more saved rows. A single
buffer slot can therefore save \(N-3\) rounds. Appendix~\ref{sec:twoproof}
proves the tests and minimizes the number of rows returned when
we can vary the second cursor as in Figure~\ref{fig:books}.

\paragraph{Which resource is shared.}
When each reader has separate write and buffer slots, we can
serve identical or overlapping views by starting every schedule
on the same page. For a linear scan with \(s<N\le2s\) on the
full catalog, the longest tail contains every shorter tail
reaching the last position, so Proposition~\ref{prop:embedding}
applies when we charge calls alone.

Now share a buffer among three slow readers of independent
fields. Give the first page 13 exclusive keys and the second
one exclusive key. Set \(p_i=2,3,6\), \(d_i=2p_i+1\) and
\(b_i=12/p_i\). Consider a window starting on the second page,
followed by \(p_i\) pairs of visits to the first and second
pages. Reader \(i\) can write only twelve of the 13 first-page
keys directly in this window. It must therefore carry at least
one sample into a second-page visit in every \(p_i\) pairs.
Across boundaries from the first page to the second the minimum
average occupancies sum to \(1/2+1/3+1/6=1\), or \(1/2\)
across all round boundaries.

One buffer slot cannot meet these pinwheel constraints. Whenever
the third reader uses it after startup, the preceding and
following pairs must both serve the first reader. Those three
pairs omit the second reader. With two slots we can rotate
keys 1 through 12 directly for each reader, carry key 13 every
\(p_i\) pairs and send the second-page key directly. Offset the
period-six reservation from the simultaneous period-two and
period-three reservations. If all three readers want the same
price and we charge once for a shared sample, one saved price
of book 13 suffices. Counting a whole row as one slot gives the
same saving for distinct fields.

\section{A settled burst and its delivery queue}
\label{sec:readonly-sparse}

So far the shop could change every price in every round. Suppose
instead that reporting was up to date when the shop adjusted a
few prices just before a scan. No further changes occur. If we
remember the prices that reporting holds, we can spare almost all
the writes. Finding the books that need those writes may still
require reading the entire catalog.

\begin{figure*}[!t]
\centering
{\setlength{\abovedisplayskip}{0pt}\setlength{\belowdisplayskip}{0pt}
\begin{equation*}
\begin{tikzpicture}[font=\sffamily\footnotesize,x=1cm,y=1cm,>=Stealth,
 normal/.style={draw=black!45,fill=white,minimum size=.58cm,inner sep=0pt},
 changed/.style={normal,draw=black!85,fill=black!80,text=white},
 key/.style={anchor=west,inner sep=0pt,font=\sffamily\bfseries\footnotesize}]
\foreach \x/\n in {4.37/1,8.75/2,13.13/3}
  \node[font=\sffamily\bfseries\footnotesize] at (\x,4.43) {Round \n};
\draw[black!50] (0,4.08) -- (15.25,4.08) (0,2.06) -- (15.25,2.06);
\foreach \x in {2.17,6.56,10.94} \draw[black!20] (\x,.14) -- (\x,4.74);
\node[key] at (.03,3.50) {Full scan};
\node[key] at (.03,1.49) {Stop early};
\foreach \y in {3.50,1.49}{
 \foreach \x/\k in {3.28/A,4.00/B,4.72/C,5.44/D,7.66/E}
   \node[normal] at (\x,\y) {\k};
 \foreach \x/\k in {8.38/F,9.10/G} \node[changed] at (\x,\y) {\k};
 \node at (4.37,\y-.91) {No writes};
 \node at (8.75,\y-.91) {Publish F and G};
 \node at (13.13,\y-.91) {Publish H};
}
\node[changed] (late) at (9.82,3.50) {H};
\node[normal,dashed] (wait) at (13.13,3.50) {H};
\draw[->,semithick] (late) -- node[above]{queue} (wait);
\node[normal,dashed] at (9.82,1.49) {};
\node[changed] (next) at (13.13,1.49) {H};
\draw[->,semithick] (10.13,1.49) -- node[above]{read later} (next);
\end{tikzpicture}
\end{equation*}}
\caption{Dark cells mark changed keys under a budget of four
reads and two writes per round. The upper scan holds H in a
queue until a write slot opens. The lower scan leaves one read
slot idle and carries no changed row across rounds. Both finish
in round three.}
\label{fig:burst}
\end{figure*}
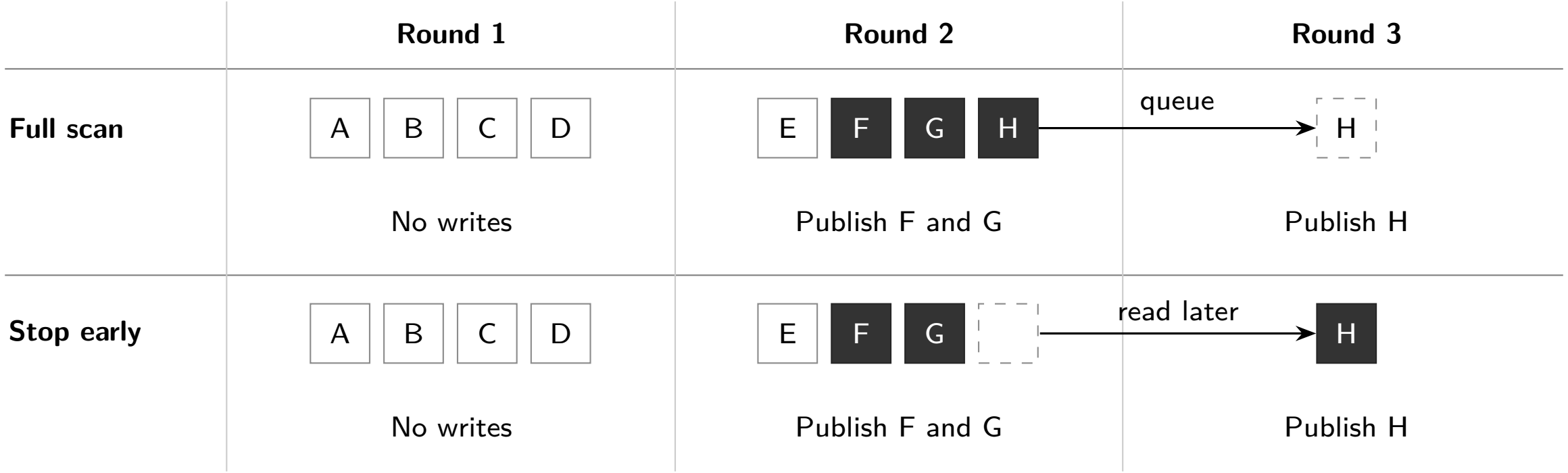

In Figure~\ref{fig:burst} only F, G and H changed. A scan at
four reads per round finds all three in round two, but we can
send only two of them. We could save H for the next round.
Alternatively, if we can stop reading as soon as we fill both
write slots, we can leave H unread until round three. Either
way we finish in the same round. This second option assumes we
can decide whether to read H after seeing G. A database query
that already returned both rows offers no such choice. We will
show that stopping early preserves the optimal worst-case
completion time.

Consider \(N\) known keys and a managed sink with an exact,
correct baseline. We can compare each reply with the baseline
at no extra cost. For instance, suppose two source values are
now zero and one of them was previously one. The baseline tells
us which key needs a write. There is no pending work or
interference. Just before round one, the required answers
change at up to \(K\) distinct
keys and then remain fixed, with \(1\le K\le N\). Each key can
change independently, including to authorized absence. The
observer knows \(K\) but receives no notice of the affected
keys, no summaries and no guaranteed hints.

Each round permits \(q>0\) current point reads and \(b>0\)
writes. A write replaces the answer at one chosen key independently
of the others, costs a slot when sent and is immediately visible.
The observer must read that key after the burst before sending
its update, possibly in the same round. We count rounds through
the first boundary at which the reader agrees on all keys. An
unchanged copy already agrees at time zero, even if we need a
scan to establish that fact.

\Needspace{11\baselineskip}
\begin{theorem}[Worst completion time]\label{thm:ro-sparse}
Put \(a=\lfloor(K-1)/b\rfloor\) and \(x_+=\max(x,0)\). The optimum
over deterministic adaptive policies is
\begin{equation}\label{eq:ro-sparse}
\begin{aligned}
 T&=\max_{1\le j\le K}
 \left(\left\lfloor\frac{N-j}{q}\right\rfloor
     +\left\lceil\frac{j}{b}\right\rceil\right)\\
  &=\left\lceil\frac{N+a(q-b)_+}{q}\right\rceil .
\end{aligned}
\end{equation}
A full scan with a work-conserving queue attains \(T\). If the
observer can stop a batch after any probe, it can attain the
same time with no discovered changes waiting at round boundaries.
\end{theorem}

\begin{proof}
The two terms inside the maximum count how long \(j\) changes
can remain hidden and how long it then takes to write them.
Fix \(1\le j\le K\) and put \(u=\lfloor(N-j)/q\rfloor\).
On an unchanged execution the observer has inspected at most
\(uq\le N-j\) keys after \(u\) rounds. If it stops early, pad
the execution with idle rounds. Change any \(j\) unseen keys
before round one. By induction the same replies produce the
same adaptive queries through \(u\). None of those changed keys
can yet have been written, leaving at least \(\lceil j/b\rceil\)
further rounds.

The largest burst need not give the largest term. For \(N=6\),
\(K=4,q=3,b=2\), we can hide three changes for one round and
then need two rounds to write them. Four changes cannot all stay
hidden for even one round of a full scan, so \(j=4\) gives a
bound of only two rounds.

Group the terms by \(w=\lfloor(j-1)/b\rfloor\). Within each
group the write time is fixed and the hiding time is greatest
at \(j=wb+1\). The sum there is
\[
 1+w+\left\lfloor\frac{N-1-wb}{q}\right\rfloor
 =\left\lceil\frac{N+w(q-b)}q\right\rceil .
\]
We may therefore take \(w=a\) for \(q>b\) and \(w=0\)
otherwise, giving the closed form.

To attain the bound, first consider a scan in fixed order at
full rate. After each batch send as many waiting changes as
possible. Let \(F_t\) count discoveries through round \(t\) and
\(Q_t\) the changes still queued after that round's writes, with
\(F_0=Q_0=0\). Then
\begin{equation}\label{eq:ro-queue}
\begin{aligned}
 Q_t&=(Q_{t-1}+F_t-F_{t-1}-b)_+\\
    &=\max_{0\le u\le t}\{F_t-F_u-(t-u)b\}.
\end{aligned}
\end{equation}
The second line counts the largest excess of discoveries over
available writes in any suffix of the first \(t\) rounds. It
follows by induction, extending each previous suffix by one
round and including the empty suffix. By \(T\) the scan has
reached the last key. If \(Q_T>0\), some suffix contains
\(j=F_T-F_u>(T-u)b\) discoveries. Since the scan was still
in progress after round \(u\), it had \(N-uq\ge j\) keys
left then. Thus
\(T\ge\lfloor(N-j)/q\rfloor+\lceil j/b\rceil
 \ge u+\lceil j/b\rceil>T\), a contradiction.

For the second policy send each changed row immediately and
end the round after \(q\) reads or \(b\) changes, whichever
comes first. If a change remains unseen after \(T\) rounds,
at most \(K-1\) changes have been found. Each round that fell
short of \(q\) reads found \(b\) changes, so at most \(a\) rounds
could have ended early. Each forfeited at most \((q-b)_+\)
reads. We have therefore inspected at least
\(Tq-a(q-b)_+\ge N\) distinct keys, a contradiction. The policy
still needs its cursor, comparison evidence and space for the
current round's work.
\end{proof}

\begin{corollary}[Peak after service]\label{cor:ro-peak}
For the full-rate policy, the exact worst number of waiting changes
at any round boundary is
\[
 \left\lfloor K/q\right\rfloor(q-b)_+ + ((K\bmod q)-b)_+ .
\]
\end{corollary}
\begin{proof}
A span of \(m\) rounds contains at most \(\min(K,mq)\) discoveries.
Applying the arrival and service calculation of deterministic
network calculus~\cite{leboudec2001} to~\eqref{eq:ro-queue},
we maximize \((\min(K,mq)-mb)_+\), attained by placing the
\(K\) changes first and taking the span from round one.
For \(q\le b\) the queue stays empty. Otherwise each of the
first \(\lfloor K/q\rfloor\) full batches adds \(q-b\) to the
queue. The partial batch can add at most
\(((K\bmod q)-b)_+\) before the queue drains.
\end{proof}

For \(N=1000,K=5,q=100,b=1\), place the five changes last.
The full scan finds them all in round ten, sends one and queues
four. It finishes in round fourteen. Stopping early gives the
same worst-case time with no changed rows waiting between rounds.
The peak in Corollary~\ref{cor:ro-peak} is specific to the
full-rate policy.

\subsection{Sharing a scan}

Give each reader \(r\) its own change bound \(K_r\) and write
budget \(b_r\). A single full scan with a separate queue for
each reader meets all the corresponding time and space bounds
simultaneously. If the projections can change independently, we
can force each individual time by varying that projection alone.
For a fixed scan order we can even force all the worst delays
at once. Change the last \(K_r\) keys for each reader. The
last \(j\le K_r\) positions already force their term
of~\eqref{eq:ro-sparse}. Placing the changes first instead
attains all the peak queue sizes. With identical projections
the common change set must respect \(\min_r K_r\), so a larger
individual bound can overstate the worst delay.

The choice to stop early becomes more costly when one reader
can stop the scan for everyone. Suppose each atomic probe reveals
all the projections of a key. We may inspect each key only once
and must send every discovered change in that same round. We
can stop the round after any probe. If one reader has used its
last slot and a further change is still possible there, we cannot
risk another probe even if all the other readers have room.

\begin{proposition}[Shared scan with immediate delivery]
\label{prop:ro-no-carry}
For a finite nonempty family, suppose every reader has an
independently mutable bit at every key and \(1\le K_r\le N\).
For readers with \(b_r<q\), choose nonnegative integers \(m_r\)
to maximize
\[
\begin{aligned}
 W&=\sum_r m_r(q-b_r),\\
 m_r&\le\lfloor(K_r-1)/b_r\rfloor,\quad
 \sum_r m_r b_r\le N-1 .
\end{aligned}
\]
The optimal worst completion time is \(\lceil(N+W)/q\rceil\).
\end{proposition}

\begin{proof}
Scan in order and end a round at \(q\) probes or as soon as
some reader \(r\) fills its \(b_r\) slots with fewer than
\(K_r\) changes found for that reader overall. Once we reach
\(K_r\), that reader needs no further service.

Assign each shortened round to one reader that forced the stop.
While a change remains unseen, the counts of assigned rounds
satisfy both constraints. Each round assigned to \(r\) consumes
at least \(b_r\) distinct keys and its last assignment leaves at
least one change possible for \(r\). Hence we lose at most \(W\)
probe slots. As in the single-reader proof, by
\(\lceil(N+W)/q\rceil\) rounds we would already have inspected
all \(N\) keys if any change were still unseen.

Conversely, fix maximizing counts and designate \(m_r\) rounds
for each reader, in any order, beginning with round one. Simulate
the policy. In a round designated for \(r\), reply as if every
key probed had changed only for \(r\). Even a \((b_r+1)\)st
key could have changed for \(r\), since earlier rounds used at
most \((m_r-1)b_r\) such changes. A correct policy cannot probe
that extra key, as it would have no slot left to send the answer.
These replies describe a legal burst before round one. Assign
each probed key the row in its reply and replay the deterministic
policy.

At least \(N-\sum_r m_r b_r\ge1\) keys remain unseen and each
reader still allows at least one more change. A policy that
exhausts every change bound can stop without completing the
scan. Here it must inspect every remaining key on a continuation
with unchanged replies, since any omitted key could instead have
changed. Place one change at the last key inspected. The required
number of rounds is at least
\[
 \sum_r m_r+\left\lceil
 \frac{N-\sum_r m_r b_r}{q}\right\rceil
 =\left\lceil\frac{N+W}{q}\right\rceil .
\]
\end{proof}

To compute \(W\), list each eligible \(b_r\) up to its allowed
multiplicity in increasing order and take the longest prefix
whose sum is at most \(N-1\). For any number of assignments the
smallest capacities consume the fewest keys and force the largest
loss of probe slots. Each extra assignment contributes a positive
loss.

For example, take two readers, \(N=6,q=3\) and \(K_r=2,b_r=1\)
for both. Each reader can force one round to stop after a single
probe. Together they cost \(W=4\) probe slots, giving four rounds
in the worst case compared with three for independent queues.

\paragraph{Scope.}
The bounds rely on one settled burst. A stale baseline, a silent
overwrite, a new burst or a service stall changes the problem.
An average mutation rate alone gives no bound on how many distinct
keys changed before a particular scan.

\section{What the results mean for replication systems}\label{sec:scope}

\subsection{Discovering changes}

The distinction between cooperative, logged, queryable and snapshot
sources arose in work on data warehousing~\cite[Section~4.1]{widom1995}.
Even without source-log access, what the database owner makes
available can change the cost of maintaining a copy.

Consider a warehouse that receives periodic snapshots. Comparing
two consistent snapshots of the same scope by an outer merge
identifies net changes, including deletions~\cite{labio1996}.
The comparison still misses intermediate updates between the two
snapshots, including changes that are overwritten or reverted before
the second snapshot. It also cannot detect modifications made
directly at the sink.

A different option is for every writer to record the identifiers
it touches as part of its transaction, for example in an outbox
table. Given a complete list for a closed interval, we can look up
the current values of those keys. If a record changes again before
the lookup, the value read may differ from its state at the end of
the interval. Section~\ref{sec:images} establishes when observations
and complete reports together determine a common image.

Polling a column such as \code{updated\_at} would be convenient
if it let us limit our queries to recently changed rows. But a
transaction may acquire a timestamp, remain open while a poll
advances beyond it and then commit. A deleted row may leave no
timestamp to query at all. Section~\ref{sec:rights} explains what
additional evidence is needed to rule out missed changes.

\subsection{An implementation using ordinary reads}

Consider an observer that queries a relational database such as
PostgreSQL or MySQL without installing objects or writing to it.
Applications can commit independently of the observer. An
application may send a key as a hint after a commit, allowing the
observer to query it sooner. If the application fails between
the commit and the notification, a later scan can still discover
any update whose value persists. An intermediate value overwritten
before the next read can go unnoticed.

Each pass starts with an upper bound on the keys to visit. Each
source range query reads one committed snapshot. A full page
establishes membership on that snapshot from just beyond the
cursor through the last key returned. A shorter page covers the
rest of the queried range. As in Section~\ref{sec:coverage},
the observer merges the reply with other candidates and looks
up missing keys separately. These later queries can see newer
data, even within a single page of work.

Theorem~\ref{thm:recover} gives conditions for convergence
of one key at one reader. The proof follows the pair from
enrollment and makes assumptions about the origin of each read
and the authority to issue each write. Showing that a concrete
implementation satisfies those assumptions is a separate step from
proving the theorem. Consider what satisfying those conditions in
practice requires.

The observer records the scan cursor, its per-key comparison
baseline and pending work for all participating sinks in one
local transaction. A targeted repair directed at a single
sink leaves that shared baseline unchanged and pushes a write
even when the source matches the baseline. When the observed value
differs from the shared baseline or equality is uncertain, the same
transaction marks that sink for a follow-up check on the next
scan (Lemma~\ref{lem:project}), so a return of the source to the
baseline value still corrects the repaired sink while a
persistent change still updates the others
(Section~\ref{sec:forget}).
If we compare digests, a collision could suppress a necessary
write or hide the need for a revisit. Both decisions rely on the
soundness assumption in Theorem~\ref{thm:recover}.

Each configured route binds a source scope to a sink reader,
a projection and a policy for write ownership and deletion. A route
configured to preserve extra keys makes no promise to propagate
deletions. For convergence by recurring scans, every sufficiently
late pass must reach each key that stays present in the source. On
a mirror route that propagates deletions, the scan must also reach
any key deleted from the source whose stale entry remains active at
the sink. If every scan misses that entry because delayed
publication makes it visible only between scans, the observer needs
another way to discover it, such as a retained local inventory of
previously seen keys. Removing it still requires a fresh source
confirmation of absence and deletion rights.

A key waiting for delivery must eventually get its turn even
if newer observations keep replacing its pending value. Each write
attempt must either conclude with an acknowledgment matching that
attempt or, on a shared route where application dual writes also
update the sink, hand its unresolved uncertainty over to a
later repair pass. If dispatches continue indefinitely, infinitely
many must obtain matching acknowledgments. After sending a write
the observer verifies the result through the sink's query
interface. Whenever that interface lags behind accepted writes, the
sink must eventually make its latest accepted value visible.

Because applications also write on a shared route, a concurrent
dual write can overwrite the observer's update. Detecting a
mismatch during post-write verification can pause the route until
an operator intervenes, after which service must resume for the
convergence theorem to apply. An external overwrite that lands
\emph{after} verification can go unnoticed indefinitely until a
forced refresh, because the source still matches the observer's
comparison baseline.

Under the theorem's service assumptions, a single forced repair
read of a known key, which queues any permitted correction even when
the source matches the baseline, suffices once it starts after the
source value settles and is admitted after the last conflicting
write or delayed publication. Because an earlier delayed request from the observer
itself can land long after application writes stop, a single repair
issued too early can still be overwritten. When we cannot tell when
the last delayed request has settled, repeating forced repair
passes restores agreement once interference subsides.

Even an exclusive writer has to contend with its own delayed
requests. A sink can enforce the observer's order by
retaining the highest accepted number for each key across
deletions and rejecting older writes. Discarding that record
requires excluding every obsolete request that could still take
effect. A local process lock cannot stop a request already at
the database.

\paragraph{Interpreting a budget.}
A limit on the number of queries per second provides no minimum
rate of service. The rounds in Sections~\ref{sec:price}
and~\ref{sec:sample} therefore give no elapsed-time guarantee
for an implementation. Even for an initial copy, the largest table size an operator has
observed can underestimate the worst-case number of distinct keys
\(M\) that a paginated scan may have to write
(Section~\ref{sec:pages}). When a table can span multiple pages,
bounding \(M\) below the full key domain requires bounding how many
new keys can enter between page reads, including across pauses.
Conversely, the schedules may send unchanged values repeatedly.
They do not estimate how many writes an implementation can save
by comparing successive observations.

\subsection{Related work}

A single scan can already serve several indexes during online
index construction~\cite[Sections~2, 3 and 6.2]{mohan1992}.
Transactions maintain the new indexes directly or record changes
in a side file. In set reconciliation a single broadcast can
serve clients missing different parts of a set~\cite{minsky2003}.
The sender there has the set to encode. In
Section~\ref{sec:pages} we have to discover the rows through
queries that may each return part of a different table image.
Sharing those replies saves reads even when every sink
still needs a separate write for every row we find.

Polling policies have been evaluated by expected freshness and age
of local copies~\cite{cho2000}. In classical polling models a
server visits queues, for example in cyclic order with independent
Poisson arrivals~\cite{borst2018}. In our setting the observer
must first discover which keys need work. A single reply can
then create work at several sinks. Separate sampling and delivery budgets
also arise in age-of-information systems~\cite{song2024}. The age
of incorrect information includes both staleness and a mismatch
penalty~\cite{maatouk2020}. A deadline for a stable value covers even a key
that clients rarely request. It can also leave a reader wrong
indefinitely if the value keeps changing. Pinwheel scheduling, hard age constraints and age-vector cycle tests are close precedents for the scheduling
problem~\cite{holte1989,li2022,bahraini2022}. Our reduction needs a
reason why a value-dependent observer must induce such a schedule.

For recovery, a sender may have to transfer state after losing the
history needed to bring a receiver up to date~\cite{petersen1997}.
A service that transactionally maintains per-record versions,
tombstones and resumable cursors can retain compact evidence for
incremental refresh~\cite{shraer2018}. The checkpoint sets in
Section~\ref{sec:forget} cover only work the observer admitted.
Even exact knowledge of the current row does not certify whether
a downstream service accepted an earlier operation. That is a
different recovery objective in work using a commit
log~\cite{dualwrite2026}.

\paragraph{Constructing a snapshot.}
Classical atomic snapshots can compare sequence numbers across
collects and enlist updaters to supply completed
scans~\cite[Figure~3]{afek1993}. Versioned objects attached to
a camera can be read later using a snapshot
handle~\cite[Definition~1]{wei2020}. Theorem~\ref{thm:delay}
instead prices fresh batches plus complete reports of names.
A lower bound excluding invisible reads for a class of
obstruction-free linearizable snapshots assumes component
encapsulation and restrictions on update
linearization~\cite[Theorem~15]{sulimany2026}. Our thresholds
concern the specified query interface. They are not shared-memory
lower bounds on implementing such an interface.

\paragraph{Combining a scan with a change log.}
Unlike current-state queries, a change log records every committed
mutation between reads. When a system can read that log, the problem
shifts to combining logged events with rows copied from the source
at different times.

DBLog places two recognizable records, called watermarks, in the
source log by updating a watermark table on the source before and
after reading a chunk. When a key changes between them, DBLog
drops its copied row and uses the logged changes~\cite[Algorithm~1]{dblog2020}.

The cut theorem of Generalized DBLog equates canonical replay
on the covered keys with replay of the source changes through
a common frontier~\cite[Section~4.1]{gendblog2026}. To use the
theorem for a particular implementation, we must show that
replaying the operations it actually emits from an empty state
gives the same result as canonical replay~\cite[Sections~3.4
and~6]{gendblog2026}. A transactional interpretation also requires
a frontier that includes no partial transaction. Whether a
sink has applied those operations and made their effects
visible to its clients is a separate question.

Omitting a missing row can leave an extra copy in a populated
sink. The orphan extension checks nominated keys and can also
cover entire ranges, placing evidence of absence in stream
order~\cite[Sections~5 and~8]{orphans2026}. With no source-log access, a
fresh read can establish absence at its read point. Preventing a delayed
write from recreating the row requires a separate argument at each
sink.

\subsection{Open problems}
A unified theory spanning replication with and without source-log
access could specify the keys and time intervals for which the
observer has a complete change history. Suppose a log gap follows a
known baseline. An analytical store may need a consistent snapshot
cut after the gap, whereas a search index needs only eventual
agreement. It remains open which additional reads establish that
cut at minimum cost and how much of the scan work both sinks
can share.

Two sharp scheduling problems also remain open. First, for
paginated scans over sparse changing tables, Section~\ref{sec:pages}
exhibited two workloads on eleven possible keys that share the same
initial scan deadline and worst-case write bound, yet require
different numbers of queries per window under continuous scanning
(two rounds versus three). Extending that two-query characterization
to longer continuous scans must account for how cursor choices at
the end of one freshness window constrain the start of the next.
Second, even for point lookups we lack a general closed-form
capacity formula when three or more sinks replicate the same
view. Under deadlines \(4,5,7\) and per-round budgets \(6,5,3\),
predetermined reads serve 20 keys and Section~\ref{sec:adaptive}
rules out 21 once three view values are possible, leaving open
whether adaptive reads can serve 21 binary keys at those budgets.

\subsection{Conclusion}

Reading a data source tells us what a record holds right now, not
the sequence of updates that produced it. Because different
histories can produce the exact same query replies, replicating
state without a change log means choosing reads and writes that
remain sound across every execution compatible with what has been
observed so far. Rather than replaying intermediate mutations,
our correctness contract requires each sink to catch up once the
view it serves stabilizes, accounting for the time accepted writes
take to become visible.

That perspective connects initial backfills, continuous polling and
failure recovery. Paginating across a live source without holding a
long-lived snapshot can force extra sink writes as concurrent
insertions and deletions shift page boundaries, while reusing
observations across sinks with different write limits trades local
buffer memory directly against re-querying the source. Under given
read and write budgets, reading keys in a fixed order often keeps
as many keys within their freshness targets as any strategy can.
Choosing which key to read next from observed values can still keep
more keys fresh, for instance when two sinks disagree on a
two-valued view so one already matches the next read.

For systems operating without log-based CDC, correctness failures
rarely stem from reading a current record. They arise from tracking
only a single last-seen value per key instead of per-sink delivery
state after partial failures or targeted repairs, trusting
modification timestamps across out-of-order commits and deletions,
or propagating removals while delayed earlier writes can still
resurrect deleted records. Making these state, confirmation and
ordering requirements explicit turns ad-hoc polling and dual-write
repair scripts into replication protocols with clear guarantees.

\appendix
\section{Optimal delay for an earlier image}\label{sec:recurrence}

We give the remaining argument for Theorem~\ref{thm:delay}.
Assume \(0\le d\le q\). Write \(g=q-d\),
\(\ell(j)=\lceil j/q\rceil\), \(u^+=\max(0,u)\). Define
\(F(0)=0\) and, for positive \(j\),
\begin{equation}\label{eq:delay}
 F(j)=\ell(j)+F\bigl((j-g\ell(j)-1)^+\bigr).
\end{equation}
The optimal round is \(1+F(n-q)\).

\paragraph{Tracking the candidates.}
Discard an image when one of its still unanchored entries crosses
a boundary reporting that key. That entry can never be anchored
from the future. No other reason to discard an incomplete candidate
is needed. By Theorem~\ref{thm:image} the first complete candidate
suffices and no earlier decision can be guaranteed.

Among surviving images the sets of unresolved keys are nested.
An unresolved key of an earlier survivor has neither been read nor
crossed a report naming it since that image. It is therefore
unresolved at every intervening survivor as well. Maintain the
oldest survivor's unknowns \(R\), the current unknowns \(U\)
and the corresponding known entries. A report meeting \(R\)
destroys \emph{all} older candidates. In this case start over at
the new image. Otherwise read \(R\) first and spend remaining
reads on other current unknowns. A read of a key in \(R\)
also resolves it in \(U\).

\paragraph{How long to wait before starting over.}
A phase begins just after a batch with \(R=U\) of size \(j>0\).
Within \(\ell(j)\) further rounds this policy finishes or the phase
is destroyed. If destroyed on the \(i\)th round, each earlier round
decreased the current count by at least \(g\), until zero. The
destroying report has named an already unknown key. Thus the new
phase starts with at most \((j-gi-1)^+\) unknowns.

The worst time to destroy a phase is its last round. For \(g=0\)
the residual count is independent of \(i\) and \(F\) is increasing
by~\eqref{eq:delay}. For \(g>0\) we show by strong induction on
\(v\) that
\[
  0\le F(v)-F(u)\le1 \quad (0\le u\le v\le u+g).
\]
If \(u=0\), use \(F(1)=\cdots=F(g)=1\). Otherwise put
\(h(j)=(j-g\ell(j)-1)^+\). When \(\ell(v)=\ell(u)\) we have
\(0\le h(v)-h(u)\le g\). When the ceilings differ they differ by
one since \(g\le q\), giving \(0\le h(u)-h(v)\le g\).
Both residuals are smaller than \(v\). Induction proves the claim
in either order, since in the second case the extra round offsets
a possible decrease of one. This also proves monotonicity by
taking adjacent arguments. Increasing \(i\) by one reduces the
residual argument \((j-gi-1)^+\) by at most \(g\), so this unit
bound on \(F\) limits any drop in \(F\) to at most one, which the
added round in \(i+F((j-gi-1)^+)\) pays for. Hence
\(i+F((j-gi-1)^+)\) is largest, possibly with ties, at
\(i=\ell(j)\). Induction on \(j\) gives the upper bound.

\paragraph{Matching histories.}
We prove by induction on \(j\) that starting a new phase with
\emph{at least} \(j\) unknowns forces at least \(F(j)\) further
rounds. The case \(j=0\) is immediate. For \(d>0\), name \(d\) known keys on each of the first
\(\ell(j)-1\) transitions of a phase. There are at least \(q\)
known keys after a full batch. Fewer than \(j\) entries could
have been read, so the initial candidate still has an unresolved
key. Name one such key and \(d-1\) known keys on the next
transition. No old candidate survives. After the batch at least
\((j-g\ell(j)-1)^+\) current unknowns remain. Apply induction to this strictly smaller
guaranteed count, even if the actual count has not decreased. The adversary may return
constant payloads throughout, since the unseen entries still admit
a different completion. For \(d=0\) the first image remains
available throughout and a single scan is optimal. Setting \(g=0\)
in the recurrence gives the sum in Theorem~\ref{thm:delay}.

\section{How the finite tests work}\label{sec:games}

\subsection{Testing the reductions against direct search}

For small instances we can solve the original problem directly
and compare the answer with the one predicted by each reduction.
For Theorem~\ref{thm:critical} we enumerate
the 64 reflexive graphs on three states, 16 menus of nonconstant
partitions, four nonconstant views up to renaming and six specified
deadline and initial-family profiles. An empty menu permits only
waiting. Searching over actions gives the same answer as the
evidence deadlines on all \(24{,}576\) cases. For the prescribed
sequence of probes in Figure~\ref{fig:causal}, we separately vary
three initial families, all \(27\) deadline vectors in
\(\{1,2,3\}^3\) and three capacities. Direct policy search and the
cover agree in all \(243\) cases. Exactly one of these admits
schedules on the leaves but no causal policy. This count concerns
one tree.

The page search tracks persistent live keys on small domains.
It checks \(357\) first-window profiles and tests two-round
obligations through four rounds on \(103\) profiles. The image
search enumerates \(11{,}152\) binary observation classes and
independently keeps the sets of unresolved keys for every
surviving candidate in \(100\) small games. It does not enumerate
general overlapping reports. We also checked the four-copy
encodings and the common-suffix obstruction of
Proposition~\ref{prop:register}. These tests compare decisions
under their finite inputs. The arguments for arbitrary domains
and horizons are separate.

\subsection{All menus of reads}

To compare observation rights, we vary the set of reads available
to the observer. Each read partitions the possible states by its
replies. We generate the partitions one state at a time, placing
each new state in an existing block or in a block of its own.
Removing the last state recovers a unique predecessor, so each
partition occurs exactly once. A menu grants a subset of these
reads. The proportion of menus that suffice for a task says
nothing about how often those menus occur in practice.

For a frozen row let \(S\) be the remaining possibilities, \(F\)
the requested partition and \(d\) the remaining calls. The predicate
\(W(S,F,d)\) is true if one block of \(F\) contains \(S\). Otherwise
it is false for \(d=0\) and for \(d>0\) satisfies
\[
   W(S,F,d)=\bigvee_{p}\Bigl(g_p\wedge
                    \bigwedge_{H\in p}W(S\cap H,F,d-1)\Bigr),
\]
where \(g_p\) indicates a grant. An empty branch is vacuous. Induction
on \(d\) constructs a winning adaptive tree or shows that every
choice has a losing reply. For multiple deadlines remove determined
views, reject if any remaining view is due and decrement the remaining
budgets together.

For four states we can evaluate the entire truth table. The
\(14^2\) ordered nonconstant view pairs, six deadline pairs
\(1\le d_1\le d_2\le3\) and \(2^{14}\) menus give
19,267,584 decisions. For a common deadline we group menus by
their answer profiles. With each new grant we refine a menu's
label by the label it would have if we added the grant.
After processing \(j\) grants the label records the behavior
under every subset of those grants. We separately compare the
invariants for frozen and unrestricted movement.
For 3,441 menus some view separates convergence from witnessed
convergence under unrestricted movement.

For five states the direct table would have \(2^{51}\) rows.
Instead we represent the functions above by reduced ordered
binary decision diagrams~\cite[Theorem~1]{bryant1986}. A node
tests one \(g_p\). Equal children
collapse and identical triples share a node. A common variable
ordering gives a canonical representation by induction on the first
variable on which a function depends. For each vector of view roots,
setting one grant to true gives its successor vector. Explore only
distinct vectors reachable from the initial one. Two menus reach
the same vector precisely if they agree under all extensions, since
the unassigned variables range over exactly the remaining choices.
Setting all remaining grants to false recovers the direct profile.
For each class represented by a single grant we test whether we
can obtain it by adding one grant to a menu, with both operands
in strictly smaller classes. This suffices since any decomposition
can be expanded into single grants. At depth three we find 58
direct classes, 78 contextual classes and 15 indispensable
generators on five states, as predicted
by Proposition~\ref{prop:penultimate}. This search compares observation
rights. It has no model of transactions or physical delivery.

\subsection{Moving source and two readers}\label{sec:joint}

The general finite test for hard deadlines is a safety game on
possible worlds~\cite{chatterjee2007}. A world contains the current
source, the readers and the length of each stable suffix capped at
its deadline. A disturbance can reset the affected counter before
the next observation. Retain any finite restrictions on the environment
and any data required by the publication rule. The policy sees a set
of worlds. A query splits this set by replies. An action must be legal
throughout its branch. End the round only if every due reader in every
world is correct. Take the union of all permitted successors at the
next boundary. Budgets force each round to end. Delete states with
no choice for which all possible replies leave an admissible move
to a surviving state. Iterate to a fixed point. A surviving choice
at each state wins indefinitely. Deletion rank gives a finite
counterplay against any losing choice, with a consistent starting
world obtained by following predecessors. This tests unbounded
executions by a finite graph.

For a row with three possible states we apply the experiment
criterion to all combinations of 64 reflexive graphs, 16 menus
and four nonconstant views. Exactly 48 of the 4,096 cases allow convergence and exclude
witnessed convergence. With two distinct singleton tests the third
state can be mimicked by continuous switches between the two tested
states precisely when both directed edges are present. If one is
missing, order the tests so that both misses would require the missing
edge on a path avoiding the third state. For the full view, distinguish
the tested states on hits. A single singleton test cannot resolve the
whole row. A full read or all three tests suffice. A binary view
has identical pair and complement tests. This gives \(3\cdot16=48\).

Now let search require membership and reporting the full row.
In each round the observer may make one probe or skip it.
There are one or two shared replacement slots per round.
Require current certainty. There are no disturbances.
Initial values are unknown and independent. For deadlines one and
two, storing the previous possible source set \(P\) and the last
installed values suffices. An untouched reader is marked unknown.
If \(Q\) is the current set after a reply, a two-round obligation
for value \(v\) is possible exactly when an edge connects
\(P\cap X_v\) to \(Q\cap X_v\). At startup \(P\) is empty.
A one-round obligation uses \(Q\cap X_v\) alone.
Solving this game for every menu, including the empty menu,
gives the counts below. We can derive them independently by
considering which probe can come first.

\begin{table}[!htb]
\centering\small
\caption{Winning graph and menu pairs among \(64\cdot16=1024\)
for each column and deadline pair. A slot replaces one reader.
The second reader's answer includes the first reader's information.}
\setlength{\tabcolsep}{4pt}
\begin{tabular}{@{}cccc@{}}
\toprule
Search deadline & Reporting deadline & One slot & Two slots\\
\midrule
1 & 1 & 0 & 512\\
1 & 2 & 560 & 560\\
2 & 1 & 128 & 512\\
2 & 2 & 560 & 633\\
\bottomrule
\end{tabular}
\end{table}

With full reads, search due every round and one slot, correct search
first when needed. Otherwise refresh reporting. A two-round stable
row always permits the latter by the second round. Reverse the
deadlines and an allowed switch from one color to another in the
first two rounds forces two reporting replacements, leaving search
potentially wrong. If no such edge exists, two consecutive live
values must be identical and a stable absence also fixes the row.
Reporting then leaves room for search. If both are due immediately,
two slots and a whole-row read are indispensable.

Without a whole-row read, reporting cannot be due immediately.
The first test must isolate a state with no incoming edge from
another state. To see why, suppose that a miss leaves \(x,y\) possible and
\(x\) can enter the excluded state \(z\). At the second probe each
state is possible. A singleton test leaves at least one of the two
constant paths ambiguous on a miss. Reporting was unknown on the
first miss and current certainty forbids resolving that ambiguity
by guessing. Asking nothing first cannot help. Conversely, repeat the test for such a state until the first
miss. That state can never return. From then on a different
singleton test tells the remaining two states apart.

If search is due immediately, test absence first. A single slot also
requires this choice. A miss on a color would leave both readers
unknown and two updates due on a constant row at the next round.
Give membership priority. On the second round of a stable row
there is room for reporting. With two slots and both deadlines two,
any eligible first test works.

For the last cell, menus with a whole-row read already give \(8\cdot64=512\). Otherwise at least two tests are
needed. Forbidding arrivals from other states at one, two or three
specified states leaves 16, four or one graph respectively. Each of
the three menus with two tests therefore wins on \(2\cdot16-4=28\)
graphs. All three tests win on \(3\cdot16-3\cdot4+1=37\).
This gives \(512+3\cdot28+37=633\). Requiring absence first
adds only \(3\cdot16\) to the 512.

\paragraph{Safety changes feasibility.}
Vary both readers independently over the four views. Compare current
certainty with allowing arbitrary guesses subject only to deadlines.
Among \(16\cdot64\cdot16\cdot4\cdot2=131{,}072\) matched games,
allowing guesses gives 813 additional wins, all at two slots
and two-round deadlines. These comprise four per identical binary
pair, eight per ordered distinct binary pair, 103 per binary and whole
pair in either order and 135 for two full views.

The relaxed policy can display a value that never occurred.
Allow all changes and alternate tests for absence and red. After two
replies, if one constant row explains both, use it for reporting
(using an arbitrary fallback if none exists, as when absence followed
by red yields two positive hits).
For search use the latest membership test. This satisfies both
two-round deadlines. Test absence on red and then red on absence.
Both replies are negative. The same replies on constant blue force
reporting to show blue. This relaxation is stronger than permitting
cached observations.

\subsection{Finite memory under blind replacement}\label{sec:control}

A possible world can include an entire vector of reader answers.
When readers give no feedback we can often check the policy without
constructing this vector. We give the test for rolling deadlines,
including correlated views. The observer can use earlier replies
to decide which part of the source to inspect.

Let the source be an explicit finite directed graph with a loop at
each vertex. Its paths are independent of the actions. The observer chooses a probe from its mode \(z\) alone.
The current source vertex \(x\) determines the reply. The observer
selects a batch of blind replacements and its next mode from \(z\)
and the reply.
A probe may be a finite tree of queries to this same image. Count
the tree in the input. There is at most one replacement per obligation
in a batch. List the permitted batches explicitly. Their legality
may depend on \(x\), the probe and reply and the evidence tests
below. A mode label confers no rights. Use the publication assumptions
of Lemma~\ref{lem:residual}. Test each obligation separately and
provide either initial pairs of vertex and reader vector or the
possible initial vertices with exact sets of initial answers for
each obligation conditional on the vertex. Subsequent source edges
are unrestricted by initial answers.

\paragraph{When the lag consumes the deadline.}
For \(L_i>\delta_i\) use the residual test of
Lemma~\ref{lem:residual}. Otherwise write
\(h=\delta_i-L_i+1\). Let \(G_j(x)\) contain the required values
of view \(i\) at vertices reachable in at most \(j\) edges from
\(x\), including \(x\) itself. There are two conditions.
\begin{enumerate}
\item The initial answer agrees with every member of
\(G_{h-1}(x_1)\) on each allowed initial pair.
\item Just after each batch at \(t\ge1\) the virtual answer
agrees with every member of \(G_h(x_t)\).
\end{enumerate}
Two distinct members make agreement impossible. An empty set
leaves the answer free. Neither condition grants a witness.

For necessity use maximum lag. At round \(\delta_i\) the initial
answer is still visible. The tested window starts at round \(h\),
allowing \(h-1\) steps to reach a chosen value from \(x_1\) and
then stay. After any prefix through \(t\), test at \(t+\delta_i\).
The window starts at \(t+h\). Every member of \(G_h(x_t)\) can
be reached by then and held, with the same decisions through \(t\).

Conversely at test \(p\ge L_i\) we see the answer through some
\(u\) between \(\max(0,p-\delta_i)\) and \(p\). If \(u>0\),
the tested window includes \(u\) or starts at most \(h\) steps
later. The required value belongs to \(G_h(x_u)\). If \(u=0\)
then \(p\le\delta_i\) and the window starts within \(h-1\)
steps of the initial vertex.

For full agreement this requires correct initial copies, no view
change on a reachable edge and no incorrect write. If only live prices
are due, a copy showing the sole possible price can remain correct
as the book leaves and returns. With \(L_i=\delta_i=1\), waiting
until the book returns to send the price can already be too late.

\paragraph{Checking a given controller.}
Include absence in the view. Omit its agreement test when only
live values are due. At each reachable pair \((z,x)\) just before
the probe, summarize all paths there. Ages include the present
source vertex, while the virtual answers reflect only writes sent through
the preceding round.
For each obligation record
\begin{itemize}
\item \(U\), the unanimous virtual answer or a marker for disagreement,
\item \(A\), the largest length of the current constant suffix,
\item \(W\), its largest length on paths with a wrong answer,
or zero if none.
\end{itemize}
When \(L_i\le\delta_i\) omit both lengths. Initialize \(U\) from
the conditional initial answers and set it to the issued value on
each replacement. Check the two reachable sets above against the
corresponding \(U\). A mixed answer fails every nonempty test.
Shortest paths need at most one fewer edge than the vertex count.

For positive residual \(d_i\), start with the same \(U\), \(A=1\)
and \(W=1\) if a wrong answer is possible, zero otherwise.
On a replacement set \(U\) to the assigned value and \(W\) to
zero on a match or \(A\) on a mismatch. Otherwise retain both.
Reject if \(W\ge d_i\) for a required value. Pass the answer to
each successor and update the lengths as follows.
\[
\begin{array}{c|cc}
\text{next view} & A' & W'\\ \hline
\text{unchanged}& A+1 & W+\mathbf 1_{W>0}\\
\text{changed to }v & 1 & \mathbf 1_{U\ne v}
\end{array}
\]
The mixed marker differs from every value. Cap both ages at
the test threshold for a required value and at one otherwise.
For example, when only live prices are due, the length of an
absence never enters a test. On return to a required value
both ages reset by the second rule. Merge by taking both maxima
and preserving unanimity only on agreement. Distinguish unreached
vertices from mixed ones.

In the two histories of Section~\ref{sec:residual} the possible
answers give a mixed \(U\) and \(A=2\) in both cases. The value
of \(W\) distinguishes them.

For a witness requirement also store the set of values avoided on
at least one path through the previous round. Initialize this set
to the image of the view together with the values for this
obligation in the listed batches. This includes every possible write
and costs at most one bit per listed value. Split by the reply.
Before testing the batch remove the current
view at each vertex for an occurrence witness, or only what the
probe explicitly returned for this obligation for a returned-sample
witness. In particular, the initial vertex supplies no returned
sample before the first call. Reject a write if even one compatible
path still lacks a witness for the proposed value.
Pass the sets unchanged across edges and merge by union. Current
certainty requires equality to the view at every possible vertex
taking the action.

At a given pair \((z,x)\) all paths share the probe, reply and
batch. This is why the summaries are exact. An incorrect assignment is wrong
even on the paths attaining \(A\). A changed view resets the ages
and asks only whether some old answer differs from it. On an
unchanged edge only wrong paths contribute to a positive \(W'\).
Every path can follow every outgoing edge. Induction on path
length followed by union over lengths proves the assertion. We
can iterate these monotone updates to a fixed point. Different
maximizing paths cause no difficulty since failure of any one
clause suffices.

\begin{proof}[Proof of Proposition~\ref{prop:control}]
Product annotations are also used in bounded
synthesis~\cite[Section~3]{schewe2007}. Here the form of a blind
update gives an explicit cutoff. Suppose the controller has \(m\)
modes with no additional clock and the required value \(v\) occurs at
\(r\) vertices. If a wrong virtual answer ends a constant suffix of
length at least
\[
                              1+(m-1)r,
\]
then arbitrarily long such suffixes are possible. Some vertex
occurs at least \(m\) times. If a mode repeats there, insert extra
copies of the segment between visits. Otherwise all modes occur
there. At the last visit the next mode matches the mode at some
visit to the same vertex. Take a self-loop and repeat the segment from
that visit through the last, finally following the original
continuation. The same modes receive the same replies on each traversal. On each answer a
segment acts by identity or assignment to a fixed value, both
idempotent. Thus the final wrong answer persists under repetition.
\end{proof}

For sharpness use a directed chain of \(r\) vertices with self-loops,
all showing \(v\), alongside an initially wrong reader. Reveal vertex
number \(j\) starting at one. Increment a mode modulo \(m\) each
round from zero, issuing \(v\) precisely when the mode before
increment is \(-j\bmod m\). Each vertex allows at most \(m-1\)
visits without sending a write. Spend that many rounds on each vertex,
then stay one more round at the last. For \(m=1\) issue immediately.
The cutoff concerns a stable suffix. The prefix leading to it
still requires a reachability test.

For a given controller, cap the positive residual test at each
required value by its cutoff. Both ages can then increase only
polynomially often per pair, even with binary deadlines.
The avoidance sets grow by inclusion and a unanimous answer
can become mixed only once. Thus checking takes polynomial time.
With an explicit probe menu, reply tables and
a unary mode budget, guessing the controller therefore gives an
NP upper bound.

\paragraph{Synthesizing without a mode limit.}
Keep the summaries per possible vertex within a single observation
history, using the original deadlines and the same distinction between
the two lag cases. Retain a summary
precisely when \emph{some} probe has, for \emph{every} possible reply,
\emph{some} common legal batch passing the tests on that branch and
leading to a retained summary. Update the avoidance sets after the reply
and before selecting this batch. Advance and merge per successor
vertex. Take the greatest fixed point. Equal summaries have identical
choices, replies, tests and summary updates by the same induction.
When the initial summary survives and passes the initial-answer
tests, surviving choices give a winning observer. There are at most
exponentially many summaries in the explicit input size. Counting
all of them as necessary memory would overcharge a controller that
can reuse decisions.

The opposite mistake is to count only queued prices. Consider
tables with \(d_j\) always-live keys each, one dedicated point read
and one dedicated immediate write per table per round with deadline
\(d_j\). Each key has two independently variable answers. On a
constant input any missed key in a window could have changed unseen.
Every \(d_j\)-window must therefore be a permutation. Sliding it
forces the same read every \(d_j\) rounds. An eventual cycle of
modes must have length divisible by every \(d_j\). A counter
modulo their least common multiple suffices. No price needs to
wait. The entire cost here is remembering whose turn comes next.

\subsection{Randomization over an unbounded horizon}

Suppose no safe calendar exists for the independently varying
bits in Theorem~\ref{thm:ro-calendar}.
For every policy with source-independent random tape there exists
one fixed input on which the probability of meeting all deadlines
and budgets forever is zero. The same conclusion applies with a
same-round restriction if there is no such restricted calendar.

Let \(V\) bound the finite number of labeled safe age states and
choose a fixed row for each possible bit vector at each key.
Let \(H\) count the resulting source images in one round. Fix a past and
a tape. Some block of \(V\) images must cause failure, testing only
windows contained in the block. Otherwise start the opposing-input
construction at the present readers. The substitutions in
Lemma~\ref{lem:ro-anchor} are all legal continuations. We obtain
\(V\) safe steps from zero ages, hence a repeated state and an
infinite calendar. Failure includes failing to return from a round.
Of the probability mass of tapes still succeeding after any fixed
input prefix, some block therefore eliminates at least the fraction
\(H^{-V}\), by averaging. Append such a block repeatedly. After \(j\)
blocks the survival probability is at most \((1-H^{-V})^j\).
The constructed input depends on the distribution, never on the
realized tape. This is a statement about perpetual success. It does
not bound separate per-window error probabilities.

\section{One round of forwarding changes capacity}\label{sec:cache-gap}

An early read is useful even if its value cannot be sent immediately.
The difficulty is to show that \emph{no rearrangement} of the reads
could have made that delay unnecessary. Here the obstacle will be
a mismatch between even and odd rounds.

Call a policy \emph{fresh} if a policy-induced visible change of key \(k\) at a slow
reader requires an inspection of \(k\) in that same round. As in
Section~\ref{sec:calendar}, publication is immediate. This definition allows
adaptive inspection, arbitrary memory and speculation. The extraction
in Theorem~\ref{thm:ro-calendar} then produces a fresh calendar, since
it records exactly the net changes. Conversely a calendar sending only
on inspection rounds gives a fresh policy. Let \(M_f\) denote the
corresponding capacity and \(M\) the capacity allowing forwarding.

\begin{theorem}[Free choice of scan order]\label{thm:gap}
For independent slow coordinates with deadlines \(4,6,8\), fast
deadline \(3\) and budgets \(B=(9,7,4,3)\),
\[
  M(mB)=23m,\qquad
  M_f(mB)=
  \begin{cases}22 & m=1,\\23m & m\ge2.\end{cases}
\]
A schedule attaining \(M(B)\) carries at most one projection
across each round boundary and publishes it in the next round.
\end{theorem}

At the original budgets, saving a single projection lets us
serve one more key. Doubling all four budgets removes this
advantage. A fifth reader can constrain the rounds in which
each key must be read so tightly that even unbounded memory
cannot make up for the lost capacity.

\begin{theorem}[A recurring loss]\label{thm:odd}
Keep the fast reader and the three slow readers. A fifth reader
sees a fourth independent slow coordinate with deadline \(23\).
For \(\widehat B=(9,7,4,3,1)\) the circulation has
\(U(\widehat B)=23\), yet for every positive integer \(m\),
\[
       M_f(m\widehat B)=M(m\widehat B)=23m-(m\bmod 2).
\]
\end{theorem}

\subsection{What equality requires}

Write \(A,B',C\) for the three slow readers in deadline order, using
\(B'\) to distinguish the middle reader from the budget vector.
On a periodic calendar move their publications to reads as in
Theorem~\ref{thm:ro-scale}. This preserves the read rounds and puts
no more work on a reader over the period. Peak loads might change.
The next argument bounds total work and describes every way of
attaining equality. It applies with or without the fifth reader.

\begin{lemma}\label{lem:five-words}
The total number of reads and publications to \(A,B',C\) per period
is at least the number of keys times the period length. At equality,
after relocation, each key follows a concatenation of words from
\emph{one} family in Table~\ref{tab:words}. Every read is listed.
\end{lemma}

\begin{table*}[!t]
\centering\small
\caption{All possible pieces at unit cost per key per round. Entries
are offsets from the start, which belongs to this word. The next
word starts at its length. \(A\) publishes at every read except the
offsets in the third column.}
\label{tab:words}
\begin{tabular}{@{}llcll@{}}
\toprule
Family and length & Read offsets & Omit at \(A\) & \(B'\) offsets & \(C\) offsets\\
\midrule
I6 & 0,3 & none & 0 & 0\\
I16 & 0,3,6,8,10,13 & 8 & 0,6,10 & 0,8\\
I24 & 0,3,6,8,10,12,14,16,18,21 & 8,12,16 & 0,6,12,18 & 0,8,16\\
\addlinespace
II6 & 0,3 & none & 3 & 0\\
II16 & 0,3,6,8,10,13 & 8 & 3,8,13 & 0,8\\
\bottomrule
\end{tabular}
\end{table*}

\begin{proof}
Here is a finite certificate. Cut one key's time line just after
each round with at least one publication to these three readers.
A state \(a\) records the elapsed times since those publications.
Thus \(0\le a_i<d_i\) with \(d=(4,6,8)\) and at least one entry
is zero. For each integer \(g\) from one to \(\min_i(d_i-a_i)\),
choose a nonempty subset \(S\) containing every \(i\) with
\(a_i+g=d_i\). The next state \(u\) resets the entries in \(S\)
to zero and adds \(g\) to the others. The interval excludes its
left endpoint and includes its right. It needs at least
\(\lceil g/3\rceil\) reads since both endpoints are reads.
Assign this edge weight \(c=g-\lceil g/3\rceil-|S|\).

The following recurrence specifies the entire certificate without
a table of prices. Initialize \(h_0=0\) and iterate simultaneously
\[
 h_{j+1}(u)=\max\{h_j(u),\ \max_{a\to u}(h_j(a)+c)\}.
\]
Enumerating the \(4\cdot6\cdot8-3\cdot5\cdot7=87\) states and 1,050
edges gives \(h_8=h_7\). Thus each edge satisfies
\(c\le h_7(u)-h_7(a)\). Summing over a closed walk proves the
bound. Equality requires minimum reads, no discarded work and tight
edges throughout.

For reproducibility, retain the 273 edges with equality. Discard an
edge \(a\to u\) unless \(a\) is reachable from \(u\) using tight
edges. The 19 remaining edges are exactly the consecutive pairs in
the following lines, including the return to the first triple.
Digits denote the three ages in order.
\[
\begin{array}{ll}
\mathrm{I6}   & 000\enspace 033\\
\mathrm{I16}  & 000\enspace 033\enspace 006\enspace 220\enspace 002\enspace 035\\
\mathrm{I24}  & 000\enspace 033\enspace 006\enspace 220\enspace 042\enspace 204\enspace 026\enspace 240\enspace 002\enspace 035\\
\mathrm{II6}  & 030\enspace 003\\
\mathrm{II16} & 030\enspace 003\enspace 036\enspace 200\enspace 022\enspace 005
\end{array}
\]
Every such edge has length two or three, so its endpoint is its
only read. Cutting at successive visits to \(000\) or to \(030\)
gives precisely the displayed first returns. A zero in a triple
specifies which reader publishes. This gives Table~\ref{tab:words}.
\end{proof}

\subsection{A schedule that needs forwarding}

\begin{proof}[Proof of Theorem~\ref{thm:gap}]
The lemma limits the catalog to \(23m\) keys. To assign a key
a word of length \(L\) with phase \(p\), start the word in every
round congruent to \(p\) modulo \(L\). A complete set of phases uses
\(L\) keys. Full rotations of I6 and I16 give a fresh schedule for
22 keys. Adding a full rotation of I24 gives 46 keys at double
capacity. At triple capacity use the five words in table order. The numbers of keys
assigned to \emph{each} even phase and \emph{each} odd phase are
\[
              (2,0),\quad (0,2),\quad (2,1),\quad (1,0),\quad (0,1).
\]
Counting offsets of each parity gives work \((27,21,12,9)\) in both
kinds of round. This uses 69 keys. Combining doubles and triples
gives every scale from two onward.

For 23 keys take the even phases of I6. Add I16 at
\(1,3,6,9,11,14\), II16 at \(4,12\) and I24 at the twelve phases
congruent to \(0,2,5,7\) modulo eight. Before any delays the read
and \(A\) counts are constantly nine and seven. The other loads by
round modulo eight are
\[
\begin{array}{c|rrrrrrrr}
    &0&1&2&3&4&5&6&7\\ \hline
 B' &4&5&3&4&5&3&4&4\\
 C  &4&2&4&2&3&3&3&3
\end{array}
\]
On II16 forward the \(B'\) samples at offsets 8 and 13 one round
later. On I6 delay each \(C\) slot at absolute residues 0 and 2
by one round. This moves each excess to the following vacancy.
Each delayed \(B'\) sample follows a sample five rounds earlier.
Each delayed \(C\) sample follows one six rounds earlier.
The interval from any sample to publication of the next therefore
meets the corresponding deadline. Starting at blank ages can only
help. The combined calendar repeats every 48 rounds.

The delayed slots arrive at residues \(2,5\) for \(B'\) and
\(1,3\) for \(C\), modulo eight. Each receives just one value.
The four residues are distinct. At most one projection is pending
at any boundary. Send it before setting the next one aside.
This bounds pending work. An implementation with access to the
undisturbed fast reader could even reuse its copy.

\paragraph{Why a fresh rearrangement fails.}
Suppose a fresh calendar achieves 23. Restrict the finite age graph
to same-round sends and take a periodic witness as in
Section~\ref{sec:calendar}. On this cycle every resource must be full in
every round by Lemma~\ref{lem:five-words}. Repeat the period twice
if necessary so it is even. Let \(w_t,y_t,z_t\) count starts of
words of lengths 6, 16 and 24 in round \(t\), across both families.

Every eight-round \(C\) window has 24 slots for 23 keys. Exactly
one key repeats. Only a six-round word gives a repeat. Its two
ends lie together in the windows ending six and seven rounds
after its start. Thus \(w_{t-6}+w_{t-7}=1\) at every \(t\).
Translate time so sixes start once per even round and never on an
odd round. Write \(i_t,j_t\) for the counts of I16 and II16 starts,
so \(y_t=i_t+j_t\).

Consider an even round \(t\). Two reads omit \(A\). One of
the three \(C\) slots goes to a six. Counting the remaining work
in Table~\ref{tab:words} gives
\[
 \begin{aligned}
 y_{t-8}+z_{t-8}+z_{t-12}+z_{t-16} &= 2,\\
 y_t+y_{t-8}+z_t+z_{t-8}+z_{t-16} &= 2.
 \end{aligned}
\]
Subtract to obtain \(y_t+z_t=z_{t-12}\). In the first equation
at \(t+8\), replace \(y_t+z_t\) using this identity. This gives
\(z_{t-4}+z_{t-8}+z_{t-12}=2\). Shifting by four and subtracting
shows \(z_t=z_{t-12}\). Thus every length-16 word starts on an odd round.

Each six-round \(B'\) window also has exactly one repeat. Only
the gap of four ending at I16 offset 10 and the gaps of five
ending at II16 offsets 8 and 13 can cause it. Gaps across word
boundaries are six within each family. Hence
\[
       i_{t-10}+i_{t-11}+j_{t-8}+j_{t-13}=1.
\]
For odd \(s\), the windows ending at \(s+13\) and \(s+12\)
give \(i_{s+2}+j_s=i_{s+2}+j_{s+4}=1\). In particular
\(j_s=j_{s+4}\).

Return to even \(t\). The I24 contribution to \(B'\) is
\(2m_t\) where \(m_t=z_t+z_{t-6}\), by the twelve-round repetition.
The 16s contribute \(j_{t-3}+j_{t-13}\), unchanged after four
rounds. Write \(e_t\in\{0,1\}\) for the contribution of sixes.
Subtracting the two totals of four gives
\(2(m_t-m_{t-4})=e_{t-4}-e_t\). Only zero is even on the right,
so \(m_t=m_{t-4}=m_{t-8}\). But these three integers sum to
four, by the triple sums for \(z\) at the two offsets. This is
impossible.
\end{proof}

\begin{figure*}[!t]
\centering
{\setlength{\abovedisplayskip}{0pt}\setlength{\belowdisplayskip}{0pt}
\begin{equation*}
\begin{tikzpicture}[x=1cm,y=1cm,font=\sffamily\footnotesize,
 phase/.style={circle,draw=black!85,fill=white,minimum size=5.7mm,
   inner sep=0pt,line width=.74pt,font=\sffamily\bfseries\footnotesize},
 hop/.style={-{Stealth[length=2.2mm,width=1.45mm]},line width=.9pt},
 mid/.style={-{Stealth[length=2.1mm,width=1.4mm]},draw=black!55,line width=.72pt},
 weight/.style={fill=white,inner sep=1.1pt,text=black,font=\sffamily\scriptsize},
 head/.style={anchor=west,inner sep=0pt,font=\sffamily\bfseries\small}]
\node[head] at (-.1,4.84) {(a) Phases of a word start};
\node[head] at (9.35,4.84) {(b) Reads per 46 rounds};
\fill[black!9] (.24,2.47) -- (2.6,3.95) -- (2.6,.99) -- cycle;
\fill[black!9] (8.4,2.47) -- (6.04,3.95) -- (6.04,.99) -- cycle;
\foreach \p/\a/\b in {3/2.6/3.95,9/2.6/.99,15/3.66/.23,8/4.98/.23,14/6.04/.99,20/6.04/3.95,10/.24/2.47,13/8.4/2.47}{
  \node[phase] (p\p) at (\a,\b) {\p};
}
\foreach \f/\t/\g in {20/3/6,9/15/6,15/8/16,8/14/6}{
  \draw[mid] (p\f) -- node[weight] {\g} (p\t);
}
\foreach \f/\t/\g in {3/9/6,9/10/24,10/3/16,14/20/6,20/13/16,13/14/24}{
  \draw[hop] (p\f) -- node[weight] {\g} (p\t);
}
\foreach \x in {1.68,6.96}{
  \node[align=center] at (\x,2.47) {\large\bfseries 18\\reads};
}
\node[align=center,text=black!75] at (4.32,2.51) {Six edges\\[3pt]\large\bfseries 16 reads\\[3pt]below capacity};
\draw[black!30] (9,0) -- (9,4.46);
\foreach \y/\name/\a/\b/\net in {3.95/One shift/13/5/{+8},1.69/Next shift/5/13/{-8}}{
  \node[anchor=west,inner sep=0pt] at (9.35,\y) {\textbf{\name}};
  \node[anchor=east,inner sep=0pt] at (14.25,\y) {excess \(\net\)};
  \foreach \shift/\p/\count/\shade in {.49/Even/\a/78,.95/Odd/\b/38}{
    \node[anchor=west,inner sep=0pt] at (9.35,\y-\shift) {\p};
    \foreach \i in {1,...,\count}
      \fill[black!\shade] (10.27+.25*\i,\y-\shift-.14) rectangle ++(.216,.28);
    \node[anchor=east,inner sep=0pt] at (14.25,\y-\shift) {\count};
  }
}
\draw[black!25] (9.35,2.38) -- (14.25,2.38);
\end{tikzpicture}
\end{equation*}}
\caption{At saturation the fifth reader forces a read of each key every 23 rounds.
Vertices are word starts relative to that read, modulo 23. Each arrow
advances by its label. The six-edge cycle is available to either
family. Only family I can take the triangles. Each triangle uses all
18 reads per 46 rounds required at equality, with the imbalance shown
at right.}
\label{fig:phase}
\end{figure*}
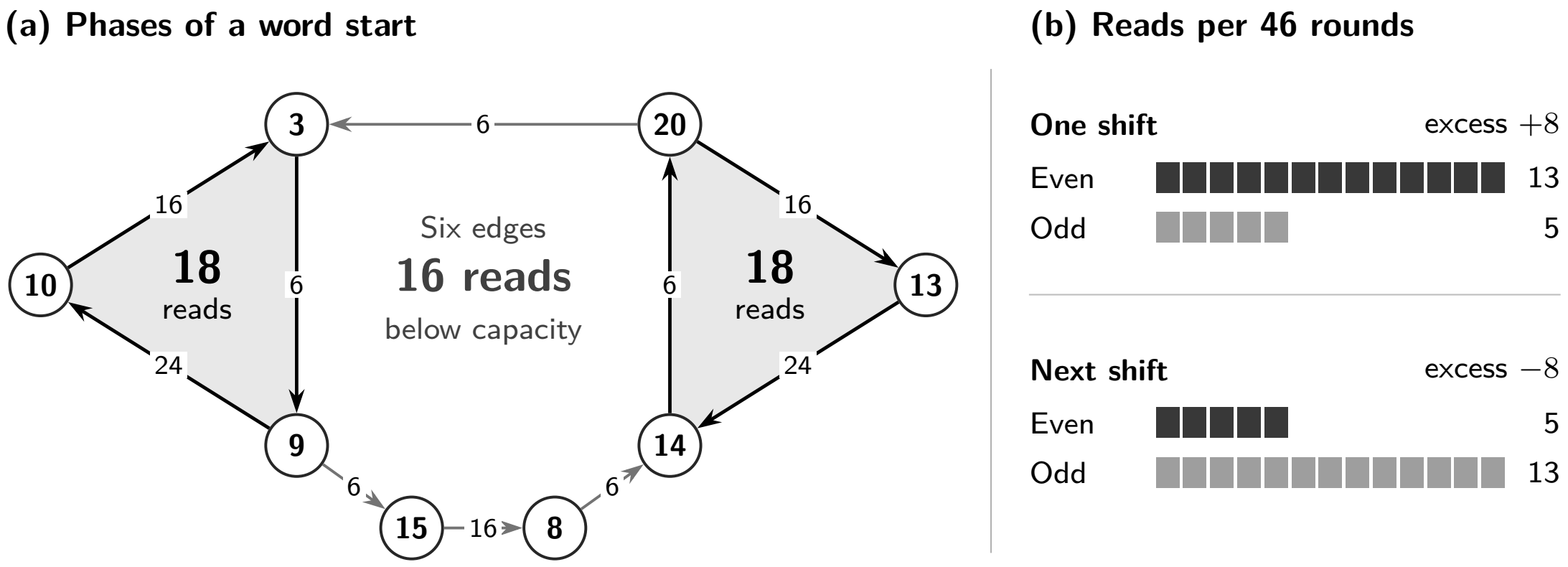

\subsection{When one more reader pins the phase}

\begin{proof}[Proof of Theorem~\ref{thm:odd}]
Suppose \(23m\) keys fit. Pass to a periodic calendar. Each window of
23 rounds has exactly enough slots at the fifth reader to serve every
key once. Sliding the window by one round shows that each key has a
fixed publication phase modulo 23. The window \emph{beginning} at a
key's publication contains no later slot for it. Hence that publication
must use a read in its own round, even with caching.

The first four resources again attain equality in
Lemma~\ref{lem:five-words}. Relocating the first three slow readers'
publications preserves all reads, including the compulsory ones.
For each key measure the phase \(p\) of each word start relative to
its compulsory read. A word of length \(L\) takes \(p\) to
\(p+L\bmod 23\). Keep the edge precisely when every offset
\(0\le x<L\) with \(p+x\equiv0\bmod 23\) is a listed read.
The possible starting phases are
\[
\begin{array}{c|l}
 L & p\\ \hline
 6 & 0,\ldots,17,\ 20\\
 16& 0,\ldots,7,\ 10,13,15,17,20\\
 24& 2,5,7,9,11,13,15,17,20 .
\end{array}
\]
For example, a 24-round word cannot start at phase zero because it
would need a second read at offset 23. In family I, repeatedly
deleting vertices lacking an incoming or outgoing edge removes
\(\{1,2,4,5,18,19,21,22\}\), then \(\{7,11,12,16\}\), then
\(\{6,17\}\), then \(\{0\}\). The remaining graph is
Figure~\ref{fig:phase}. Family II lacks the 24-round edges and can
use only the six-edge cycle.

Decompose each closed walk into simple cycles. Each spans 46 rounds.
The six-edge cycle uses 16 reads and each triangle uses 18. Over all
keys the required mean per 46 rounds is \(46\cdot9m/(23m)=18\),
since the read budget is full. The mean equals the largest count
on any cycle, so every cycle must be a triangle. The two remaining triangles have disjoint vertices, so no
key can switch between them.

Each triangle uses one word of each length (6, 16 and 24), all of
which are even.
Table~\ref{tab:words} gives \(1+4+8=13\) reads of the starting
round's parity and \(1+2+2=5\) of the opposite parity. Across 46 rounds
each key therefore contributes either \(+8\) or \(-8\) to the excess
of even-round reads over odd-round reads. Since the read budget
is saturated in every round, these contributions must sum to zero
across the \(23m\) keys. This is impossible when \(m\) is odd.

For the lower bound, concatenating I6 and I16 into a 22-round circle
with the fifth reader served at offset zero uses \((8,7,4,3,1)\) per
round across all 22 rotations. Concatenating I6, I24 and I16 into a
46-round circle with fifth-reader slots at read offsets 20 and 43 uses
exactly \(2\widehat B\) across its 46 rotations. Repeating the 46-key
construction and adding one 22-key schedule when \(m\) is odd attains
\(23m-(m\bmod 2)\) keys. The doubled
construction and the fifth reader's capacity bound also give
\(U(\widehat B)=23\) by Theorem~\ref{thm:ro-scale}.
\end{proof}

\section{Storage, reads and write slots}\label{sec:carryproof}

\subsection{A short scan with a smaller write budget}\label{sec:threecalls}

At deadline \(T\), the prefix strategy of Section~\ref{sec:pages}
can publish immediately with separate budgets. We examine a case
where the smaller budget of a reporting reader forces it to use
a third round. A final reread can save space. Which keys we can recover that
way depends on which page was short.

\given{One initially empty reader. Every write needs a returned
sample. First agreement on live rows with stable values through
round three, immediate service, linear pages and no feedback.
Each live key independently admits \(q\ge2\) values at every call.}

Let \(m\ge1\), \(s=3m,\ K=s+1,\ a=s-1,\ b=2m\).
Use \(n\ge 2s^2\) positions for \(m\ge2\), or \(n\ge13\) for
\(m=1\). Thus \(T=2\) and \(M=2s=3b\). A second reader with
\(s\) separate slots could take every row as it arrives.

\begin{proposition}[Three calls]\label{prop:three}
The least peak number of indivisible payloads retained is
\(k=\max(m,2m-2)\). With arbitrary deterministic encoding,
including key identities and control, the optimum is
\(k\log_2 q+O_n(1)\) bits for fixed \(n\) as \(q\) grows.
\end{proposition}
\begin{proof}
Read from the beginning and continue after the last result. Send
up to \(b\) new rows on each page. If the head is short we can
finish its omissions in round two. Otherwise keep its \(m\)
omitted rows. A short second page leaves at most \(2m-1\) rows
waiting in all. Save all but one, remember its name and on the
last call start immediately before that position. If continuously
live it must be returned.

For a full second page keep its \(m\) omissions. Keep only the
names of the \(m\) older omissions and read the head again in
round three. If any older omission \(h\) persisted, the second
image had room for just \(h\) and the full suffix. At most
\(s-1\) new predecessors can enter by the third call, so the head
returns \(h\). The older omissions found there and the saved suffix
fit in \(2m\) slots. This proves both upper bounds.

For necessity take \(m\ge2\). A first cursor at or beyond \(2s\)
could waste a whole round on the virtual catalog of the first
\(2s\) positions. The two remaining rounds cannot serve it.
Otherwise give the first reply
\[
                 A=\{2s,3s,\ldots,(s+1)s\},\quad L=\max A.
\]
The next cursor \(c\) must satisfy \(L\le c<L+s\), whatever
the payloads. Indeed, for \(c<L\) reply with the first \(s\)
successors in \(A\cup[L+1,L+s-1]\), calling the result \(B\).
Then \(B\) intersects \(A\). Put \(H=[L+s,L+2s-1]\).
For \(c\ge L+s\) instead give \(B=\varnothing\) and put
\(H=[L+1,L+s]\). For each \(h\in H\) use images
\[
                    A\cup\{h\},\quad B\cup\{h\},\quad H.
\]
All transitions add at most \(s-1\) keys and the replies coincide
across choices of \(h\), even on the last call if prices on \(H\)
are fixed. All \(s\) names could be due and none was seen before
round three, which has only \(b<s\) slots.

For the remaining cursors give the short reply
\[
                 B=\{L+s,L+2s,\ldots,L+(s-1)s\}.
\]
The largest position is \(2s^2\). Vary the \(p=2s-1\) values
on \(A\cup B\) independently. Partition inputs by cursors and
the sets of keys sent in the first two rounds. There are
boundedly many classes independent of \(q\). At least
\(p-2b=2m-1\) names are unsent. Write \(c'\) for the last cursor
and \(w\) for the first member of \(A\cup B\) beyond it, if any.

Every unsent \(v\) except possibly \(w\) can persist and still be
hidden on the final call. For \(v\le c'\) use the images
\(A\cup\{v\},B\cup\{v\},\{v\}\). For \(v>w\) use
\[
 A\cup\{v\},\quad B\cup\{v,w\},\quad [w,w+s-1]\cup\{v\}.
\]
The second image still gives \(B\) since the extra keys are either
in it already or before the cursor. The last two images share
\(v,w\). Spacing gives \(v\ge w+s\). Give the final blockers
fixed values independent of the first two pages, even at \(w\).
Two inputs in the same class that leave the same state must agree
at \(v\), or this common last reply defeats one of them. Thus a
state in a class determines at least \(k=2m-2\) values. Each cell
of the partition by class and state contains at most \(q^{p-k}\) of the \(q^p\) inputs, proving the
bit bound. With indivisible samples these \(k\) names all need
their own payload before the last call.

For \(m=1\) use \(A=\{6,7,8\}\), \(L=8\). The same two bad
cursor cases work. In the remaining range give the full reply
\(B=\{11,12,13\}\). The observer might send the last omission
from \(A\) in round two. To cover this possibility charge a
boundary determined by the final cursor. As above we fix all
cursors and keys sent through the first two rounds, including
the choice of cursor for round three.
\begin{itemize}
\item If \(c'\ge8\), choose \(x\in A\) omitted in round one.
Use \(A\cup\{11\},B\cup\{x\},\{x\}\). Given the second reply,
the state after round one must determine the value of \(x\).
\item If \(c'<8\), choose \(y\in B\) omitted in round two.
Use \(A\cup\{y\},B\cup\{8\},\{8,9,10,y\}\). The second boundary
state must determine the value of \(y\). Fix the final prices
of 8, 9 and 10 independently of the first two replies. In
particular book 8 can change price.
\end{itemize}
Each first image includes a member of \(B\) so the transition adds
only two keys. Without a retained sample, \(x\) in the first case
and \(y\) in the second can never be sent. Each is omitted on
its only appearance in a reply. This holds even for two prices.

For arbitrary encodings give all of \(A\) one price and all of
\(B\) another, independently selected. Each class and charged state
covers at most \(q\) of the \(q^2\) pairs, requiring at least
\(\log_2 q-O_n(1)\) bits.
\end{proof}

With several readers having separate budgets \(b\), each reading
a subset of independently variable fields, count \(q\) as the
product of alphabet sizes of the requested fields, each counted
once. Sending the same names and keeping joint tuples attains the
same leading cost. In the lower bound include the sets of keys
sent to each reader when forming the classes. Each field is fixed at a minimum of \(k\)
positions by one reader requesting it. Multiply the remaining
choices field by field. At \(m=1\) the same charged boundary
determines each reader's component of the common tuple on the
charged page.

For arbitrary correlations let \(q\) count attainable joint tuples
for \(r\) readers, freely selectable at each position and time.
We hold \(n,r\) fixed as \(q\) grows. The same upper bound uses
one alphabet symbol per joint tuple. For \(m=1\) the charged
boundary still determines every component of one tuple given
the other, costing at least \(\log_2 q-O_{n,r}(1)\) bits.
For \(m\ge2\) we need a large set where fixing several readers' answers has predictable
cost despite their possible dependence.
For a uniform tuple \(Y\), group tuples \(y\) by the \(r\) integers
\[
 l_i=\lfloor-\log_2\Pr(Y_i=y_i\mid Y_{<i}=y_{<i})\rfloor .
\]
Some group \(G\) has at least \(q/(1+\lfloor\log_2 q\rfloor)^r\)
members. The chain rule gives \(\sum_i l_i\ge\log_2 q-r\).
Membership in \(G\) together with prescribed coordinates \(U\)
has probability at most \(2^{-\sum_{i\in U} l_i}\) in the original
distribution. Expose coordinates in order. Each integer depends
only on the prefix through that coordinate. Discard incompatible
branches, paying the indicated factor at each prescribed step.

Restrict the earlier \(p\) input positions to
\(G^p\). In a class and state each reader has at least \(k\)
prescribed coordinates across the positions. Applying the bound
independently by position gives at most
\(q^p 2^{-k\sum_i l_i}\le 2^{rk}q^{p-k}\) assignments per cell.
Thus even with correlation at least
\(k\log_2 q-O_{n,r}(\log\log q)\) bits are necessary.
The supplementary analysis of correlated projections gives
examples with two readers in which the saving relative to
\(k\log_2 q\) grows without bound. The observer can leave
different keys waiting for the two readers.

\subsection{Alternating pages}\label{sec:twoproof}

We prove Theorem~\ref{thm:pageslots} using the calendar reduction.
Once a later sample is available we never need an earlier one.
An exclusive key therefore uses its own visit or the next round.
A common key can always use the current round. Deadlines below
two miss an exclusive book. When cycling a list through available
slots, count at most one turn per key in a round. Leave duplicate
slots idle. This preserves every window that covers the list.

\paragraph{Even \(d=2h\).}
Every window needs \(N\) writes with samples inside it.
Consequently at most \(S=2hb-N\) writes in any round can use earlier
samples, by starting a window there. Start on the second page.
At most \(hb\) first-page keys can use direct slots and only
\(h-1\) second-page visits can use first-page exclusive samples
from this window.
Each such visit contributes at most \(\min(Q,S)\) more.

Conversely, if \(x=0\), assign the common keys to the two sides
up to \(hb\) keys per side and cycle each group over \(h\) visits.
If \(x>0\) then \(h\ge2\). Start with the first page. Assign
\(hb\) first-page keys to direct service and send the remaining
\(x\) from the preceding sample on second-page visits. Reserve
\[
 \lfloor jx/(h-1)\rfloor-\lfloor(j-1)x/(h-1)\rfloor
\]
slots on visit \(j\) to the second page. Every \(h-1\) visits
give \(x\) slots. Each visit needs at most \(Q\). Here
\(x/(h-1)\le S=hb-x-m-c\) gives
\(hx/(h-1)\le hb-m-c<hb\). Thus the peak reservation fits \(b\)
and in \(h\) visits at least \(m+c\) slots remain. Cycle through
the corresponding sets in their slots. Any window has \(h\) visits
on each side and at least \(h-1\) consecutive first-to-second pairs.

\paragraph{Odd \(d=2h+1\).}
Consider \(2h\) rounds starting at \(u>1\). Every exclusive key
must use some observation from these rounds. For the side visited
first take the window \([u-1,u+2h-1]\), for the other take
\([u,u+2h]\). All these writes lie in \([u,u+2h]\). This interval
also needs \(c\) common writes. A direct exclusive write in the
last round uses a later sample, so at most \(z=\min(b,db-N)\)
such writes are possible then. This holds at all sufficiently
late rounds. The \(h\) first-page visits must therefore fit
\(n\le h(z+Q)\).

Disjoint blocks of \(2h\) sample rounds require distinct exclusive
writes, taking at most one extra round at the end for the last
delayed write. Their limiting
lower rate is \((n+m)/(2h)\). The corresponding common rate is
\(c/d\). Their sum is at most \(b\). Rearranging gives
\(n+m\le2h(db-N)\). The bound \(n+m\le2hb\) also follows.

For attainment let \(k=(n-hz)_+\). In a period of \(h\) visits per
side, starting with the first, give \(n-k\le hz\) keys direct
first-page slots. Spread \(k\) delayed writes evenly among the
second-page visits. Since \(m+k\le hz\) and \(k\le hQ\), each
uses at most \(\lceil k/h\rceil\le\min(Q,z)\) slots. Place the
\(m\) direct second-page writes in the remaining \(hz-k\) slots.
Each exclusive sample recurs every \(2h\) rounds with at most
one round of delay. Any \(d\) rounds have at most \(n+m+z\)
exclusive writes, leaving at least \(c\) slots. Cycle the common
keys through them.

\paragraph{Varying the cursor.}
On a fixed table of \(s<N\le2s\) live keys, let the observer use
any linear cursor, page size \(s\), fast deadline two and slow
deadline \(2h\). Count the worst total rows returned in any \(2h\)
rounds. Feasibility requires \(N\le2hb\) and follows by choosing
the longest tail. On the opposing input, every pair must see
positions 1 and \(N\), so the head alternates with a tail. The
tail includes \(s+1\) as well, putting its cursor in \([N-s,s]\).
It returns \(e=N-s\) exclusive rows plus its chosen overlap depth.

Put \(r=\min(b,Q,2hb-N)\) for \(h>1\) (or zero for \(h=1\)) and
\(x=(s-hb-(h-1)r)_+\). The exact optimum is
\[
                hN+\sum_{j=0}^{h-1}(x-j(b-r))_+.
\]
For \(x=0\) disjoint pages suffice by the even test. Suppose now
\(x>0\). Then \(e+x\le h(b-r)\) since \(2hb-N\ge r\), so \(r<b\).
For each \(\ell=1,\ldots,x\), mark tails reaching depth \(\ell\).
Start a window on an unmarked tail. The first \(s-\ell+1\)
positions can be read only on heads and marked tails. The opening
tail cannot relay an earlier sample for this window. Each further
unmarked tail contributes at most \(r\) delayed writes, using the
even bound at its own start. With \(w\) marked tails,
\[
              s-\ell+1\le hb+(h-1)r+w(b-r).
\]
Thus every block of \(h\) tails must have at least
\(\lceil(x-\ell+1)/(b-r)\rceil\) marks. Indeed a deficient block
has an unmarked tail. Slide the block until its first unmarked
tail leads. Each step removes a marked tail and adds at most
one mark on the right. The block remains deficient, contradicting
the inequality. Sum over depths. Counting, for each
\(0\le j<h\), the depths needing more than \(j\) marks gives
the stated sum.

For \(x>0\) start with a head. Reserve its rightmost \(x\) keys for direct
tail service, possible since \(2e\le N\le2hb\) implies
\(x\le s-hb\le s-e\). Rotate \(hb\) others directly over \(h\)
head visits. Cycle the remaining \((h-1)r\) through \(r\) delayed
slots on each tail from the preceding head. Repeat \(h\) pairs
with tail depths \((x-j(b-r))_+\) starting at \(j=0\). Each tail
serves up to \(b-r\) leftmost remaining reserved keys. The \(e\)
exclusive tail keys fit the other direct slots by \(e+x\le h(b-r)\).
Every window has \(h\) visits of each side and at least \(h-1\)
complete pairs. The depths have period \(2h\), giving the claimed
cost.

\subsection{Sharing a rotation}\label{sec:rotate}

For the lower bound in~\eqref{eq:spare}, first suppose
\(\Delta<D\). Make a circle with \(q\) gaps of length \(D\),
shortening by \(\Delta\) the gaps numbered
\(\lfloor j q/K_0\rfloor\), \(0\le j<K_0\). Place one key at each
position, padding with idle positions if necessary. Read the gap
endpoints translated by the round number. Each key is read within
\(D\) rounds. Each reader groups consecutive gaps into at most
\(b_i\) blocks and writes at the corresponding translated block
endpoints. Any \(h_i\) gaps fit \(d_i\). A block of \(h_i+1\)
also fits when it contains a shortened gap and \(k_i>0\).

Fix a reader with positive deficit, omitting its subscripts.
If \(h+1\ge\lceil q/K_0\rceil\), every run of \(h+1\) gaps
contains a mark and \(b(h+1)\ge q\). Otherwise
\(h+1\le\lfloor q/K_0\rfloor\). Starting at gap zero take
\(h+1\) gaps if they contain a mark, \(h\) otherwise, truncating
the last block as needed. Marks are spaced at least
\(\lfloor q/K_0\rfloor\ge h+1\) gaps apart, so every completed
long block uses just one mark and each short block none. If \(a>0\) gaps remain after
\(b\) blocks, then \(q-a-bh=k-a\) marks were used. The remaining
\(a\) gaps need at least \(K_0-k+a\ge a\) marks. But the last gap
is unmarked since gap zero is marked and the wraparound spacing
is at least \(h+1\ge2\). This proves the construction. For
\(\Delta=D\) use \(q-K_0\) ordinary gaps of length \(D\).
There are at most \(b_i h_i\) for every reader and at least one,
since \(q=b_i h_i+K_0\ge2K_0\) for a reader attaining \(K_0>0\). Readers with zero deficit always group
at most \(h_i\) gaps per block.

\subsection{Serving 42 binary keys}\label{sec:binary}

\begin{proof}[Proof of Theorem~\ref{thm:adaptive}, continued]
Let \(S_t\) be the bit read for a particular key in round \(t\).
For deadline \(d\), it suffices that at
the end of every round from \(d\) onward the copy agrees
with a sample from the last \(d\) rounds. A repeated bit
can establish agreement without a write.

Each group of 21 keys gets six reads, five A writes and
three B writes per round. Both groups share a seventh B
write. Break ties in a fixed order. Search receives every
read. We need no feedback from any copy.

\paragraph{Choosing the six keys.}
Each key has one scheduled visit at a time. A visit means that we
read the key. At a regular visit R we may schedule a follow-up F,
a second read three rounds later.
One follow-up in each new batch is designated. Only this follow-up
can bring its next read forward, an action we call
\emph{acceleration}. An accelerated follow-up gets a catch-up C
two rounds later, followed four rounds later by a return E.
Write \(x_t=1\) for acceleration in round \(t\), zero otherwise,
including \(t<6\).

To start a group, assign three new keys per round to F in
rounds one through three and three new keys per round to R in
rounds one through four. These \(9+12\) initial visits never count
as unchanged. In particular, the first nine F visits have no
preceding R. Apply the following rules from round one.

\begin{enumerate}
\item In rounds six and seven accelerate if the designated
follow-up differs from its preceding sample. From round eight
accelerate exactly when the bit changed at both the regular
visit that started the designated follow-up and the follow-up itself.
\item Start \(3-x_t\) follow-ups for round \(t+3\). First designate
one key from all regular visits whose bit just changed, or
any regular key if none changed. Fill the remaining places
from other regular visits. Use E only for a missing last place. All visits without a specified successor
schedule a regular visit four rounds later.
\item On acceleration make room for C by postponing one
undesignated follow-up from \(t+2\) to \(t+3\), turning it into
a regular visit. Its B write stays at \(t+2\), using
\(S_{t-1}\). At least two follow-ups were started at \(t-1\)
and this is the only time one can be postponed.
\end{enumerate}

For the four sets of visits in round \(t\) we have
\[
\begin{aligned}
 |F_t|&=3-x_{t-3}-x_{t-2}, & |C_t|&=x_{t-2},\\
 |R_t|&=3+x_{t-3}-x_{t-6}, & |E_t|&=x_{t-6}.
\end{aligned}
\]
Indeed \(x_{t-2}\) follow-ups from \(t-3\) move out of round \(t\).
Of the six visits in round \(t\), \(3-x_t\) start follow-ups and \(x_t\)
schedule C. The other three return in four rounds, including
\(|C_t|\) that become E. Thus \(|R_{t+4}|=3-|C_t|+x_{t+1}\)
after postponements. This proves the counts inductively.
Since \(|R_t|\ge2\), a follow-up started by E is never designated
and cannot accelerate. Every key has one next visit within
four rounds, even on postponement. This covers search.

In Section~\ref{sec:adaptive}, take book 12 in the initial
F visits at round one. Its R at five starts the designated
follow-up at eight. On a second change its next visits are C at
ten and E at fourteen. Book 19 starts with F at three.
Its R at seven starts the follow-up we postpone from ten to eleven.

\paragraph{Five writes to A.}
At every catch-up C and return E, send the new sample to A.
At a regular visit R, send it unless the bit is unchanged from the
previous read. Send all follow-ups through round five. Thereafter skip a
follow-up if it accelerates or repeats its preceding sample.
In rounds one and two omit one regular write per round
without queuing it. Its follow-up in round four or five will
supply a fresh sample in time for the first deadline.
Serve work left from the preceding round first, then current
follow-ups and catch-ups, then regular visits and returns. Only
the last two kinds may wait one round.

Let \(g_t=1\) if all regular bits are unchanged and zero
otherwise, including before round five. The queue grows by
at most one per round in rounds three to five. At most two
old jobs compete with the three follow-ups. If \(g_5=1\), all
three regular writes are saved and the queue empties.
Thus the number \(Q_t\) waiting after service satisfies
the following bound at \(t=5\).
\[
 Q_t\le 3-g_t-g_{t-1}-g_{t-2}.
\]
For \(t\ge6\), if \(g_{t-3}=0\) the designated follow-up either
accelerates or repeats its sample. It saves a write in both
cases, including rounds six and seven. Since
\(|F_t|+|C_t|\le3\), at most \(2+g_{t-3}\) current jobs
are urgent. Together with the preceding queue they fit in
five slots. At most \(5+g_{t-3}-2g_t\) jobs arise in all,
since there are at least two regular visits. Adding this to
the preceding bound and subtracting five gives
\[
 Q_t\le\max(0,Q_{t-1}+g_{t-3}-2g_t)
 \le 3-g_t-g_{t-1}-g_{t-2}.
\]

Every key has a sample at A by round five. Thereafter an
ordinary gap of at most four plus one round of waiting fits
the deadline. When we skip an unchanged R or F, A already
shows the preceding sample. This need not hold at C. For book 12
the zero at round ten can repeat the zero at eight while A still
shows one. We always send C, closing the gap from the preceding
R in exactly five rounds.

\paragraph{Three writes to B.}
Send each follow-up except an accelerated one. Send every R or E
that starts no follow-up. Withhold B at C. Including cached writes
for postponed follow-ups this costs
\[
 6-x_t-|C_t|-(3-x_t)+x_{t-2}=3.
\]
In rounds six and seven we also send the accelerated follow-up,
if any. To make room, queue the write for the one R that starts no
follow-up. The groups share the seventh B slot in arrival order.
At most two jobs arrive in each of rounds six and seven and none
in round eight. Since each busy round serves one job, at most one
remains after round eight and all finish by round nine.
These R visits follow a sample sent four rounds earlier and
can wait three more rounds. The nine initial follow-ups and the twelve started
in rounds one to four reach B by round seven. The first
possible postponement affects round eight.

\Needspace{7\baselineskip}
\paragraph{When a return starts a follow-up.}
An accelerated follow-up at \(t-6\) will leave B agreeing with
\(S_{t-6}\), as shown below. Its return E at \(t\) therefore
needs another sample by \(t+1\). If E starts no follow-up it sends
directly. Otherwise a write at the follow-up in round \(t+3\)
would be too late. By the visit counts,
\[
 |R_t|<3-x_t
 \quad\Longleftrightarrow\quad
 x_{t-6}=1,\quad x_{t-3}=x_t=0.
\]
At \(t-3\) the first two indicators are known. Whenever
\(x_{t-6}=1\) and \(x_{t-3}=0\), the group reserves a write in the
shared queue at \(t-3\) without waiting to learn \(x_t\).

Reservations begin no earlier than round nine. A group reserving in
round \(s\) has \(x_s=0\), whereas reserving in \(s+3\)
would require \(x_s=1\). Thus if \(r_s\) counts reservations
from both groups, \(r_s+r_{s-3}\le2\). Let \(W_s\) be the
number waiting after service, including any early R job.
We claim that for \(s\ge8\),
\[
        2W_s\le 2+r_{s-2}+r_{s-1}+r_s .
\]
We have \(W_8\le1\). In a busy round, adding \(2r_s-2\) to
the preceding bound gives the new one since
\(r_{s-3}+r_s\le2\). An empty queue satisfies it immediately.
At most two reservations arrive per round, so \(W_s\le4\).
Serving jobs in arrival order therefore pays each reservation
made at \(t-3\) by \(t+1\).

For service before \(t\) send the catch-up sample
\(S_{t-4}\). It suffices through \(t+2\). For service at
\(t\) or \(t+1\) send \(S_t\), discarding the reservation if
E sent directly. If E started a follow-up, B receives either
the follow-up result at \(t+3\) or, on postponement, the cached
\(S_t\) at that same time. Even after early service before \(t\) no
decision assumes that B has \(S_t\), since a follow-up started
by E cannot accelerate.

\paragraph{Agreement before a regular visit.}
At every regular visit in round \(t\ge5\) both
copies initially show \(S_{t-4}\). Consider the preceding visit. A follow-up without acceleration leaves both copies at
its sample. An R or E starting no follow-up sends B directly
and A agrees within one round. The only exceptions to a direct B send are the queued R
writes of rounds six and seven. They reach B by round
nine, before the next visits in rounds ten and eleven. Finally, for
a postponed follow-up B receives the cached \(S_{t-4}\) at \(t-1\),
after A has already agreed. These cases exhaust the ways
to schedule R.

Thus B can wait from the sample preceding R until the follow-up
three rounds after R, a gap of seven. A postponed follow-up
keeps its write. Only a follow-up started by R can accelerate.
In rounds six and seven we wrote its result explicitly.
For every later acceleration, agreement just before the
earlier R implies that two changes of the bit restore the
value still at B. This establishes agreement at the follow-up
for use at its later return. Induction in time now gives
the seven-round guarantee.
\end{proof}

\Needspace{12\baselineskip}
\section{Scope of the formal proofs}\label{sec:proof-map}

The 42 keys in Theorem~\ref{thm:adaptive} fix the size of the
table. They place no limit on how long the source can keep
changing. We machine-checked the construction in
Appendix~\ref{sec:binary} for arbitrary initial copies and
every round of play. With a fixed rule for breaking ties,
each decision depends only on replies already available.
The two groups together respect the read and write budgets
and meet all three deadlines. We also checked the fixed schedule
for 41 keys and the matching capacity bounds in each case.
For adaptive policies the bounds allow a read to depend on
earlier replies in the same round. The text explains why
representative rows suffice for the upper bounds and why
we can charge only net changes to a copy.

In several of the other proofs we checked only part of the
argument mechanically. We give the scope of those checks below.
The remaining steps rely on the proofs in the text. The
machine-checked Lean~4 development and Python finite checks are
archived at
\href{https://doi.org/10.5281/zenodo.25225648}{DOI: 10.5281/\allowbreak{}zenodo.25225648}.

\paragraph{Observations and first deadlines.}
For Lemma~\ref{lem:residual} the formal proof starts with
monotone publication cuts. We derive the cuts from individual
writes in the text. The proof covers a causal virtual answer,
a fixed initial copy for each origin and a source that can
repeat any state. It also covers the case in which the lag
reaches the deadline.

The first-deadline criterion covers both a fixed decision tree
and the choice among admissible trees (Theorem~\ref{thm:tree}).
We checked the critical time and the continuous service bounds
in Theorems~\ref{thm:critical} and~\ref{thm:rolling}.
For Theorem~\ref{thm:probe} the formal argument treats one
nonconstant view with one probe per step. It includes the
finite cutoff of Proposition~\ref{prop:depth}. The text shows
how to interleave whole experiments for several readers.
Of the three classifications in Theorem~\ref{thm:classes},
we checked the one allowing arbitrary changes.

\paragraph{Pages and snapshots.}
The virtual catalog bound covers adaptive queries in both
page orders (Theorem~\ref{thm:page}). Each designated key has
its own witness history. The text explains why these different
histories force writes on the same replies even at maximum lag.
For Theorem~\ref{thm:firstall} we checked the cumulative
constraint on arrivals. We also followed each row from the
forward scan through scheduling by earliest deadline to
visibility at each reader under ordered publication.

For Theorems~\ref{thm:image} and~\ref{thm:delay} we checked the
criterion for a common image and the optimal number of further
rounds after the first batch. This includes the sum for equal
read and report budgets.

\paragraph{Recovery.}
We checked the cost of residual uncertainty
(Lemma~\ref{lem:uncertain}) and the optimal costs for arbitrary
subsets and prefixes (Theorem~\ref{thm:forget}).
For Proposition~\ref{prop:checkpoints} the count assumes a fixed
number of checkpoints. Separate arguments show that registration
and removal preserve agreement.

The convergence proof follows one key at one reader
(Theorem~\ref{thm:recover}). We checked the comparison and
reread arguments of Lemmas~\ref{lem:project} and~\ref{lem:renew}
separately. A deferred live comparison requires complete local
inputs and progress on a busy route. Coverage of displaced
removals is a separate assumption.
Even when every pass finishes, finding a persistent extra
requires the observer to retain the key or see it during
enumeration. Publication between scans alone need not suffice.
The proof also requires service and either ordering or the
stated limit on interference.

\paragraph{Continuous service and storage.}
The formal proof of Theorem~\ref{thm:ro-frontier} treats one
bit per key. The text gives the reduction from larger alphabets.
We checked the calendar equivalence for independent coordinates
and arbitrary initial copies (Theorem~\ref{thm:ro-calendar})
and both capacities in Theorem~\ref{thm:gap} at the original
budgets. The scaling arguments are on paper.

For Theorem~\ref{thm:sample} we checked the equivalence for a
fixed menu with independent bits, a fast reader seeing all bits
and immediate publication. Every slow write counts, even a
repetition. The storage bound counts samples that can still be
forwarded. We separately checked that a calendar can skip missing
samples under ordered publication for arbitrary live values.
The text extends the result to moving pages.

For Theorem~\ref{thm:bits}
the formal proof reconstructs the waiting values and bounds
the number of input sequences at a fixed horizon, including
correct guesses before a read. The text derives the horizon,
identifies the values that must wait and takes the limit.
For Theorem~\ref{thm:ro-sparse} we checked the lower bound
against adaptive observers and the scan and queue bounds
used in the construction.

\paragraph{Finite comparisons.}
We tested the row count argument for \(n\le6\),
\(1\le s,K\le n\) and \(0\le a\le K\). For the end marker
we allowed arbitrary membership changes with \(K=s+1\)
and \(s+2\le n\le8\). We compared controller summaries with
histories on \(3{,}072\) instances with sampled controllers
and \(12{,}096\) further cases on two vertices requiring
agreement only on live values. We tested \(231{,}192\) shared
first-deadline profiles and compared \(1{,}232\) alternating-page
cases with age graphs. As in Appendix~\ref{sec:games}, the
comparisons apply only to the specified instances.

\Needspace{11\baselineskip}
\section*{AI assistance disclosure}
The author used Claude Fable~5.2, Gemini~4 Carbon, Gemini~4
Neon and ChatGPT Astra~6.3 to help develop the theory, search
for counterexamples and formalize proofs. These tools
also assisted with drafting and reviewing the manuscript.
Claude Opus~5.5 helped design several figures.
The author takes full responsibility for the paper's content
and conclusions.
\Needspace{18\baselineskip}
\begingroup\small\raggedright
\interlinepenalty=10000
\bibliographystyle{unsrt}
\bibliography{main}
\endgroup
\end{document}